\documentclass{article}
\usepackage{amssymb}
\usepackage{epsfig}
\usepackage{graphicx}
\usepackage{amsmath}
\usepackage{epigraph}
\usepackage{color}
\usepackage{xcolor}
\usepackage{pdfpages}
\def\ie{{\sl i.e.}}

\begin{document}
\title{A hyperbolic approximation of the Serre–Green–Naghdi equations with surface tension over topography}
\author{Sergey Gavrilyuk\thanks{Aix Marseille University, CNRS, IUSTI,   UMR 7343,  Marseille, France,   sergey.gavrilyuk@univ-amu.fr},
	Keh-Ming Shyue \thanks{NTU Ocean Center, Taiwan, shyue@ntu.edu.tw}}
\maketitle

\begin{abstract}
	A hyperbolic approximation  of the Serre–Green–Naghdi (SGN) model is derived for arbitrary bottom topography and in the presence of surface tension effects. The derivation is based on a natural Lagrangian formulation of the original problem, combined with an augmented Lagrangian in which penalty terms account for the approximation of the free surface and of the bottom topography. From this augmented Lagrangian, we obtain a conservative hyperbolic system that approximates the original SGN equations with high accuracy. Numerical results based on a finite-volume formulation show excellent agreement between the exact SGN equations and their hyperbolic counterpart. 
	
\end{abstract}

\section{Introduction}
\label{sec.intro}
Nonlinear dispersive equations and systems arise in numerous areas of classical and quantum physics \cite{Zakharov_Kuznetsov_1997,El_Hoefer_2016}. The corresponding nonlinear time-dependent  partial differential equations (PDEs) typically contain either higher-order spatial and temporal derivatives or an elliptic subsystem, which makes, in particular,  their numerical integration with simple explicit finite volume and discontinuous Galerkin finite element schemes unfeasible.

Very recently, this has motivated increasing interest in \textit{approximating} nonlinear PDE systems with higher-order derivatives by nonlinear hyperbolic relaxation systems that contain at most first-order derivatives in space and time, together with potentially stiff algebraic relaxation source terms. The idea goes back to the seminal work of Cattaneo \cite{cattaneo:1958}, who proposed a hyperbolic reformulation of the parabolic heat equation. More recent work concerns the hyperbolic reformulation of the Cahn--Hilliard equation \cite{Dhaouadi_2025}, the compressible Navier--Stokes equations \cite{Nishikawa_2022,Guines_2026}, as well as nonlinear dispersive systems \cite{Antuono_2009,Chesnokov_2019,Liapidevskii_Gavrilova_2008,Chesnokov_2020,Ricchiuto_2014}.

A specific feature of time-reversible dispersive equations in physics is their natural variational formulation based on Hamilton’s principle of stationary action: the corresponding equations are the Euler–Lagrange equations associated with Hamilton's action. A natural approach is therefore to start with the “master” Lagrangian of a given physical system and transform it into an “augmented” one- or two-parameter family of Lagrangians that depends on a larger number of independent variables and from which a quasi-linear system of evolutionary type can be derived. For large values of the parameters, this family approximates the master Lagrangian with high accuracy. Thanks to Noether's theorem, energy is conserved by construction, and the hyperbolicity property can also be achieved.

This approach has been applied successfully to various scalar dispersive equations (the Benjamin--Bona--Mahony equation \cite{Gavrilyuk_Shyue_2022}, the Korteweg--de Vries equation \cite{Besse_2022}) and to systems of dispersive equations (the Serre--Green--Naghdi (SGN) equations \cite{Favrie_2017,tkachenko2022extended,Busto_2021,Gavrilyuk_2025}, the nonlinear Schr\"{o}dinger equation \cite{Dhaouadi_2018,Biswas2025}). The augmented Lagrangian approach is rigorously justified in \cite{Duchene_2019,Giesselmann_2026}.

In this paper, we focus in particular on a hyperbolic reformulation of the Serre--Green--Naghdi model for arbitrary topography and in the presence of surface tension effects. To this end, we formulate an extended Lagrangian from which we derive a conservative hyperbolic system that approximates the original SGN equations with good accuracy.

%
%%%%-----------------------------------------%%%
%%%%-----------------------------------------%%%
\section{Serre-Green-Naghdi equations over topography without surface tension effects}
\label{sec.pde}
%%%-----------------------------------------%%%
%%%-----------------------------------------%%%

We further denote the time by  $t$ and the Cartesian coordinates 
 by $x_k$ for $k \in \left\{1, \ldots, d \right\}$ with $d$ being 
the space dimension. Sometimes we will also make use of the notation $x := x_1$, $y := x_2$, $z := x_3$. 

\begin{figure}
\begin{center}
 \includegraphics[width=0.7\linewidth]{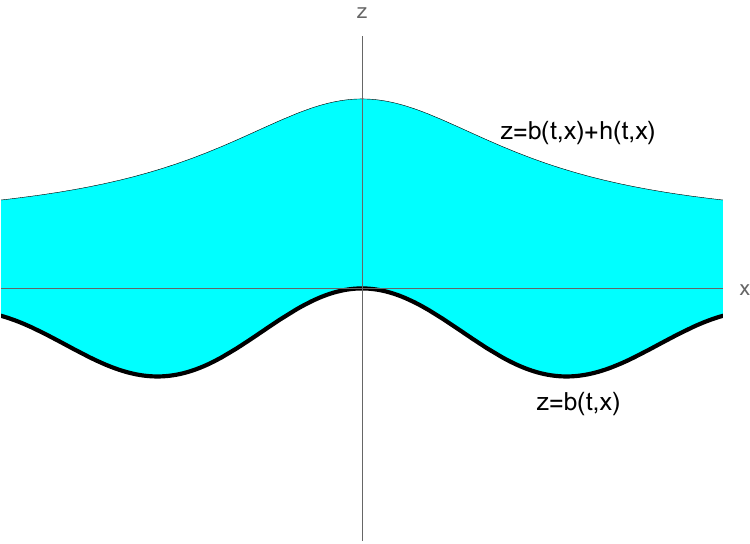}
 \caption{A sketch of the flow over topography}
	\label{sketch}
\end{center}
\end{figure}

The SGN  equations \cite{Serre_1953,GN_1976} over topography can also be derived by using  Hamilton's principle.  For this, 
consider  the Euler equations of incompressible fluids between the rigid bottom described by  $z=b(t,x_1, x_2)$ and the free surface $z=h(t,x_1,x_2) +b(t,x_1,x_2)$ (see Figure \ref{sketch}):
\begin{equation}
{\rm div}_2{\boldsymbol v}+\frac{\partial v_3}{\partial z}=0, \quad
\rho\frac{D\boldsymbol v}{Dt}+\nabla_2 p=0, \quad \rho\frac{Dv_3}{Dt}+\frac{\partial p}{\partial z}=- \rho g,
\end{equation}
where $h$ is the fluid depth,  $({\boldsymbol v}, v_3)^T$ is the velocity field, $\boldsymbol v=(v_1,v_2)^T$ is the horizontal velocity, $v_3$ is the vertical component of the velocity, $g$ is the gravity acceleration, the divergence and the gradient are taken with respect to $x_1, x_2$ (this is denoted with index $2$); $\rho$ is the fluid density, $p$ is the pressure, $\displaystyle \frac{D}{Dt}=\frac{\partial}{\partial t}+\boldsymbol v\cdot \nabla_2+v_3\frac{\partial}{\partial z}$ is the material derivative. The standard boundary conditions are fulfilled at the free surface:
\begin{equation}
(h+b)_t+\boldsymbol v \cdot \nabla_2 (h+b)=v_3,\quad p=0,
\end{equation}
and at the bottom
\begin{equation}
b_t+\boldsymbol v \cdot \nabla_2 b=v_3.
\end{equation}
Consider the following dimensionless variables (with `tilde' sign): 
\begin{equation*}
(x_1,x_2)\rightarrow L(\tilde x_1,\tilde x_2),\;  x_3\rightarrow L \tilde x_3,\;t\rightarrow \frac{L}{\sqrt{gH}}\tilde t,
\end{equation*} 
\begin{equation*}
\boldsymbol v\rightarrow \sqrt{gH} \tilde{ \boldsymbol v}, \; v_3\rightarrow \varepsilon \sqrt{gH}\tilde v_3,\; p\rightarrow \rho g H \tilde p,\; b\rightarrow H\tilde b.
\end{equation*} 
Here the small parameter $\varepsilon=H/L$ represents the ratio of the vertical and horizontal scales. In shallow water approximation the dimensionless equations  become (we will suppress further the sign `tilde' for the  dimensionless variables):
\begin{equation}
{\rm div}_2{\boldsymbol v}+\frac{\partial v_3}{\partial z}=0, \quad
\frac{D\boldsymbol v}{Dt}+\nabla_2 p=0, \quad \varepsilon^2\frac{Dv_3}{Dt}+\frac{\partial p}{\partial z}=- 1. 
\end{equation} 
The boundary conditions do not change in dimensionless variables.

The corresponding total energy of the flow can be written as 
\begin{equation}
{\cal{E}}=\int_{-\infty}^{+\infty}\int_{-\infty}^{+\infty}\left(E-E_\infty\right)dx_1\, dx_2, \quad  E=\int_{b}^{b+h}\left(\frac{\vert\boldsymbol{v}\vert^2+\varepsilon^2 v_3^2}{2}+z\right)dz,
\label{constant}
\end{equation}
where the  constant $E_\infty$ is added to  have a  finite total energy in the class of   solutions having the same constant values at infinity ($\boldsymbol v\rightarrow {\boldsymbol 0}$, $h\rightarrow h_\infty=const$, $b\rightarrow 0$).  The incompressibility equation and kinematic boundary conditions  imply the mass conservation law in the form
\begin{equation}
h_t+{\rm div}(h\overline{\boldsymbol v})=0, \quad h\overline{\boldsymbol v}=\int_b^{b+h}{\boldsymbol v}dz.
\label{mass_part}
\end{equation} 
Here and further, we use operator ``${\rm div} $" without index '2', since the corresponding variables do not depend on $z$. In the following,  `dot' means the material derivative along the average velocity: for any function $f(t; \boldsymbol x)$ we denote 
\begin{equation}
\dot f=\frac{\partial h}{\partial t}+\overline{\boldsymbol v}\cdot \nabla_2\, f, \quad \ddot f=\left(\frac{\partial}{\partial t}+\overline{\boldsymbol v}\cdot {\boldsymbol \nabla_2}\right)^2 f.
\end{equation} 
To derive the equations, we do not need the assumption about the flow potentiality. It can be replaced by a weaker condition : the horizontal vorticity is of order $\varepsilon ^s$, with $s\, >1$ (see \cite{Barros_2007} for details). One can replace the  velocity $v_3$ by the following approximate expression : 
\begin{equation*}
v_3\approx \dot b-(z-b){\rm div}\overline{\boldsymbol v}=\dot b+\frac{z-b}{h}\dot h.
\end{equation*}
Then, up to $\varepsilon^2$ order terms  one has  \cite{Barros_2007}:
\begin{equation*}
E=\int_{b}^{b+h}\left(\frac{\vert{\boldsymbol{v}}\vert^2+\varepsilon^2 v_3^2}{2}+z\right)dz
\approx h \left(\frac{\vert\overline{\boldsymbol v}\vert^2}{2}+\frac{\varepsilon^2}{6}\left(\dot h+\frac{3}{2}\dot b\right)^2+\frac{\varepsilon^2}{8}{\dot b}^2\right)+\frac{h}{2}(2b+h).
\end{equation*}
It allows us to  write the Lagrangian in the form :
\begin{equation*}
{\cal{L}}=\int_{-\infty}^{+\infty}\int_{-\infty}^{+\infty}L\, dx_1dx_2,
\end{equation*}
with 
\begin{equation}
L= h \left(\frac{\vert\overline{\boldsymbol v}\vert^2}{2}+\frac{\varepsilon^2}{6}\left(\dot h+\frac{3}{2}\dot b\right)^2+\frac{\varepsilon^2}{8}{\dot b}^2\right)-\frac{h}{2}(2b+h).
\label{eq: general Lagrangian}
\end{equation}
In dimensional  variables, we have to put $\varepsilon=1$ and replace the term $\displaystyle \frac{h}{2}(h+2b)$ by $\displaystyle \frac{gh}{2}(h+2b)$.

Formally, a linear function of $h$ should be added into the Lagrangian to avoid the divergence of the integrals over $R^2$ (this corresponds to a specific choice of a constant $E_\infty$ in \eqref{constant}) :
	\begin{equation*}
		L= h \left(\frac{\vert\overline{\boldsymbol v}\vert^2}{2}+\frac{1}{6}\left(\dot h+\frac{3}{2}\dot b\right)^2+\frac{\varepsilon^2}{8}{\dot b}^2\right)-\frac{g(h-h_\infty)^2}{2}-ghb.
	\end{equation*}
Such  a linear term does not influence the corresponding Euler-Lagrange equations. We will ignore it and will use  \eqref{eq: general Lagrangian} instead.

The corresponding Hamilton's action between the time instants $t_0$ and $t_1$ is then
\begin{equation}
a=\int_{t_0}^{t_1}{\cal{L}} \, dt.
\label{action_part}
\end{equation}
The Euler–Lagrange equations for \eqref{action_part} can be obtained either by the method developed in \cite{Gavrilyuk_2011}, or by the classical method of Lagrange multipliers, with Lin's constraints (conservation of the Lagrangian coordinates along trajectories) \cite{Lin_1952} imposed in addition to the classical mass conservation constraint \eqref{mass_part}.
One can obtain the following closed system of equations :
\begin{subequations}
 \begin{align}
 & \frac{\partial h}{\partial t}+
     {\rm div}(h\overline{\boldsymbol v})=0,
\label{SGN_1} \\ 
 & \frac{\partial }{\partial t} (h\overline{\boldsymbol v})+
   {\rm div}\left(h \overline{\boldsymbol v}\otimes\overline{\boldsymbol v}+\left(\frac{h^2}{2}+\varepsilon^2 h^2\left(\frac{1}{2}\ddot b+
\frac{1}{3} \ddot h\right)\right){\boldsymbol I}\right)= - p\bigm|_{z=b}{\boldsymbol\nabla}b,
\label{SGN_2} 
\end{align}
with
\begin{align}
p\bigm|_{z=b}= h+\varepsilon^2 h\left(\ddot b+\frac{1}{2} \ddot h\right).
\label{SGN_3}
\end{align}
\end{subequations}
Here, as it  was  already mentioned before, `dot' means the material derivative along the depth averaged  velocity, two `dots' is the corresponding second material derivative. 
Equations admit the energy conservation law  :
\begin{equation}
\frac{\partial }{\partial t}\left(h{\cal E}\right)+{\rm div}\left(h\overline{\boldsymbol v}{\cal E}+\left(\frac{h^2}{2}+\varepsilon^2 h^2 \left(\frac{1}{2} \ddot b+\frac{1}{3} \ddot h\right)\right)\overline{\boldsymbol v}\right)
   = p\bigm|_{z=b}\frac{\partial {b}}{\partial t},
\label{16} 
\end{equation}
where
\begin{equation}
{\cal E}=\frac{\vert\overline{\boldsymbol v}\vert^2}{2}+\frac{h}{2}+b+\varepsilon^2\left(\frac{1}{6}\left(\dot h+\frac{3}{2} \dot b\right)^{2}+\frac{1}{8} \dot b^{2}\right).
\label{17} \end{equation}
Thus, in the case of a stationary bottom topography ($b=b(\boldsymbol x)$) the energy conservation law is exact. 

Now we return back to the dimensional variables (one has to put $\varepsilon =1$ and multiply the potential energy by the gravity acceleration  $g$):   

\begin{subequations}
 \label{eq:sgn-bottom}
 \begin{align}
    \label{eq:sgn-bottom-mass}
 &  \frac{\partial h}{\partial t}+
    {\rm div}(h\overline{\boldsymbol v})=0, \\
    \label{eq:sgn-bottom-mom}
 & \frac{\partial }{\partial t} (h\overline{\boldsymbol v})+
    {\rm div}\left(h \overline{\boldsymbol v}
     \otimes\overline{\boldsymbol v}+
      \left(\frac{gh^2}{2}+\frac{ h^2}{3}
      \left( \ddot h+\frac{3}{2}\ddot b\right)\right){\boldsymbol I}
      \right)= - p\bigm|_{z=b}{\boldsymbol\nabla}b, \\
    \label{eq:sgn-bottom-eng}
 & \frac{\partial }{\partial t}\left(h{\cal E}\right)+
    {\rm div}\left(h\overline{\boldsymbol v}{\cal E}+
    \left(\frac{gh^2}{2}+\frac{ h^2}{3}
     \left( \ddot h+\frac{3}{2}\ddot b\right)\right)
      \overline{\boldsymbol v}\right)
      = p\bigm|_{z=b}\frac{\partial {b}}{\partial t},
 \end{align}
with
\begin{align}      
   p\bigm|_{z=b} & 
   = gh+ \frac{h}{2}\left( \ddot h+ \frac{3}{2}\ddot b+\boxed{\frac{1}{2}\ddot b}\, \right), \\
  {\cal E} & =
    \frac{\vert\overline{\boldsymbol v}\vert^2}{2}+g\left(\frac{h}{2}+b\right)+\left(\frac{1}{6}\left(\dot h+\frac{3}{2} \dot b\right)^{2}+\boxed{\frac{1}{8} \dot b^{2}}\, \right).
\label{energy_color}
\end{align}
\end{subequations}
Such a form of the  Serre-Green-Naghdi equations \cite{Serre_1953,GN_1976} can be found, for example, in  \cite{Pogutse_1987,Liapidevskii_Gavrilova_2008,Li_2014,  Busto_2021}. In particular, in \cite{Busto_2021} the derivation of these equations from Hamilton's principle is variational formulation is given.

The boxed terms  highlight the additional contributions. If they are omitted, we obtain what we call the {\it mild bottom approximation}: the terms linear in  $\dot b$
in the energy equation are retained, whereas the  
$\dot b^2$ terms may be either retained or neglected. This procedure must be consistent with both the momentum and energy equations. It corresponds  to approximating the exact Lagrangian \eqref{eq: general Lagrangian} of the SGN equations as follows
 \cite{Busto_2021} :
\begin{equation}
L(\overline{\boldsymbol  v}, h,  \dot h, b, \dot b)=\left(h \left(\frac{\vert\overline{\boldsymbol v}\vert^2}{2}+\frac{\varepsilon^2}{6}\left(\dot h+\frac{3}{2}\dot b\right)^2\right)-\frac{gh}{2}(h+2b)\right).
	\label{exact_Lagrangian_mild bottom}
\end{equation} 
Within the variational framework, this procedure is consistent: the choice \eqref{exact_Lagrangian_mild bottom}  automatically cancels the `boxed' terms both in the definition of $p\vert_{z=b}$
and in the energy \eqref{energy_color}.

In \cite{Busto_2021}, a hyperbolic version  of the SGN equations for In \cite{Busto_2021}, a hyperbolic version of the SGN equations is derived for the ``mild bottom approximation'' Lagrangian \eqref{exact_Lagrangian_mild bottom} by means of the augmented Lagrangian method \cite{Favrie_2017}. The corresponding augmented Lagrangian denoted by $\displaystyle \hat L$  is defined as 
\begin{equation}
	{\hat L}(\overline{\boldsymbol v}, h, \eta, \dot\eta,\dot b, b)=h \left(\frac{\vert{\overline{\boldsymbol  v}}\vert^2}{2}+\frac{1}{6}\left(\dot\eta+\frac{3}{2}\dot b\right)^2-\frac{g}{2}\left(h+2b\right)-\frac{\lambda}{6}\left(\frac{\eta}{h}-1\right)^2 \right).
\end{equation}
Here, $\lambda$  is a penalty parameter. The fluid layer depth $h$  is approximated by a new variable $\eta$ , and the two become equal as the penalty parameter $\lambda$ tends to infinity. This approach allows us to replace the dispersive system of equations by a quasi-linear hyperbolic system of equations \cite{Favrie_2017,tkachenko2022extended,Busto_2021,Gavrilyuk_Shyue_2022,Gavrilyuk_2025}.  The augmented Lagrangian approach has been justified in particular for the SGN equations over a flat bottom \cite{Duchene_2019}.
Here, we aim to cover the general case, also accounting for surface tension effects.

\section{The hyperbolic SGN equations  with capillary effects : general case }
We will now propose an augmented  Lagrangian for the  general case \eqref{eq: general Lagrangian}  without the hypothesis of `mild approximation'. We also   added directly into the general extended Lagrangian additional term related to  capillary effects.    The Lagrangian is 
\begin{equation}
  {\hat L}(\overline{\boldsymbol v}, h, \eta, \dot\eta,\nabla\eta,  \zeta,\dot\zeta, \nabla\zeta, b)=h \left(\frac{\vert{\overline{\boldsymbol v}}\vert^2}{2}+\frac{\dot \eta^2}{6}+\frac{1}{2}\dot{\eta}\,\dot{\zeta}
	+\frac{\dot{\zeta}^2}{2}\right)
\end{equation}
\begin{equation*}
-\frac{gh}{2}(h+2b)-\frac{\lambda h}{6}\left(\frac{\eta}{h}-1\right)^2-\frac{\mu}{8}(\zeta-b)^2 - \frac{\sigma}{\rho}\left(\sqrt{1+\vert\nabla(\eta+\zeta)\vert^2}-1\right).
\end{equation*}
Here $\rho$ is a constant fluid density, and $\sigma$ is a surface tension coefficient. Also, we added a new large penalty parameter $\mu$ for an approximation of the bottom topography  $z=b(\boldsymbol x)$ :  $b$  is now approximated by a new variable $\zeta$. The position of the free surface is given by $\zeta+\eta$. The last term  in the augmented  Lagrangian describes the surface energy contribution. It depends on the  deviation of the free surface from a plane $z=const$.  The state of the system is thus characterized by two types of variables  : a set of variables describing mean flow : $h, \, \overline{\boldsymbol v}$,  and instantaneous values $ \eta, \, \zeta $, approximately characterizing the free surface and bottom positions, respectively.  
We present the Lagrangian in the form 
\begin{equation}
	{\hat L}(\overline{\boldsymbol v}, h, \eta, \dot\eta,\nabla(\eta+\zeta),  \zeta,\dot\zeta, b)=h \frac{\vert{\overline{\boldsymbol v}}\vert^2}{2}-W	( h, \eta, \dot\eta,\nabla(\eta+\zeta),  \zeta,\dot\zeta, b), 
	\label{full_capillary_lagrangian}
\end{equation}
with
\begin{equation}
W( h, \eta, \dot\eta,\nabla(\eta+\zeta),  \zeta,\dot\zeta, b)=	-h \left(\frac{\dot \eta^2}{6}+\frac{1}{2}\dot{\eta}\,\dot{\zeta}
+\frac{\dot{\zeta}^2}{2}\right)
\label{eq: full_capillary_potential}
\end{equation}
\begin{equation*}
	+\frac{gh}{2}(h+2b)+\frac{\lambda h}{6}\left(\frac{\eta}{h}-1\right)^2+ \frac{\mu}{8}(\zeta-b)^2 +\frac{\sigma}{\rho}\left(\sqrt{1+\vert\nabla(\eta+\zeta)\vert^2}-1\right).
\end{equation*}
The bottom is assumed to be stationary : $b(\boldsymbol x)$ is a given function. 	Consider the following abstract Lagrangian:
\begin{equation*}
	\hat{\mathcal{L}} = \int_{R^2} \left(\frac{ h\left| \overline{\boldsymbol{v}}\right|^2 }{ 2 } - W(h, \eta,\dot{\eta},\nabla \eta, \zeta, \dot\zeta, \nabla \zeta, b) \right)d x_{1}d x_{2}. 
\end{equation*}
The corresponding action functional is
\begin{equation}
	a = \int\limits_{t_0}^{t_1} \hat{\mathcal{L}} \,dt.
	\label{action}
\end{equation}
 The variations of $\eta$ and $\zeta$ are independent. This  gives us the classical Euler-Lagrange  equations:
\begin{equation}
\frac{\partial W}{\partial \eta}-\frac{\partial}{\partial t}\left(\frac{\partial W}{\partial \dot\eta}\right)-{\rm div}\left(\frac{\partial W}{\partial \dot\eta}\overline{\boldsymbol v}+\frac{\partial W}{\partial \nabla(\eta+\zeta)}\right)=0, 
\label{variation_eta}
\end{equation} 
\begin{equation}
	\frac{\partial W}{\partial \zeta}-\frac{\partial}{\partial t}\left(\frac{\partial W}{\partial \dot\zeta}\right)-{\rm div}\left(\frac{\partial W}{\partial \dot\zeta}\overline{\boldsymbol v}+\frac{\partial W}{\partial \nabla(\eta+\zeta)}\right)=0.
	\label{variation_zeta}
\end{equation}
In the case \eqref{eq: full_capillary_potential}, the explicit form of \eqref{variation_eta}--\eqref{variation_zeta}  is:
\begin{equation}
\frac{\partial }{\partial t}\left(h\left(\dot\eta+\frac{3}{2}\dot\zeta
\right)\right)+{\rm div}\left(h\overline{\boldsymbol v}\left(\dot\eta+\frac{3}{2}\dot\zeta
\right)\right)-{\rm div}\left(\frac{3\sigma}{\rho}\frac{\nabla(\eta+\zeta)}{\sqrt{1+\vert\nabla(\eta+\zeta)\vert^2}}\right)+\lambda\left(\frac{\eta}{h}-1\right)=0, 
\label{first}
\end{equation}
and 
\begin{equation}
\frac{\partial }{\partial t}\left(h\left(\dot\zeta+\frac{1}{2}\dot\eta
\right)\right)+{\rm div}\left(h\overline{\boldsymbol v}\left(\dot\zeta+\frac{1}{2}\dot\eta
\right)\right)-{\rm div}\left(\frac{\sigma}{\rho}\frac{\nabla(\eta+\zeta)}{\sqrt{1+\vert\nabla(\eta+\zeta)\vert^2}}\right)+\frac{\mu}{4}(\zeta-b)=0.	
	\label{second}
\end{equation}
Another   equivalent conservative form of \eqref{variation_eta} and \eqref{variation_zeta} separating second derivatives $\ddot\eta$ and $\ddot\zeta$ is
\begin{equation}
\frac{\partial }{\partial t}\left(h\dot\eta
\right)+{\rm div}\left(h\overline{\boldsymbol v}\dot\eta\right)-{\rm div}\left(\frac{6\sigma}{\rho}\frac{\nabla(\eta+\zeta)}{\sqrt{1+\vert\nabla(\eta+\zeta)\vert^2}}\right)+	4\lambda\left(\frac{\eta}{h}-1\right)-\frac{3\mu}{2}(\zeta-b)=0,
\label{eq: bad_eta}
\end{equation}
\begin{equation}
\frac{\partial }{\partial t}\left(h\dot\zeta
\right)+{\rm div}\left(h\overline{\boldsymbol v}\dot\zeta\right)+{\rm div}\left(\frac{2\sigma}{\rho}\frac{\nabla(\eta+\zeta)}{\sqrt{1+\vert\nabla(\eta+\zeta)\vert^2}}\right)-	2\lambda\left(\frac{\eta}{h}-1\right)+\mu(\zeta-b)=0.
	\label{eq: bad_zeta}
\end{equation}
Indeed, combining them, one obtains \eqref{first} and \eqref{second}. 

We show below that the form \eqref{variation_eta}--\eqref{variation_zeta} (or, equivalently, \eqref{first}--\eqref{second}),  is preferable from the numerical point of view. Roughly speaking,  resolution of \eqref{eq: bad_eta}--\eqref{eq: bad_zeta} gives a right wave profile, but a wrong  wave velocity as it usually happens when different conservative forms of the governing equations are used.

A  conservative quasi-linear  form for  \eqref{eq: bad_eta}--\eqref{eq: bad_zeta} written separately for the evolution of $\eta$ and $\zeta$ is as  follows. We  
introduce 
$w=\dot\eta$, $\boldsymbol p=\nabla\eta$,  $\xi=\dot\zeta$ and $\boldsymbol q=\nabla\zeta$.
Then the coupled system of equations for $\eta$, $w$, $\boldsymbol{p}$, $\zeta$, $\xi$, $\boldsymbol{q}$ is  :
\begin{equation}
 \begin{aligned}
 & (h\eta)_t+{\rm div}(h\overline{\boldsymbol{v}}\eta)=hw, \\
 & (hw)_t+{\rm div}(h\overline{\boldsymbol{v}}w) -
    \displaystyle{\rm div}\left(\frac{6\sigma}{\rho}\frac{\boldsymbol p+\boldsymbol q}{\sqrt{1+\vert\boldsymbol p+
     \boldsymbol q\vert^2}}\right) \\
    & \hskip 1.0in +	4\lambda\left(\frac{\eta}{h}-1\right)-\frac{3\mu}{2}(\zeta-b)=0,\\
 & \boldsymbol p_t+\nabla\left(\boldsymbol p\cdot\overline{\boldsymbol v}-w \right) =0, \quad {\rm curl \, (\boldsymbol p)}=0. 
 \end{aligned}
\label{eq: eta}
\end{equation}

\begin{equation}
 \label{eq: zeta}
 \begin{aligned}
 & (h\zeta)_t+{\rm div}(h\overline{\boldsymbol{v}}\zeta)=h\xi, \\
 & (h\xi)_t+{\rm div}(h\overline{\boldsymbol{v}}\xi)+\displaystyle{\rm div}\left(\frac{2\sigma}{\rho}\frac{\boldsymbol p+\boldsymbol q}{\sqrt{1+\vert\boldsymbol p+\boldsymbol q\vert^2}}\right)\\
  & \hskip 1.0in
   -2\lambda\left(\frac{\eta}{h}-1\right)+\mu(\zeta-b)=0, \\
  & \boldsymbol q_t+\nabla\left(\boldsymbol q\cdot\overline{\boldsymbol v}-\xi \right) =0, \quad {\rm curl (\boldsymbol q)}=0.
 \end{aligned}
\end{equation} 

The  momentum equation is in the  form (see Appendix \ref{Appendix1} for details) :
\begin{equation*}
	\left(h\overline{\boldsymbol{v}}\right)_t+{\rm div}\left(h\overline{\boldsymbol{v}}\otimes \overline{\boldsymbol{v}}+\left(hW_h-W\right)\boldsymbol{I}+\frac{\partial W}{\partial \nabla \eta}\otimes \nabla\eta+\frac{\partial W}{\partial \nabla\zeta}\otimes \nabla\zeta\right)+W_b\nabla b =0.
\end{equation*}
Using the fact that in our case $W$ depends only on $\nabla\eta+\nabla\zeta$, one has 
\begin{equation*}
\frac{\partial W}{\partial \nabla \eta}=\frac{\partial W}{\partial \nabla \zeta}=\frac{\partial W}{\partial \left(\nabla \eta+\nabla\zeta\right)}, 
\end{equation*} 
we get the momentum equation in the final form :
\begin{equation}
(h\overline{\boldsymbol v})_t+{\rm div}\left(h\overline{\boldsymbol v}\otimes h\overline{\boldsymbol v}+(hW_h-W)\boldsymbol{I}+\frac{\partial W}{\partial (\boldsymbol p+\boldsymbol q)}\otimes (\boldsymbol p+\boldsymbol q)\right)+\frac{\partial W}{\partial b}\nabla b=0,
\label{fourth}   
\end{equation} 
with 
\begin{equation*}
P=hW_h-W=\frac{gh^2}{2}-\frac{\lambda\eta}{3}\left(\frac{\eta}{h}-1\right),\quad P_h=gh+\frac{\lambda}{3}\left(\frac{\eta}{h}\right)^2, \quad P_\eta=-\frac{\lambda}{3}\left(2\frac{\eta}{h}-1\right),
\end{equation*} 
\begin{equation*}
\boldsymbol p=\nabla\eta, \quad \boldsymbol q=\nabla\zeta, \quad 	W_b=gh-\frac{\mu}{4}(\zeta-b),
\end{equation*}
\begin{equation*}
\frac{\partial W}{\partial (\boldsymbol p+\boldsymbol q)}\otimes (\boldsymbol p+\boldsymbol q)=\frac{\sigma}{\rho}\frac{(\boldsymbol p+\boldsymbol q)\otimes(\boldsymbol p+\boldsymbol q)}{\sqrt{1+\vert\boldsymbol p+\boldsymbol q\vert^2}}. 
\end{equation*}
Complemented by the mass conservation law~\eqref{SGN_1},
the equations~\eqref{variation_eta}--\eqref{variation_zeta} 
(or \eqref{eq: eta}--\eqref{eq: zeta}) and~\eqref{fourth} form 
a final system of equations with capillarity effects without 
mild bottom approximation hypothesis.  

We remark that the surface tension effects enter into our model only by the sum $\boldsymbol{p}+\boldsymbol{q}$. The equation for $\boldsymbol{p}+\boldsymbol{q}$ is obtained  by summing equations for $\boldsymbol p$ and $\boldsymbol q$ : 
\[
	(\boldsymbol{p}+\boldsymbol{q})_t+\nabla\left(	(\boldsymbol{p}+\boldsymbol{q})\cdot \overline{\boldsymbol v}-w-\xi\right)=0, \quad {\rm curl}\, 	(\boldsymbol{p}+\boldsymbol{q})=0.
\]
Let us denote $\boldsymbol r=\boldsymbol p +\boldsymbol q$. One has then 
\[
\boldsymbol r_t+\nabla\left(\boldsymbol r\cdot \overline{\boldsymbol v}-w-\xi\right)=0, \quad {\rm curl}\, \boldsymbol r=0.
\]
We put the governing equations  together
\begin{subequations}
 \label{eq:sgnh-topo}
\begin{align} 
 & h_t+{\rm div }\left(h\overline{\boldsymbol v}\right)=0, 
    \label{eq:m} \\
 & \left(h\overline{\boldsymbol{v}}\right)_t+
   {\rm div}\left(h\overline{\boldsymbol{v}}\otimes \overline{\boldsymbol{v}}+
    \left(hW_h-W\right)\boldsymbol{I}+\frac{\partial W}{\partial \boldsymbol r}\otimes \boldsymbol r\right)+W_b\nabla b =0,
    \label{eq:mom}  \\
 & \dot\eta=w, \\
 &  h\dot w -{\rm div}\left(\frac{6\sigma}{\rho}\frac{\boldsymbol r}{\sqrt{1+\vert\boldsymbol r\vert^2}}\right)+4\lambda\left(\frac{\eta}{h}-1\right)-\frac{3\mu}{2}(\zeta-b)=0, 
		\label{eq:eta_1} \\
 & \dot \zeta=\xi, \\
 & h\dot \xi+{\rm div}\left(\frac{2\sigma}{\rho}\frac{\boldsymbol r}{\sqrt{1+\vert\boldsymbol r\vert^2}}\right)-2\lambda\left(\frac{\eta}{h}-1\right)+\mu(\zeta-b)=0,
		\label{eq:zeta_1} \\
 & \boldsymbol r_t+\nabla\left(\boldsymbol r\cdot \overline{\boldsymbol v}-w-\xi\right)=0, \quad {\rm curl}\boldsymbol r=0.
		\label{eq: R}
 \end{align}
The capillarity tensor is in the form 
\begin{align}
\frac{\partial W}{\partial \boldsymbol r}\otimes \boldsymbol r=
  \frac{\sigma}{\rho}\frac{\boldsymbol r\otimes\boldsymbol r}
   {\sqrt{1+\vert\boldsymbol r\vert^2}}.
\end{align}
\end{subequations}

\section{Hyperbolicity study
         \label{sec:sgnh-hyp}}
Here we study the hyperbolicity of the governing 
equations~\eqref{eq:sgnh-topo}. 
Since we would employ the fractional step method for numerical
computations, without loss of generality,
we consider the one-dimensional case as an example.
For that, it is simpler to use a non-conservative formulation with the
primitive variables
$\breve{\pmb{q}} = (h, \, \overline{v}, \, \eta,
     \,  w,\,  \zeta,\,  \xi,\,  r)$.
The corresponding equations 
(without right-hand side which is not necessary for 
the eigenstructure analysis) are :
\[
 \begin{aligned}
 & h_t+\overline{v}h_x+h\overline{v}_x=0, \\
 & \overline{v}_t+\overline{v}\, \overline{v}_x+
    \frac{P_h}{h}h_x+\frac{P_\eta}{h}\eta_x+
    \frac{\sigma}{\rho h}\frac{r(2+r^2)}{(1+r^2)^{3/2}}r_x=0, \\
 & \eta_t+\overline{v}\eta_x=0, \\
 & w_t+\overline{v}\, w_x-
    6\frac{\sigma}{\rho h}\frac{1}{(1+r^2)^{3/2}}r_x=0, \\
 & \zeta_t+\overline{v}\,\zeta_x=0, \\
 & \xi_t+\overline{v}\,\xi_x+
   2\frac{\sigma}{\rho h}\frac{1}{(1+r^2)^{3/2}}r_x=0, \\
 & r_t+\overline{v}\, r_x+r\, \overline{v}_x-w_x-\xi_x=0, 
 \end{aligned}
\]
where $r = p+q$.
The system is
\begin{equation*} 
 \breve{\pmb{q}}_t+
    \mathcal{B}(\breve{\pmb{q}})\,
    \breve{\pmb{q}}_x=0,
\end{equation*}
with 
\begin{equation}
\mathcal{B} = 
 \begin{pmatrix}
   \overline{v} & h & 0 & 0 & 0 & 0 & 0\\ 
    \displaystyle\frac{c^2}{h} &\overline{v}  & 
    -\displaystyle \frac{\lambda}{3h}\left(\frac{2\eta}{h}-1\right) & 
   0 & 0 & 0 & \mathcal{B}_{27} \\
	0 & 0 & 	\overline{v} & 0 & 0 & 0 & 0 \\ 
	0 & 0 & 0 &	\overline{v} & 0 & 0 & 
  \mathcal{B}_{47} \\
	0 & 0 & 0 & 0 &\overline{v} & 0& 0\\ 
	0 & 0 & 0 & 0 &0 &\overline{v} & \mathcal{B}_{67} \\
	0 & r & 0 & -1& 0 &-1 &\overline{v}
	\end{pmatrix}.
\end{equation}
Here, we have 
\[
 \begin{aligned}
  \mathcal{B}_{27} = 
   \frac{\sigma}{\rho}\frac{r(2+r^{2})}{(1+r^2)^{3/2}}, \quad
  \mathcal{B}_{47} = -6 \frac{\sigma}{\rho h} 
            \frac{1}{(1+r^{2})^{3/2}}, \quad
  \mathcal{B}_{67}  = 2 \frac{\sigma}{\rho h} 
            \frac{1}{(1+r^{2})^{3/2}}, 
 \end{aligned}
\]
and
\[
   c^2=P_h=gh+\frac{\lambda \eta^2}{3h^2}.
\]
The characteristic polynomial 
${\rm det}(\mathcal{B} -a \boldsymbol I)=0$ is :
\begin{equation*}
 (\overline{v}-a)^3\left((\overline{v}-a)^4-(\overline{v}-a)^2 (\alpha+\beta+c^2)+\alpha c^2\right)=0,  
\end{equation*}
with 
\begin{equation*}
	\alpha=\frac{4\gamma}{h(1+r^2)^{3/2}}, \quad \beta=\frac{\gamma r^2(2+r^2)}{h(1+r^2)^{3/2}}, \quad \gamma=\frac{\sigma}{\rho}. 
\end{equation*}
The eigenvalues are 
\begin{equation*}
	a_{1,2,3}=\overline{v}, \quad 
   a_{4}=\overline{v}-c_w, \quad a_{5}=\overline{v}+c_w, \quad 
   a_{6}=\overline{v}-c_s, \quad a_{7}=\overline{v}+c_s,
\end{equation*}
where
\[
 \begin{aligned}
  c_s^2 & =\frac{\alpha+\beta+c^2 - \sqrt{(\alpha+\beta+c^2)^2-4\alpha\, c^2}}{2}, \\
  c_w^2 & = \frac{\alpha+\beta+c^2 + \sqrt{(\alpha+\beta+c^2)^2-4\alpha\, c^2}}{2}.
\end{aligned}
\]
Here the index $s$ means ``surface (tension)", and the index $w$ means ``(water) waves". The right eigenvectors $\boldsymbol{r}_{1,2,3}$ corresponding to the multiple  eigenvalue $a=\overline{v}$ are  	
\[
 \begin{aligned}
  \boldsymbol{r}_1 & = \left (0, 0, 0, -1, 0, 1, 0 \right )^T, \\
  \boldsymbol{r}_2 & = \left(0, 0, 0, 0, 1,  0, 0 \right)^T, \\
  \boldsymbol{r}_3 & = \left(\displaystyle\frac{\lambda}{3c^2}
     \left(\frac{2\eta}{h}-1\right), 0, 1, 0, 0, 0, 0\right)^T.
 \end{aligned}
\]
To compute other eigenvectors, consider the  linear  system 
\[
\left(\mathcal{B}-(\overline{v}+C_p) \boldsymbol I\right) 
   \boldsymbol r_{p}=0, \quad 
  \boldsymbol r_{p} = (x_1,x_2,x_3,x_4,x_5,x_6,x_7)^T.
\]
Here $C_p$ will be taken as $\pm c_s$ and $\pm c_w$. One has 
\[
  \mathcal{B}-(\overline{v}+C_p) \boldsymbol I=
   \begin{pmatrix}
	-C_p & h & 0 & 0 & 0 & 0 & 0 \\ 
	\displaystyle\frac{c^2}{h} &-C_p & 
    -\displaystyle \frac{\lambda}{3h}\left(\frac{2\eta}{h}-1\right) 
    & 0 & 0 & 0 & \mathcal{B}_{27} \\
		0 & 0 & -C_p & 0 & 0 & 0 & 0 \\ 
		0 & 0 & 0 &	-C_p & 0 & 0 & 
     \mathcal{B}_{47} \\
	0 & 0 & 0 & 0 &	-C_p & 0 & 0 \\ 
  0 & 0 & 0 & 0 &0 &-C_p& \mathcal{B}_{67} \\
		0 & r & 0 & -1& 0 &-1 &-C_p
	\end{pmatrix}.
\]
It implies
\[
 \boldsymbol r_{p} =(x_1,x_2,x_3,x_4,x_5,x_6,x_7)^T,
\]
with
\[
 \begin{aligned}
  x_1 & = 
   \frac{h}{C_p}x_2= 
   \left(C_p^2-4\displaystyle\frac{\sigma}{\rho h}
    \frac{1}{(1+r^2)^{3/2}}\right)\frac{h}{r\, C_p^2}\, x_7, \\
  x_2 & =
   \left(C_p^2-4\displaystyle\frac{\sigma}{\rho h}
    \frac{1}{(1+r^2)^{3/2}}\right)\frac{1}{r\, C_p}\, x_7, \\
  x_3 & =0, \\  
  x_4 & =-6\displaystyle\frac{\sigma}{\rho h}\frac{1}
    {(1+r^2)^{3/2}}\frac{1}{C_p}x_7, \\
  x_{5} & = 0, \\
  x_6 & = 2\displaystyle\frac{\sigma}{\rho h}\frac{1}
       {(1+r^2)^{3/2}}\frac{1}{C_p}x_7.
 \end{aligned}
\]
One can choose, for example, $x_7=1$. The equations are thus
hyperbolic  provided that $C_{p} \ne 0$ and $r \ne 0$.  Obviously, $C_p > 0$ if $\sigma>0$.

\section{Numerical method}

To solve the one-dimensional hyperbolic SGN 
equations~\eqref{eq:sgnh-topo}
with capillarity over topography numerically,  
we are interested in a quasi-conservative system 
with the state variables
$\displaystyle{\pmb{q} = (h, \, h \overline{v}, \, h \eta, \, h w, 
\, \zeta, \, \xi, \, r, \, b)}^{T}$ as:
\begin{subequations}
  \label{eq:sgnh-topo-1d}
 \begin{align} 
    & h_{t} + \left ( h \overline{v} \right )_{x} = 0, 
     \label{eq:sgnh-topo-1d-mass} \\ 
    & \left ( h \overline{v} \right )_{t} + 
      \left (
     h\overline{v}^{2} + P +
   \frac{\sigma}{\rho} \frac{r}{\sqrt{1+r^{2}}} 
           \right )_{x} = -\left (
      gh -
   \frac{\mu}{4} \left (\zeta - b \right )
        \right ) b_{x}, 
     \label{eq:sgnh-topo-1d-mom} \\
   & \left (h \eta \right )_{t} +  
     \left ( h\eta \overline{v} \right )_{x} = hw, \\ 
   & \left ( h w \right )_{t} + 
     \left (  h w \overline{v} - 
    \frac{6\sigma}{\rho}\frac{r}{\sqrt{1+r^{2}}}
     \right )_{x} =  
        -4\lambda
       \left(\frac{\eta}{h}-1\right)+
      \frac{3\mu}{2} \left (\zeta-b \right ), \\
   & \zeta_{t} + \overline{v} \zeta_{x} = \xi, 
      \label{eq:sgnh-topo-1d-zeta} \\ 
   & \xi_{t} + \overline{v} \xi_{x} + \frac{1}{h} \left (
     \frac{2\sigma}{\rho}\frac{r}{\sqrt{1+r^{2}}}
                        \right )_{x} = 
    \frac{1}{h} \left (
    2\lambda
    \left(\frac{\eta}{h}-1\right)- \
    \mu \left (\zeta-b \right ) \right ),  
     \label{eq:sgnh-topo-1d-xi} \\ 
   &  r_{t} + \left ( r \overline{v}-w - \xi \right )_{x} = 0, \\
   & b_{t} = 0.
 \end{align}
\end{subequations}
%We note that alternatively we can replace the variables
%$\zeta$ and $\xi$ in $\pmb{q}$ by the variables
%$h \zeta$ and $h \xi$, and rewrite~\eqref{eq:sgnh-topo-1d} 
%into a slightly different system, where its homogeneous part 
%without the topography and relaxation terms is conservative.
%As far as the numerical discretization is concerned,
%there is no difficulty to apply each of the formulations 
%as the model equations
%to the numerical method described below.
%
For the numerical resolution of the hyperbolic
SGN equations~\eqref{eq:sgnh-topo-1d}, we use a fractional-step
approach developed previously
in~\cite{Favrie_2017,Busto_2021,tkachenko2022extended,Gavrilyuk_Shyue_2022,Gavrilyuk_Nkonga_Shyue_2024}. 
In the algorithm, at each time step, 
we alternate between by solving
the hyperbolic part of the system (the hyperbolic step):
\begin{subequations}
  \label{eq:sgnh-topo-1d-hyp}
 \begin{align} 
    & h_{t} + \left ( h \overline{v} \right )_{x} = 0, \\ 
    & \left ( h \overline{v} \right )_{t} + 
      \left (
     h\overline{v}^{2} + P +
   \frac{\sigma}{\rho} \frac{r}{\sqrt{1+r^{2}}} 
           \right )_{x} = -\left (
      gh -
   \frac{\mu}{4} \left (\zeta - b \right )
        \right ) b_{x}, \\
   & \left (h \eta \right )_{t} +  
     \left ( h\eta \overline{v} \right )_{x} = 0, \\ 
   & \left ( h w \right )_{t} + 
     \left (  h w \overline{v} - 
    \frac{6\sigma}{\rho}\frac{r}{\sqrt{1+r^{2}}}
     \right )_{x} = 0, \\
   & \zeta_{t} + \overline{v} \zeta_{x} = 0,  \\ 
   & \xi_{t} + \overline{v} \xi_{x} + \frac{1}{h} \left (
     \frac{2\sigma}{\rho}\frac{r}{\sqrt{1+r^{2}}}
                        \right )_{x} = 0, \\ 
   & r_{t} + \left ( r \overline{v}-w - \xi \right )_{x} = 0, \\
   & b_{t} = 0 
 \end{align}
\end{subequations}
over a time step $\Delta t$, and the ODE system (the relaxation step):
\begin{subequations}
  \label{eq:sgnh-1d-ode}
 \begin{align}
    h_{t} & = 0, \\
    \left ( h \overline{v} \right )_{t} & = 0, \\
    \left (h \eta \right )_{t} & = hw, \\
    \left (h w \right )_{t} & = 
        -4\lambda
       \left(\frac{\eta}{h}-1\right)+
      \frac{3\mu}{2} \left (\zeta-b \right ), \\
   \zeta_{t} & = \xi,  \\ 
   \xi_{t} & =
    \frac{1}{h} \left (
    2\lambda
    \left(\frac{\eta}{h}-1\right)- 
    \mu \left (\zeta-b \right ) \right ),  \\ 
     r_{t} & = 0, \\
     b_{t} & = 0  
 \end{align}
\end{subequations}
using the initial data from the previous step and
the same time step. Next, we describe each step in detail. 

\subsection{The hyperbolic step}

To find approximate solutions of~\eqref{eq:sgnh-topo-1d-hyp}
in the hyperbolic step,
we use a state-of-the-art high-order wave propagation method
for hyperbolic systems 
(cf.~\cite{ketcheson:hyp06,ketcheson:tswave}).
This method has been applied to a class of dispersive
wave problems (cf.~\cite{gnst:sgn2020,Gavrilyuk_Shyue_2022,sg-kms:sgn2d-jhe,Gavrilyuk_Nkonga_Shyue_2024,dhm:gsgn-solitary-mean}),
and in other instances
of practical importance (cf.~\cite{shyue-xiao:thinc-jcp2014}).
For simplicity, we describe the method on
a uniform grid of $M$ cells with fixed
mesh spacing ${\Delta x}$ in which
the value $\pmb{Q}_{j}(t)$ 
approximates the cell average of
the solutions $\pmb{q}$
over the grid cell $C_{j}$: $x \in [x_{j-1/2}, x_{j+1/2}]$
at time $t$,
\[
   \pmb{Q}_{j}(t) 
    \approx \frac{1}{\Delta x} 
    \int_{x_{j-1/2}}^{x_{j+1/2}} 
       \pmb{q}(x,t) \; dx. 
\]

Let $\pmb{Q}(t) = \left ( \pmb{Q}_{1}(t), \pmb{Q}_{2}(t), 
                \ldots, \pmb{Q}_{M}(t) \right )^{T}$
be the vector of the approximate solution
of~\eqref{eq:sgnh-topo-1d-hyp} at time $t$, and
$\mathcal{L}(\pmb{Q}(t)) = 
 \left ( \mathcal{L}(\pmb{Q}_{1}(t)), 
    \mathcal{L}(\pmb{Q}_{2}(t)), 
     \ldots, \mathcal{L}(\pmb{Q}_{M}(t)) \right )^{T}$ be
the associated spatial-discretization vector.
Then the semi-discrete version of the wave-propagation method is
a method-of-lines discretization of~\eqref{eq:sgnh-topo-1d-hyp}
that can be written as a system of ODEs
\begin{subequations}
 \label{eq:semi-discrete-1d}
 \begin{align}
 \label{eq:semi-discrete-1d-eq}
  \frac{\partial \pmb{Q}(t)}{\partial t}  =
   \mathcal{L} \left (\pmb{Q}(t) \right ),
\end{align}
where each component of
$\mathcal{L}(\pmb{Q}(t))$ is defined by
\begin{align}
 \label{eq:spatial-discrete-1d}
  \mathcal{L}\left( \pmb{Q}_{j}(t) \right ) =
    -\frac{1}{\Delta x} \left (
         \mathcal{A}^{+} \Delta \pmb{Q}_{j-1/2} +
         \mathcal{A}^{-} \Delta \pmb{Q}_{j+1/2} +
         \mathcal{A} \Delta \pmb{Q}_{j} \right )
\end{align}
\end{subequations}
for $j=1,2,\ldots, M$.
Here $\mathcal{A}^{+} \Delta \pmb{Q}_{j-1/2}$ and
$\mathcal{A}^{-} \Delta \pmb{Q}_{j+1/2}$,
are the right- and left-moving fluctuations,
respectively, that are entering into the grid cell, and
$\mathcal{A} \Delta \pmb{Q}_{j}$ is
the total fluctuation within $C_{j}$.
To determine these fluctuations,
we need to solve Riemann problems.

Consider the fluctuations
$\mathcal{A}^{\pm} \Delta \pmb{Q}_{j-1/2}$
arising from the edge
between cells $C_{j-1}$
and $C_{j}$,
for example. This amounts to solving the Cauchy problem
for~\eqref{eq:sgnh-topo-1d-hyp} 
with the piecewise constant initial data at a given time $t_{0}$ :
\begin{equation}
 \label{eq:rp-data}
   \pmb{q} \left(x, t_{0} \right ) =
       \left \{
         \begin{array}{ll}
            \pmb{q}_{j-1/2}^{L} &
              \text{if} \; \; x < x_{j-1/2}, \\
            \pmb{q}_{j-1/2}^{R} & 
              \text{if} \; \; x > x_{j-1/2}.
         \end{array}
                          \right.
\end{equation}
Here $\pmb{q}_{j-1/2}^{L} = 
  \lim_{x \rightarrow x_{(j-1/2)^{-}}} \tilde{\pmb{q}}_{j-1}(x)$ 
and $\pmb{q}_{j-1/2}^{R} = 
  \lim_{x \rightarrow x_{(j-1/2)^{+}}} 
   \tilde{\pmb{q}}_{j}(x)$ 
are the interpolated states obtained by taking limits of the
reconstructed piecewise-continuous function $\tilde{\pmb{q}}_{j-1}(x)$ 
or $\tilde{\pmb{q}}_{j}(x)$ (each of them can be determined by applying
a standard interpolation scheme to the set of
discrete data $\{ \pmb{Q}_{j}(t_{0}) \}$,
see~\cite{bouchut:hypbook,leveque:hypbook,shu:weno-siamrev09}
for more details)
to the left and right of the cell edge at $x_{j-1/2}$, 
respectively.

Because of the ease to handle the bottom topography term,
here we are interested in an approximate linearized 
characteristic-based solver for the numerical resolution
of the Riemann problem (cf.~\cite{Busto_2021,sg-kms:sgn2d-jhe}).
For that, we first
write~\eqref{eq:sgnh-topo-1d-hyp} as a quasi-linear system of equations
\begin{subequations}
 \label{eq:sgnh-topo-1d-hyp-quasi}
 \begin{align}
 \label{eq:sgnh-topo-1d-hyp-quasi-pde}
  \pmb{q}_{t} + \mathcal{A}(\pmb{q})\, \pmb{q}_{x} = 0
\end{align}
with
\begin{align}
  \mathcal{A} =
   \begin{bmatrix}
    0 & 1 & 0 & 0 & 0 & 0 & 0 & 0 \\
   \mathcal{A}_{21} & 2 \overline{v} &
   -\displaystyle{\frac{\lambda}{3h} \left (
    \frac{2 \eta}{h}-1 \right )}  & 0 & 0 & 0  & 
    \mathcal{A}_{27} & \mathcal{A}_{28} \\
   -\eta \overline{v} & \eta & \overline{v} & 0 & 0 & 0 & 0 & 0  \\ 
   -w \overline{v} & w & 0 & \overline{v} & 
      0 & 0 &  \mathcal{A}_{47} & 0 \\
    0 & 0 & 0 & 0 & \overline{v} & 0 & 0 & 0 \\
    0 & 0 & 0 & 0 & 0 & \overline{v} &
      \mathcal{A}_{67} & 0 \\
    \displaystyle{\frac{w-r\overline{v}}{h}} & 
    \displaystyle{\frac{r}{h}} & 0 & -\displaystyle{\frac{1}{h}} 
     & 0 & -1 & \overline{v} & 0 \\
    0 & 0 & 0 & 0 & 0 & 0 & 0 & 0
   \end{bmatrix}.
\end{align}
Here, we have
\[
 \begin{aligned}
  \mathcal{A}_{21} & = c^{2}+\frac{\lambda \eta}{3h} \left (
    \frac{2 \eta}{h}-1 \right )-\overline{v}^{2}, \quad
  \mathcal{A}_{27} = 
   \frac{\sigma}{\rho}\frac{r(2+r^{2})}{(1+r^2)^{3/2}}, \quad
  \mathcal{A}_{28}  = gh - 
      \frac{\mu}{4} \left( \zeta-b \right ), \\
  \mathcal{A}_{47} & = -6 \frac{\sigma}{\rho} 
            \frac{1}{(1+r^{2})^{3/2}}, \quad
  \mathcal{A}_{67}  = 2 \frac{\sigma}{\rho h} 
            \frac{1}{(1+r^{2})^{3/2}}. 
 \end{aligned}
\]
\end{subequations}
The eigenvalues and the corresponding eigenvectors for the
matrix $\mathcal{A}$ 
are similar to the ones for the
matrix $\mathcal{B}$ discussed in Section~\ref{sec:sgnh-hyp}.
For completion, we write them 
in the following:
\begin{subequations}
 \begin{align}
  \label{eq:eval-A}
 \pmb{S} & = \text{diag} 
          \begin{pmatrix}
                     s_{1}, \,
                     s_{2}, \, 
                     s_{3}, \, 
                     s_{4}, \,
                     s_{5}, \,
                     s_{6}, \,
                     s_{7}, \,
                     s_{8} 
              \end{pmatrix} 
         \nonumber \\
        & = \text{diag}
       \begin{pmatrix}
       \overline{v}-c_{w},\, \overline{v}-c_{s}, \, 
        \overline{v}, \, \overline{v}, \, \overline{v}, \,
        \overline{v}+c_{s}, \,
        \overline{v}+c_{w}, \, 0
         \end{pmatrix}, \\
  \label{eq:evec-A}
  \pmb{R} & =  \begin{pmatrix}
                 \pmb{r}_{1}, \, 
                 \pmb{r}_{2}, \, 
                 \pmb{r}_{3}, \, 
                 \pmb{r}_{4}, \, 
                 \pmb{r}_{5}, \, 
                 \pmb{r}_{6}, \, 
                 \pmb{r}_{7}, \, 
                 \pmb{r}_{8}
              \end{pmatrix},
  \end{align}
 where
\[
 \begin{aligned}
   \pmb{r}_{1} & = \begin{pmatrix}
    1, \, \overline{v}-c_{w}, \, \eta, 
   \displaystyle{w-\frac{3}{2} \frac{r c_{w} (hc^{2}+Z_{w})}{h Z_{w}}}, \,
    0, \,
   \displaystyle{\frac{1}{2} \frac{r c_{w} (h c^{2}+Z_{w})}{h Z_{w}}}, \,
   \displaystyle{-\frac{r c^{2}}{Z_{w}}}, \, 0
   \end{pmatrix}^{T}, \\
  \pmb{r}_{2} & = \begin{pmatrix}
    1, \, \overline{v}-c_{s}, \, \eta, 
   \displaystyle{w-\frac{3}{2} \frac{r c_{s} (hc^{2}+Z_{s})}{h Z_{s}}}, \,
    0, \,
   \displaystyle{\frac{1}{2} \frac{r c_{s} (h c^{2}+z_{s})}{h Z_{s}}}, \,
   \displaystyle{-\frac{r c^{2}}{Z_{s}}}, \, 0
   \end{pmatrix}^{T}, \\
  \pmb{r}_{3} & = \begin{pmatrix}
    1, \, \overline{v}, \, \displaystyle{
     \eta + \frac{3 h c^{2}}
       {\lambda \left ( \frac{2 \eta}{h} -1 \right )}}, 
   w, \, 0, \, 0, \, 0, \, 0
   \end{pmatrix}^{T}, \\
\pmb{r}_{4} & = \begin{pmatrix}
    0, \, 0, \, 0, \, 0, \, 1, \, 0, \, 0, \, 0
   \end{pmatrix}^{T}, \\
\pmb{r}_{5} & = \begin{pmatrix}
    0, \, 0, \, 0, \, -h, \, 0, \, 1, \, 0, \, 0 
   \end{pmatrix}^{T}, \\
\pmb{r}_{6} & = \begin{pmatrix}
    1, \, \overline{v}+c_{s}, \, \eta, 
   \displaystyle{w+\frac{3}{2} \frac{r c_{s} (hc^{2}+Z_{s})}{h Z_{s}}}, \,
    0, \,
   \displaystyle{-\frac{1}{2} \frac{r c_{s} (h c^{2}+Z_{s})}{h Z_{s}}}, \,
   \displaystyle{-\frac{r c^{2}}{Z_{s}}}, \, 0
   \end{pmatrix}^{T}, \\
  \pmb{r}_{7} & = \begin{pmatrix}
    1, \, \overline{v}+c_{w}, \, \eta, 
   \displaystyle{w+\frac{3}{2} \frac{r c_{w} (hc^{2}+Z_{w})}{h Z_{w}}}, \,
    0, \,
   \displaystyle{-\frac{1}{2} \frac{r c_{w} (h c^{2}+Z_{w})}{h Z_{w}}}, \,
   \displaystyle{-\frac{r c^{2}}{Z_{w}}}, \, 0
   \end{pmatrix}^{T}, \\
  \pmb{r}_{8} & = \begin{pmatrix}
    1, \, 0, \, \eta, \,
   \displaystyle{w-6\frac{\sigma}{\rho} 
    \frac{r \overline{v}}{h Z_{0}}}, \,
    0, \,
   \displaystyle{2 \frac{\sigma}{\rho} 
     \frac{r \overline{v}}{h Z_{0}}}, \,
   \displaystyle{-\frac{r (1+r^{2})^{3/2} \overline{v}^{2}}
         {Z_{0}}}, \,
   \displaystyle{
      \frac{\overline{v}^{2} - c^{2}}{\mathcal{A}_{28}}+
      \frac{\sigma}{\rho} 
      \frac{r^{2} (2+r^{2}) \overline{v}^{2}}
       {Z_{0} \mathcal{A}_{28}}
                }
   \end{pmatrix}^{T};
 \end{aligned}
\]
\end{subequations}
$\mathcal{A} \pmb{R} = \pmb{R} \pmb{S}$.
Here, the expressions for the variables
$Z_{w}$, $Z_{s}$, and $Z_{0}$ are
\[
 \begin{aligned}
  Z_{w} & = -h c_{w}^{2}+
         \frac{\sigma}{\rho}\frac{4+2 r^{2}+ r^{4}}
               {(1+r^{2})^{3/2}}, \quad
  Z_{s}  = -h c_{s}^{2}+
         \frac{\sigma}{\rho}\frac{4+2 r^{2}+ r^{4}}
               {(1+r^{2})^{3/2}}, \\    
  Z_{0} & = 4 \frac{\sigma}{\rho}-h \overline{v}^{2}
          \left ( 1 + r^{2} \right )^{3/2}.
 \end{aligned}
\]

Note that in a linearized approximate Riemann solver, 
we replace the nonlinear system~\eqref{eq:sgnh-topo-1d-hyp-quasi}
with data $\pmb{q}_{j-1/2}^{L}$ and $\pmb{q}_{j-1/2}^{R}$ 
in~\eqref{eq:rp-data} by
a linear system of the form
\begin{equation}
 \label{eq:rp-linear}
 \pmb{q}_{t} + 
  \widehat{\mathcal{A}}
   \left (\pmb{q}_{j-1/2}^{L},
      \pmb{q}_{j-1/2}^{R}
   \right )\,
 \pmb{q}_{x} = 0,
\end{equation}
where $\widehat{\mathcal{A}}(\pmb{q}_{j-1/2}^{L},\pmb{q}_{j-\frac{1}{2}}^{R})$ 
is a constant matrix that depends on the
initial data and is a local linearization of the matrix
$\mathcal{A}$ in~\eqref{eq:sgnh-topo-1d-hyp-quasi} about an average
state (cf.~\cite{bouchut:hypbook,leveque:hypbook,toro:rp-book}). 

The solution of the linear problem~\eqref{eq:rp-linear} consists of
seven discontinuities propagating at constant speeds and
a stationary discontinuity at the cell edge.
The jump across
each discontinuity is a multiple of the eigenvector of the matrix
$\widehat{\mathcal{A}}$, and the propagating speed is the 
corresponding eigenvalue. 
We thus have the expression for the fluctuations as
\begin{subequations}
\begin{align}
 \label{eq:fluct-1d}
 \pmb{\mathcal{A}}^{\pm} \Delta \pmb{Q}_{j-1/2} =
         \sum_{k = 1}^{7}
       \left (
      \widehat{s}_{k,j-1/2}
          \right )^{\pm} \,
       \widehat{\pmb{\mathcal{W}}}_{k,j-1/2},
\end{align}
where
\begin{align}
 \Delta \pmb{q}_{j-1/2} = 
  \pmb{q}_{j-1/2}^{R}-\pmb{q}_{j-1/2}^{L} 
   = \sum_{k=1}^{7} 
     \widehat{\alpha}_{k,j-1/2} \,
     \widehat{\pmb{r}}_{k,j-1/2}
   = \sum_{k=1}^{7} 
     \widehat{\pmb{\mathcal{W}}}_{k,j-1/2},
\end{align}
\end{subequations}
with $\widehat{\pmb{\mathcal{W}}}_{k,j-1/2} =
     \widehat{\alpha}_{k,j-1/2}\,
     \widehat{\pmb{r}}_{k,j-1/2}$ for $k=1,2,\ldots, 7$
(the $k=8$ component is ignored because it gives no contribution
 to the fluctuations~\eqref{eq:fluct-1d}).
The strength across the discontinuity $\alpha_{k}$ can be
determined by solving the linear system 
$\pmb{R}_{j-1/2} \alpha_{j-1/2} = \Delta \pmb{q}_{j-1/2}$,
where $\alpha = \left ( \alpha_{1}, \alpha_{2}, \ldots, \alpha_{8}
          \right)$.
As usual, the quantities
$s^{\pm}$ are set by
$s^{+} = \max{(s,0)}$ and
$s^{-} = \min{(s,0)}$.

To define the fluctuation 
$\mathcal{A} \Delta \pmb{Q}_{j}$ within cell $C_{j}$,
we solve the Riemann problem 
using the equations without the topography term
and with the initial condition
\[
   \pmb{q}\left (x, t_{0} \right ) = 
       \left \{
         \begin{array}{ll}
           \pmb{q}_{j-1/2}^{R} &
              \text{if} \; \; x < x_{j}, \\
            \pmb{q}_{j+1/2}^{L} & 
              \text{if} \; \; x > x_{j},
         \end{array}
                          \right.
\]
which gives
$\Delta \pmb{q}_{j} =
  \pmb{q}_{j+1/2}^{L}-\pmb{q}_{j-1/2}^{R}
   = \sum_{k=1}^{7}
     \widehat{\alpha}_{k,j} \,
     \widehat{\pmb{r}}_{j}
   = \sum_{k=1}^{7}
     \widehat{\mathcal{W}}_{j}$
yielding 
\[
 \mathcal{A} \Delta \pmb{Q}_{j} =
         \sum_{k = 1}^{7}
       \left ( \widehat{s}_{k,j}
       \right )^{\pm} \,
       \widehat{\pmb{\mathcal{W}}}_{k,j}.
\]

To integrate the system of ODEs~(\ref{eq:semi-discrete-1d}) in time,
we employ the strong stability-preserving (SSP) multistage
Runge-Kutta
scheme~\cite{gottlieb:ssp-siamreview}.
That is, in the first-order case we use the
Euler forward time discretization as
\begin{subequations}
 \begin{align}
  \label{eq:ssp-1st}
   \pmb{Q}^{n+1} = 
   \pmb{Q}^{n} + 
   \Delta t \, \pmb{\mathcal{L}}
      \left(\pmb{Q}^{n} \right),
\end{align}
where we start with the cell average $\pmb{Q}^{n} \approx
\pmb{Q}(t_{n})$ yielding 
the solution at the next time step $\pmb{Q}^{n+1}$ over
$\Delta t = t_{n+1}-t_{n}$. In the second-order case,
however, we use the classical  two-stage Heun method (also called
the modified Euler method) as :
\begin{align}
  \label{eq:ssp-2nd}
  \begin{aligned}
   \pmb{Q}^{\ast} & = \pmb{Q}^{n} + 
   \Delta t \, \pmb{\mathcal{L}} 
    \left ( \pmb{Q}^{n} \right ) \\
   \pmb{Q}^{n+1} & = \frac{1}{2} \pmb{Q}^{n} + 
          \frac{1}{2}\pmb{Q}^{\ast} + \frac{1}{2}
    \Delta t \, \pmb{\mathcal{L}} 
       \left (\pmb{Q}^{\ast} \right ).
 \end{aligned}
\end{align}
It is common that the three-stage third-order scheme of the form
\begin{align}
 \label{eq:ssp-3rd}
 \begin{aligned}
   \pmb{Q}^{\ast} & = \pmb{Q}^{n} + 
             \Delta t \,
       \pmb{\mathcal{L}}
      \left (\pmb{Q}^{n} \right ), \\
   \pmb{Q}^{\ast \ast} & = \frac{3}{4} \pmb{Q}^{n} + 
             \frac{1}{4} \pmb{Q}^{\ast} +
             \frac{1}{4} \Delta t \, \pmb{\mathcal{L}}
      \left (\pmb{Q}^{\ast} \right ), \\
   \pmb{Q}^{n+1} & = \frac{1}{3}\pmb{Q}^{n} + 
      \frac{2}{3} \pmb{Q}^{\ast} +
            \frac{2}{3} 
    \Delta t \, \pmb{\mathcal{L}}
       \left( \pmb{Q}^{\ast\ast} \right ),
 \end{aligned}
\end{align}
\end{subequations}
is a preferred one to be used in conjunction with the third- or
fifth-order WENO (weighted essentially non-oscillatory) 
scheme~\cite{shu:weno-siamrev09}.

\subsection{The relaxation step}
It follows from~\eqref{eq:sgnh-1d-ode} that 
the relaxation step consists in solving ODE system of two second order equations for $\eta$ and $\zeta$ written in the form :
\begin{subequations}
  \label{eq:sgnh-1d-ode-eta-zeta}
 \begin{align}
 & h\eta_{tt} +
   4\lambda\left(\frac{\eta}{h}-1\right)-\frac{3\mu}{2}(\zeta-b)=0, \\
 & h \zeta_{tt} -
   2\lambda\left(\frac{\eta}{h}-1\right)+\mu(\zeta-b)=0, 
  \end{align}
\end{subequations} 
for $h=const$.
For  $\tilde \eta=\eta -h$, $\tilde \zeta=\zeta-b$,
the equations~\eqref{eq:sgnh-1d-ode-eta-zeta} become
\[
 \begin{aligned}
 & \tilde \eta_{tt}+	
   4\frac{\lambda}{h^2}\tilde\eta-\frac{3}{2}\frac{\mu}{h} \tilde\zeta=0, \\
 & \tilde\zeta_{tt}-	
   2\frac{\lambda}{h^2}\tilde \eta+\frac{\mu}{h}\tilde\zeta=0. 
\end{aligned}
\]
Denoting 
\[
\kappa_1=\frac{\lambda}{h^2}, \quad \kappa_2=\frac{\mu}{h},	
\]
we get the  relaxation system in the form 
\[
 \begin{aligned}
  & \tilde \eta_{tt}+	
      4\kappa_1\tilde\eta-
      \frac{3}{2}\kappa_2\tilde\zeta=0, \\
  & \tilde\zeta_{tt}-	
    2\kappa_1\tilde \eta+\kappa_2\tilde\zeta=0. 
 \end{aligned}
\]
We are looking for a solution in the form 
\[
  \begin{pmatrix}
   \tilde\eta \\
   \tilde\zeta
 \end{pmatrix} =
    \boldsymbol{r} \, {\rm e}^{i\alpha}, 
\]
with real number $\alpha$ satisfying the equation
\[
  \det\begin{pmatrix}
   4\kappa_1-\alpha^2 & -3\kappa_2/2 \\ 
   -2\kappa_1 & \kappa_2-\alpha^2
	\end{pmatrix}=0,  
\]
{\sl i.e.}, 
\[
\alpha^2=\frac{4\kappa_1+\kappa_2\pm\sqrt{(4\kappa_1+\kappa_2)^2-4\kappa_1\kappa_2}}{2}.
\]
It determines two positive values $(\alpha^2)^{\pm}$. The corresponding eigenvectors are :
\[
\boldsymbol{r}^+=
	\begin{pmatrix}
          1 \\
		2(4\kappa_1-(\alpha^2)^{+})/(3\kappa_2)
	\end{pmatrix}, \quad \boldsymbol{r}^-=
	\begin{pmatrix}
          1 \\
	2(4\kappa_1-(\alpha^2)^{-})/(3\kappa_2)
	\end{pmatrix}.	
\]
Hence, the real solution is 
\[
  \begin{pmatrix}\tilde\eta \\
		\tilde\zeta
  \end{pmatrix}=
  \boldsymbol{r}^+\left(A_1 {\rm cos}(\alpha^+\, t)+A_2 {\rm sin}(\alpha^+\, t)\right) +\boldsymbol{r}^-\left(B_1 {\rm cos}(\alpha^-\, t)+B_2 {\rm sin}(\alpha^-\, t)\right).  
\]
Here $\alpha^+>\alpha^->0$, $\alpha^+=\sqrt{(\alpha^2)^+ }$, $\alpha^-=\sqrt{(\alpha^2)^- }$. The constants $A_1,\, A_2, \, B_1, \, B_2$ are determined from the initial conditions for $(\eta, w)$  and $(\zeta, \xi)$ computed after  the hyperbolic step.

To end this section, we remark that in the case of the flat bottom
topography, the terms relating to $\zeta$ and $b$ are absent from
the Lagrangian~\eqref{full_capillary_lagrangian}, and hence
there is only the variation of $\eta$ (the Euler-Lagrange
equation~\eqref{variation_eta}) that contributes to the model.
Having this in mind, the flat-bottom version of the
hyperbolic SGN equations are    
\begin{subequations}
  \label{eq:sgnh-flat-1d}
 \begin{align} 
    & h_{t} + \left ( h \overline{v} \right )_{x} = 0, \\ 
    & \left ( h \overline{v} \right )_{t} + 
      \left (
     h\overline{v}^{2} + P +
   \frac{\sigma}{\rho} \frac{r}{\sqrt{1+r^{2}}} 
           \right )_{x} = 0, \\
   & \left (h \eta \right )_{t} +  
     \left ( h\eta \overline{v} \right )_{x} = hw, \\ 
   & \left ( h w \right )_{t} + 
     \left (  h w \overline{v} - 
    \frac{3\sigma}{\rho}\frac{r}{\sqrt{1+r^{2}}}
     \right )_{x} =  
        -\lambda
       \left(\frac{\eta}{h}-1\right), \\
   &  r_{t} + \left ( r \overline{v}-w  \right )_{x} = 0,
 \end{align}
\end{subequations}
where $r = p$. Then in the hyperbolic step of the algorithm,
we have the following conservation laws to solve
\[
 \begin{aligned} 
    & h_{t} + \left ( h \overline{v} \right )_{x} = 0, \\ 
    & \left ( h \overline{v} \right )_{t} + 
      \left (
     h\overline{v}^{2} + P +
   \frac{\sigma}{\rho} \frac{r}{\sqrt{1+r^{2}}} 
           \right )_{x} = 0, \\
   & \left (h \eta \right )_{t} +  
     \left ( h\eta \overline{v} \right )_{x} = 0, \\ 
   & \left ( h w \right )_{t} + 
     \left (  h w \overline{v} - 
    \frac{3\sigma}{\rho}\frac{r}{\sqrt{1+r^{2}}}
     \right )_{x} = 0, \\ 
   &  r_{t} + \left ( r \overline{v}-w  \right )_{x} = 0.
 \end{aligned}
\]
For numerical efficiency, in this paper we use the simple and
yet accurate approximate
HLL Riemann solver developed by Harten, Lax, and 
van Leer~\cite{hll:sirev} for the determination of the fluctuations 
in~\eqref{eq:spatial-discrete-1d}. Moreover,
in the relaxation step of the algorithm, 
this amount to solving the second order
scalar ODE for $\eta$:
\[
   h \eta_{tt} + \lambda \left ( \frac{\eta}{h} -1 \right ) = 0,
\]
where one can find the exact solution 
\[
  \eta = A_{1} \cos \left ( \frac{\sqrt{\lambda}}{h} t \right )+
         A_{2} \sin \left ( \frac{\sqrt{\lambda}}{h} t \right) +
           h 
\]
and also
\[
  w = \eta_{t} = -A_{1} \frac{\sqrt{\lambda}}{h} 
            \sin \left ( \frac{\sqrt{\lambda}}{h} t \right) +
            A_{2} \frac{\sqrt{\lambda}}{h} 
            \cos \left ( \frac{\sqrt{\lambda}}{h} t \right).
\]
Here the coefficient $A_{1}$ and $A_{2}$ can be determined by
the initial condition of $\eta$ and $w$ after the hyperbolic step.

To extend the one-dimensional method described above to
two space dimensions, one can take a simple
dimension-by-dimension approach. Since the numerical
validation of the $2$D hyperbolic SGN algorithm would also
require the $2$D algorithm for the SGN equations
(cf.~\cite{sg-kms:sgn2d-jhe}), in this work,
we will not describe that here, but focus on
the numerical validation of the proposed
hyperbolic approximation in one space dimension.

\section{Numerical examples
         \label{sec:results}}

For the tests in this section, we consider sample problems
in one dimension.
The hyperbolic solver we used employs
the third-order SSP scheme in time     
together with the pair of third- and fifth-order WENO
scheme in the boundary-variation-diminishing (BVD)
reconstruction process~\cite{deng-etal:bvd-jcp2018}.
The Courant number was set to $1/2$ for
the stability of the hyperbolic solver, and
the non-reflecting boundary conditions were
used on the left and right of the computational domain. 
The parameter we take for the gravitational constant is
$g = 9.81 \;m/s^{2}$, and                        
the relaxation parameters we used for the hyperbolic SGN method are
$\lambda = 300$ and $\mu = 1000$.
For comparison, we present results obtained using methods based on the SGN equations (see Appendix~\ref{sec:sgn-capi-topo}) and the hyperbolic SGN equations (SGNh).
Here, our first three test problems are over a flat bottom, 
and the final two are over a variable bottom.

\subsection{Gaussian test 
         \label{sec:gaussian}}

We begin by considering an example studied 
in~\cite{Gavrilyuk_Shyue_2022,Gavrilyuk_Nkonga_Shyue_2024,Dhaouadi_Gavrilyuk_Vila_2022,bresch-etal:jcp2020,mdaz:gsgn-phy-letter-2017}
of the solution for a localized initial condition. 
Initially, for the SGN equations
we take a Gaussian-shaped profile for the fluid depth
\begin{equation}
  \label{ic:gaussian}
   h(x,0) = \overline{h} + \alpha e^{-\beta x^{2}},
\end{equation}
and $\overline{v}(x,0) = 0$ for the velocity.
For the hyperbolic SGN system, with $h$ and $\overline{v}$
given above we also set $\eta(x,0) = h(x,0)$, $w(x,0)=0$,
and $r(x,0) = h^{'}(x,0)$.   
In the runs, the parameters we used for the Gaussian profile are 
$\overline{h} = 1$m, $\alpha=0.5$m, and $\beta = 0.1$m$^{-2}$,
and the computational domain is $x \in [-250, 250]$m. 

\begin{figure}
\begin{center}
\begin{tabular}{cc}
\begin{minipage}{3.0in}
\hskip -0.1in
 \includegraphics[width= 2.5in]
   {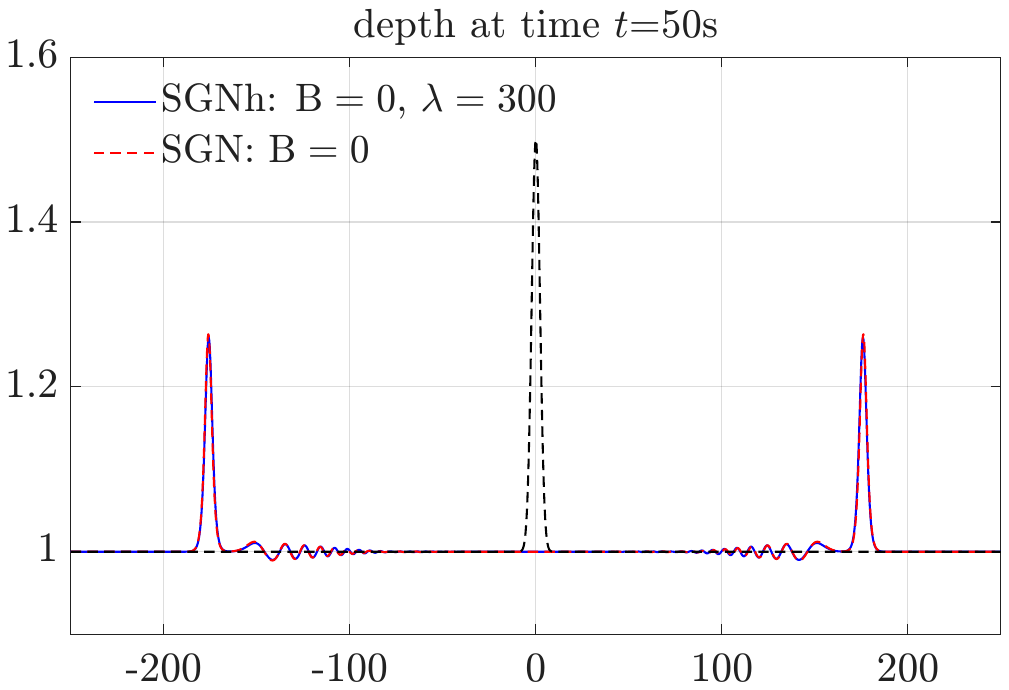}
\end{minipage}
&
\begin{minipage}{3.0in}
\hskip -1.0in
 \includegraphics[width= 2.5in]
   {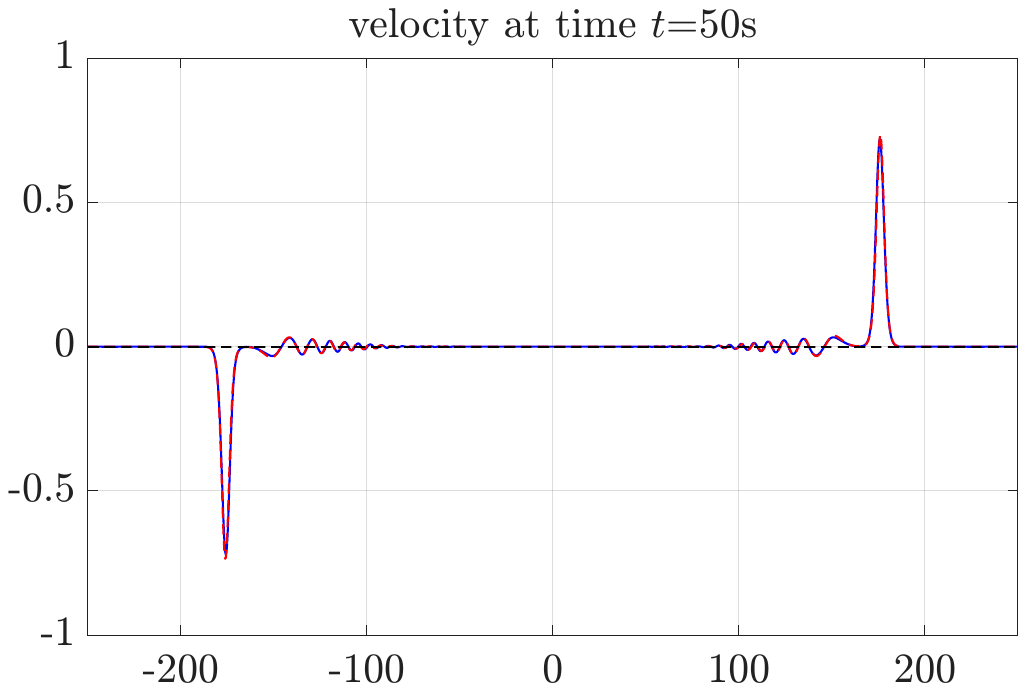}
\end{minipage} 
\end{tabular}
 \vskip -1.8in
\begin{tabular}{cc}
\begin{minipage}{3.0in}
 \hskip -0.1in
 \includegraphics[width= 2.5in]
   {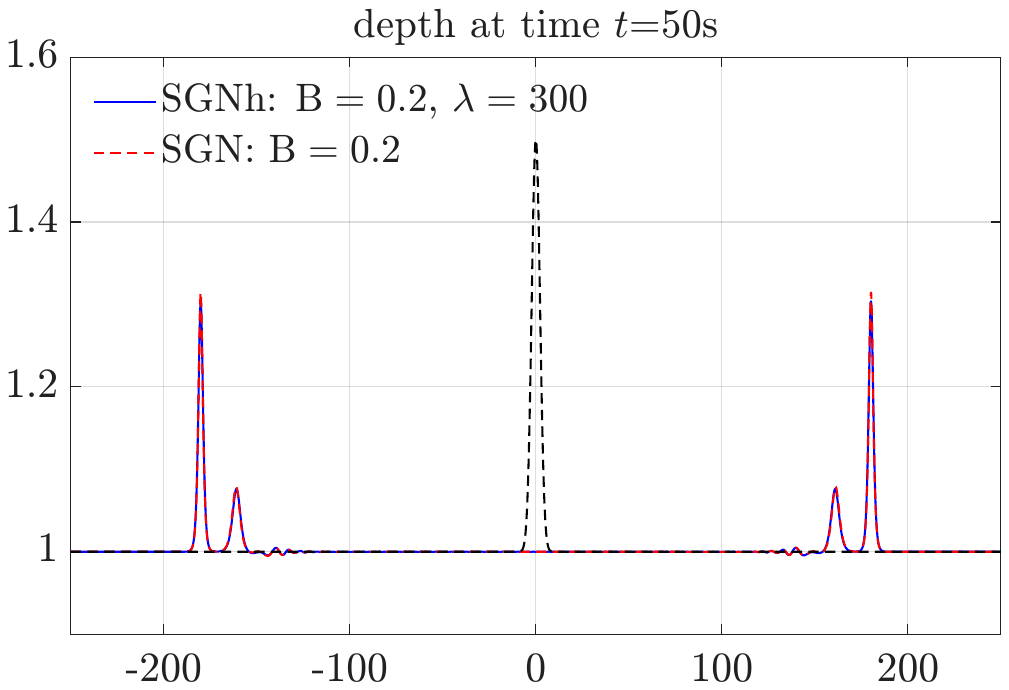}
\end{minipage}
&
\begin{minipage}{3.0in}
\hskip -1.0in  
 \includegraphics[width= 2.5in]
   {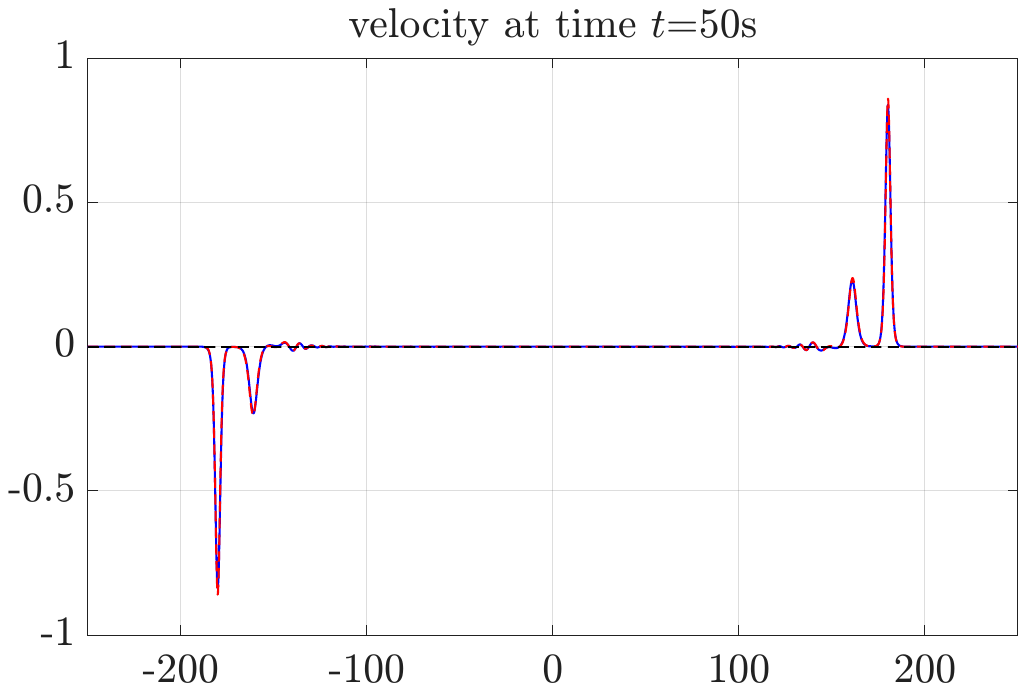}
\end{minipage}
\end{tabular}
\vskip -1.8in
\begin{tabular}{cc}
\begin{minipage}{3.0in}
\hskip -0.1in
 \includegraphics[width= 2.5in]
   {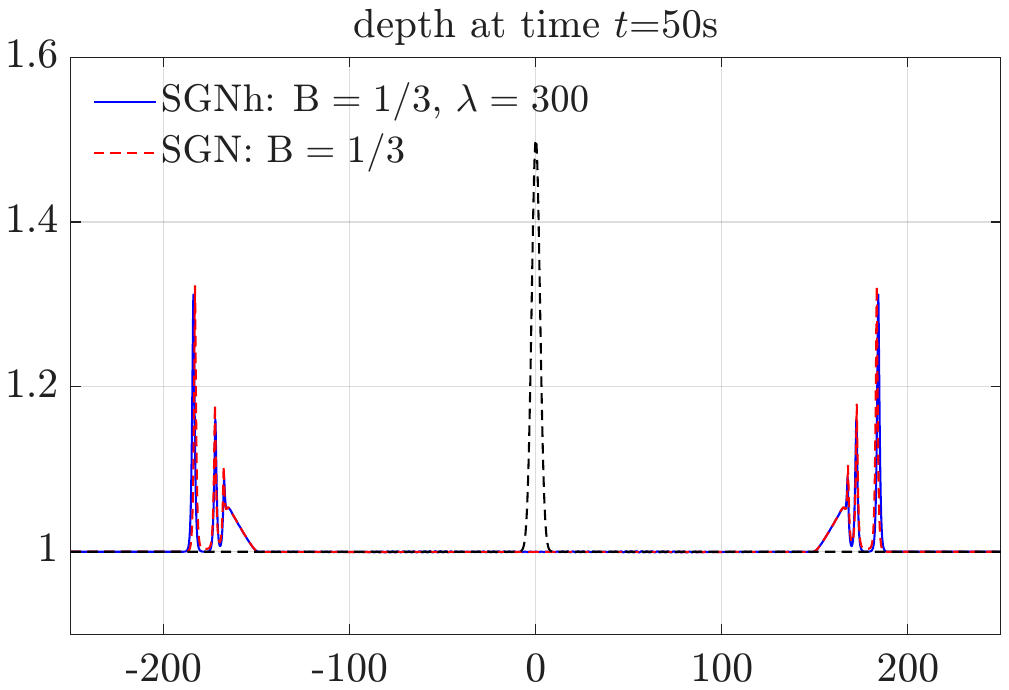}
\end{minipage}
&
\begin{minipage}{3.0in}
 \hskip -1.0in
 \includegraphics[width= 2.5in]
   {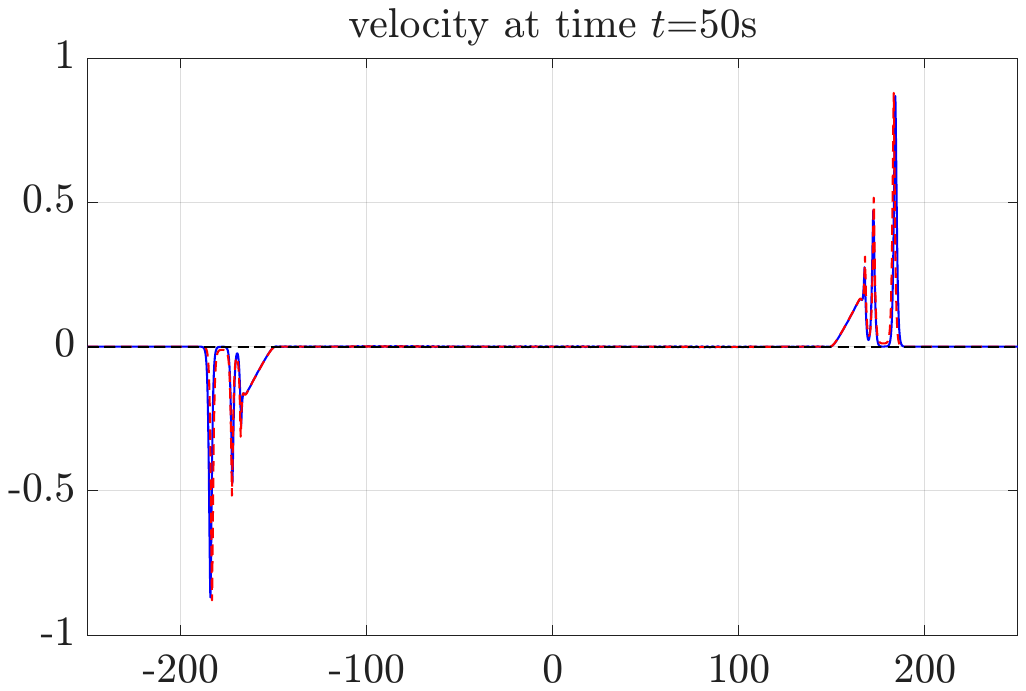}
\end{minipage}
\end{tabular}
\vskip -1.8in
\begin{tabular}{cc}
\begin{minipage}{3.0in}
\hskip -0.1in
 \includegraphics[width= 2.5in]
   {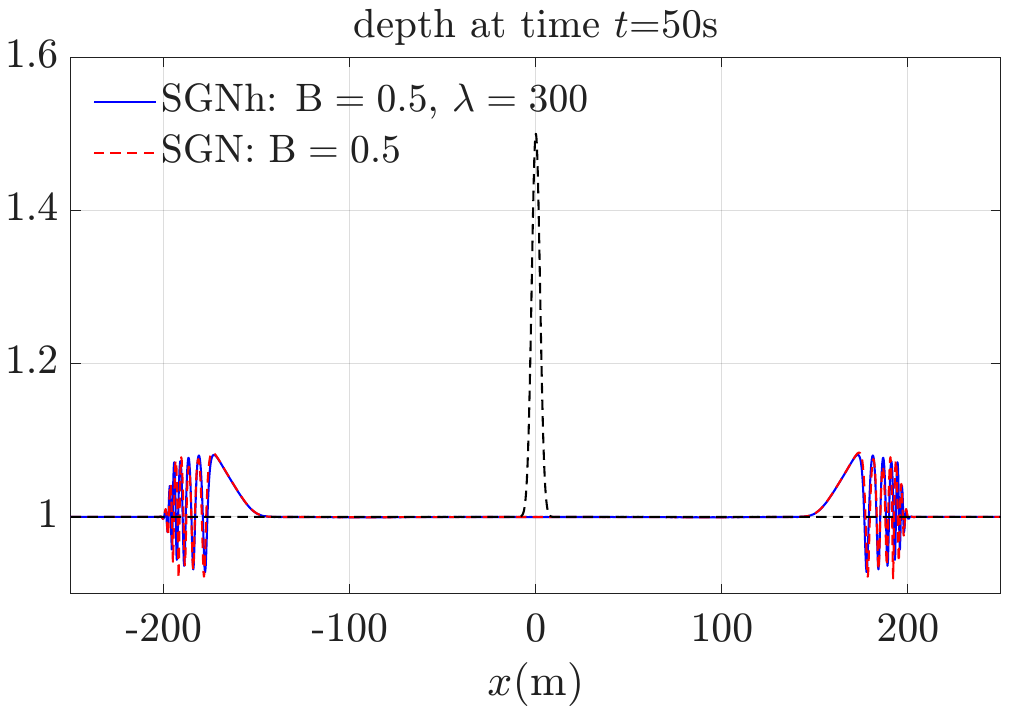}
\end{minipage}
&
\begin{minipage}{3.0in}
 \hskip -1.0in
 \includegraphics[width= 2.5in]
   {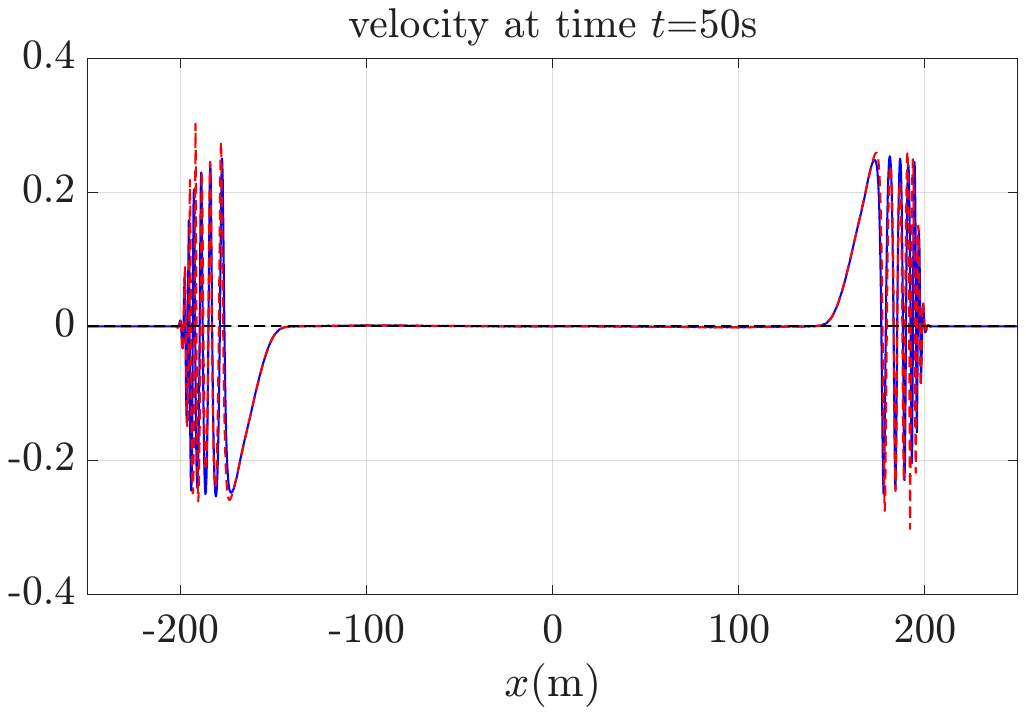}
\end{minipage}
\end{tabular}
\end{center}    
  \vskip -1.1in
  \caption{Numerical results for the Gaussian test.
           The solutions from the top row to the bottom are
           for the Bond numbers $\mathrm{B} = 0$, $0.2$, $1/3$,
           and $0.5$, respectively.
           The depth and velocity for the SGNh (the blue solid line) 
           and SGN (the red dashed line) solutions are shown at
           time $t=50$s. The black dashed line in
           the plot is the initial condition at time $t=0$.
            }
    \label{fig:gaussian}
\end{figure}

Figure~\ref{fig:gaussian} shows the numerical solutions
for the depth and velocity with four different Bond numbers 
$\mathrm{B} = 0, 0.2, 1/3$, and $0.5$ at time $t=50$s. 
From the depth plots, for example, we observe easily
the split of the initial waveform into two symmetric waves 
propagating in the opposite direction. 
Noticing that in case the Bond number is 
subcritical $\mathrm{B} < 1/3$, 
the symmetric wave is composed of 
a series of solitary waves (two in this case) followed
by dispersive tails, while in the case where the Bond number
is critical $\mathrm{B}=1/3$, it is composed of 
solitary waves with a sharp, pointed crest
(peakon) followed by smooth-transition waves.
In addition,  when the Bond number is supercritical 
$\mathrm{B} > 1/3$, the wave consists of precursors 
(dispersive front-runners) followed by smooth-transition 
waves (cf.~\cite{Dhaouadi_Gavrilyuk_Vila_2022}).
It is interesting to see the capillarity effect on the dispersive
tails, in particular, as the Bond numbers vary; 
the larger the Bond number is, the sharper the dispersive
tails are. 
We validate our solutions by comparing results obtained 
using two different numerical approaches, 
\ie, methods based on the SGN equations and their hyperbolic 
counterpart. The mesh size used in the computations
was $\Delta x = 1.25 \times 10^{-2}$m.

\subsection{Dispersive shock wave
         \label{sec:dsw}}

Our second test case is a dispersive shock wave for 
discontinuous initial data.
Here we take a smooth profile in the form
\[
 h(x,0)  = h_{L}+ \frac{h_{R}-h_{L}}{2} 
            \left (1 + \tanh\left (\frac{x}{L} \right )
            \right )
\]
for the fluid depth,
and apply the Riemann invariant for the right-going wave 
$\mathrm{R}_{+} = \overline{v}- 2 \sqrt{gh} = 
\overline{v}_{R}-2 \sqrt{g h_{R}}$ 
in the dispersionless Saint-Venant equations 
to determine the 
velocity~\cite{leveque:hypbook,dhm:gsgn-solitary-mean}.
As in the Gaussian test, for the hyperbolic SGN equations, 
we also set $\eta(x,0) = h(x,0)$, $w(x,0)=0$,
and $r(x,0) = h^{'}(x,0)$.   
The parameters we used for the computations are 
$h_{L} = 1.1$m, $h_{R} = 1$m, $\overline{v}_{R} = 0$,
and $L=10$m.
The computational domain is $x \in [0, 600]$m. 

\begin{figure}
\begin{center}
\begin{tabular}{cc}
\begin{minipage}{3.0in}
\hskip -0.1in
 \includegraphics[width= 2.5in]
   {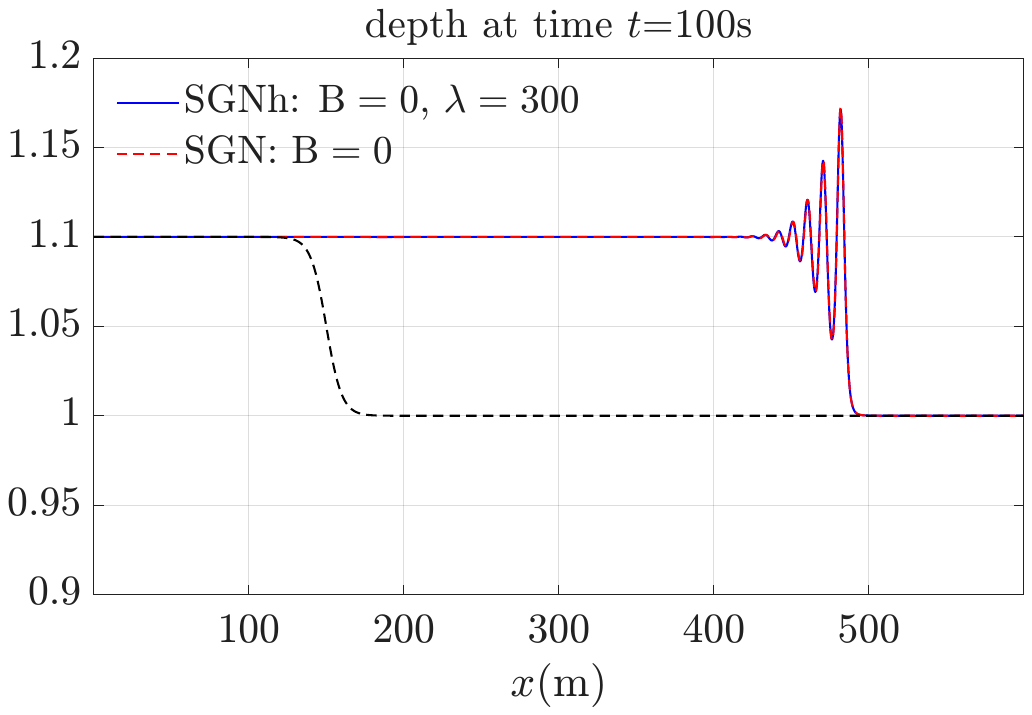}
\end{minipage}
&
\begin{minipage}{3.0in}
\hskip -1.0in
 \includegraphics[width= 2.5in]
   {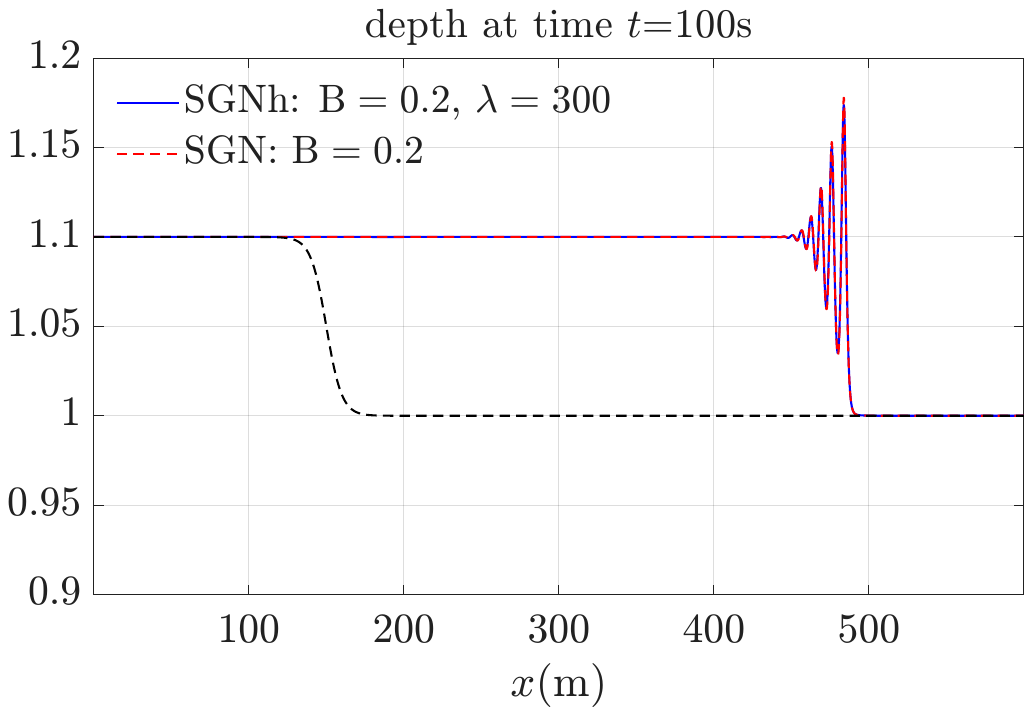}
\end{minipage} 
\end{tabular}
 \vskip -1.8in
\begin{tabular}{cc}
\begin{minipage}{3.0in}
 \hskip -0.1in
 \includegraphics[width= 2.5in]
   {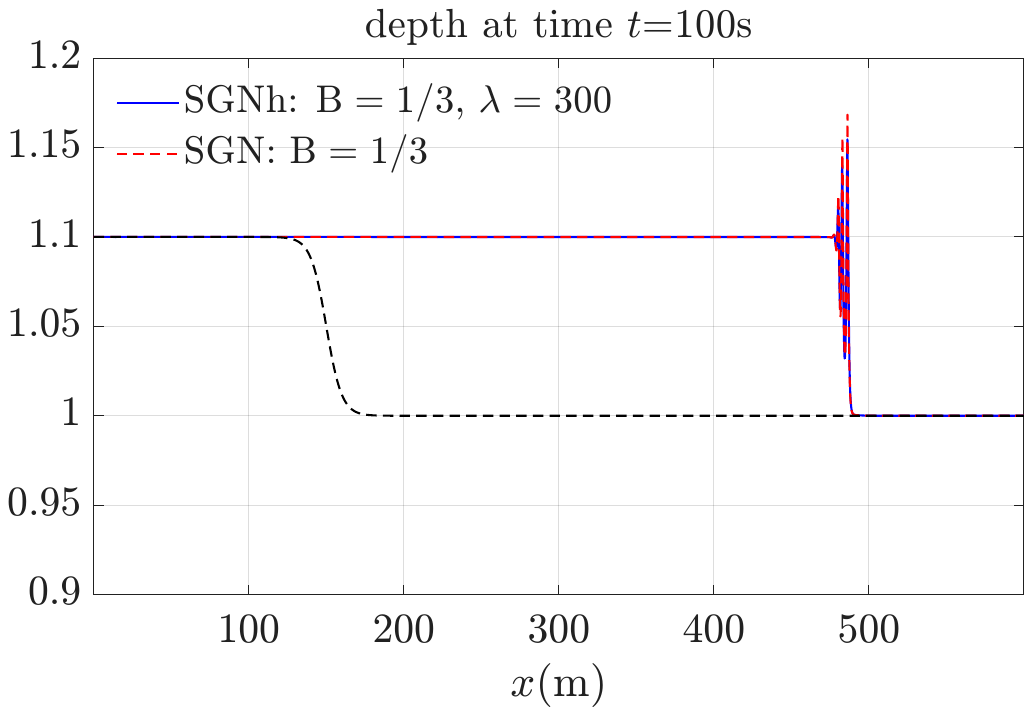}
\end{minipage}
&
\begin{minipage}{3.0in}
\hskip -1.0in  
 \includegraphics[width= 2.5in]
   {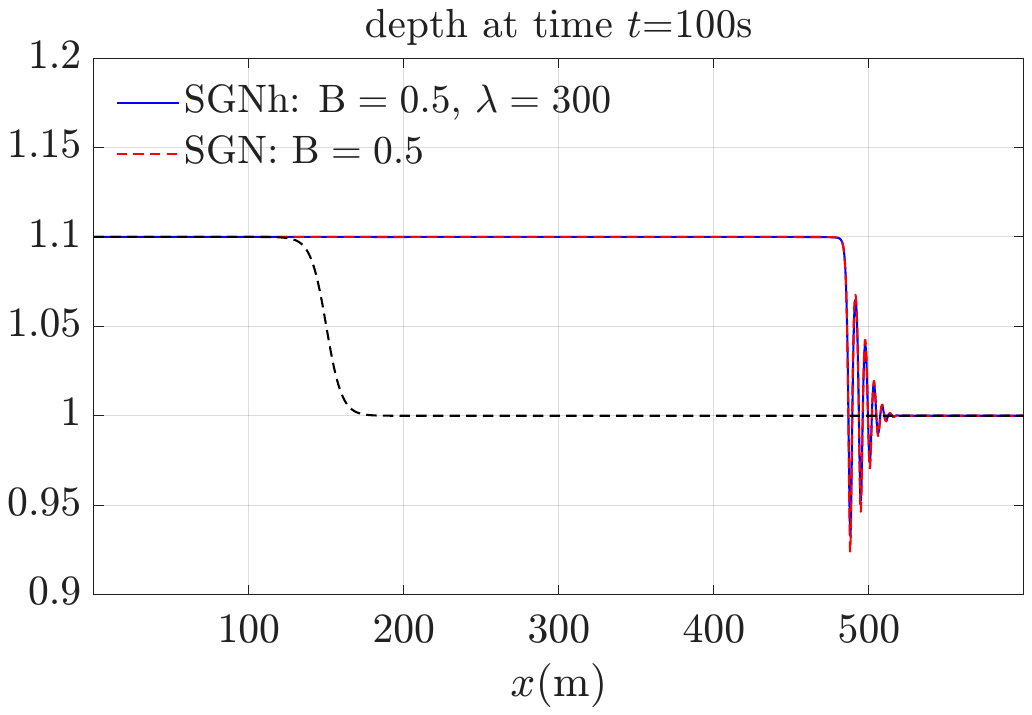}
\end{minipage}
\end{tabular}
\end{center}    
  \vskip -1.1in
  \caption{Numerical results for the dispersive shock wave test.
           The solutions are for
           the Bond numbers $\mathrm{B} = 0$, $0.2$, $1/3$,
           and $0.5$.
           The depth for the SGNh (the blue solid line) 
           and SGN (the red dashed line) solutions are shown at
           time $t=100$s. The black dashed line in
           the plot is the initial condition at time $t=0$.
            }
    \label{fig:dsw}
\end{figure}

In Fig.~\ref{fig:dsw} we show the numerical solutions
for the depth with four different Bond numbers 
$\mathrm{B} = 0, 0.2, 1/3$, and $0.5$ at time $t=100$s;
the mesh size is $\Delta x = 2.5 \times 10^{-2}$m. 
The capillarity effect on the dispersive shock wave 
is clear as the Bond numbers vary.
We also observe good agreement between
the SGN and the SGNh solutions.

\subsection{Head-on collision of two solitary waves
            \label{sec:solitary-solitary}}

We are next concerned with an example studied 
in~\cite{dhm:gsgn-solitary-mean} for the symmetric head-on
collision of two solitary waves on a flat bottom.
In this test, we take a uniform quiescent background state 
with $\overline{h} = 1$m, and consider two different cases, where
the first one is 
the collisions of the elevation solitary waves 
with Bond number $\mathrm{B} < 1/3$,
and the second one is the collisions of the depression solitary waves 
with $\mathrm{B} > 1/3$.
In both cases, the solitary waves are initially at $x=-20$m and
$x=20$m with the depth $h(x,0)$ and the velocity $\overline{v}(x,0)$
determined by the solution of~\eqref{eq:gsgn-solitary-ode} 
and~\eqref{eq:gsgn-solitary-u}, respectively.
Here we have $D = \sqrt{gh_{3}}$, $\sigma=+1$ on the left
(the right-going solitary wave), and 
$D = -\sqrt{gh_{3}}$, $\sigma=-1$ on the right (the left-going
solitary wave). To initialize the other state variables
in the hyperbolic SGN model, we take
$\eta(x,0) = h(x,0)$,  
$\displaystyle{w(x,0) = (-D+ \overline{v}(x,0)) h^{'}(x,0)}$, 
and $r(x,0) = h^{'}(x,0)$.
For $\mathrm{B} < 1/3$ the roots we used in
the ODE~\eqref{eq:gsgn-solitary-ode}
are $h_{1} = h_{2} = \overline{h}$, 
$h_{3}= 1.5$m, and for $\mathrm{B} > 1/3$ 
they are $h_{1} = 0.64$, $h_{2} = h_{3} = \overline{h}$.
In the computations, we take a domain  $x \in [-100, 100]$m,
and the mesh size $\Delta x = 5 \times 10^{-3}$m.

\begin{figure}
\begin{center}
\begin{tabular}{cc}
\begin{minipage}{3.0in}
\hskip -0.1in
 \includegraphics[width= 2.5in]
   {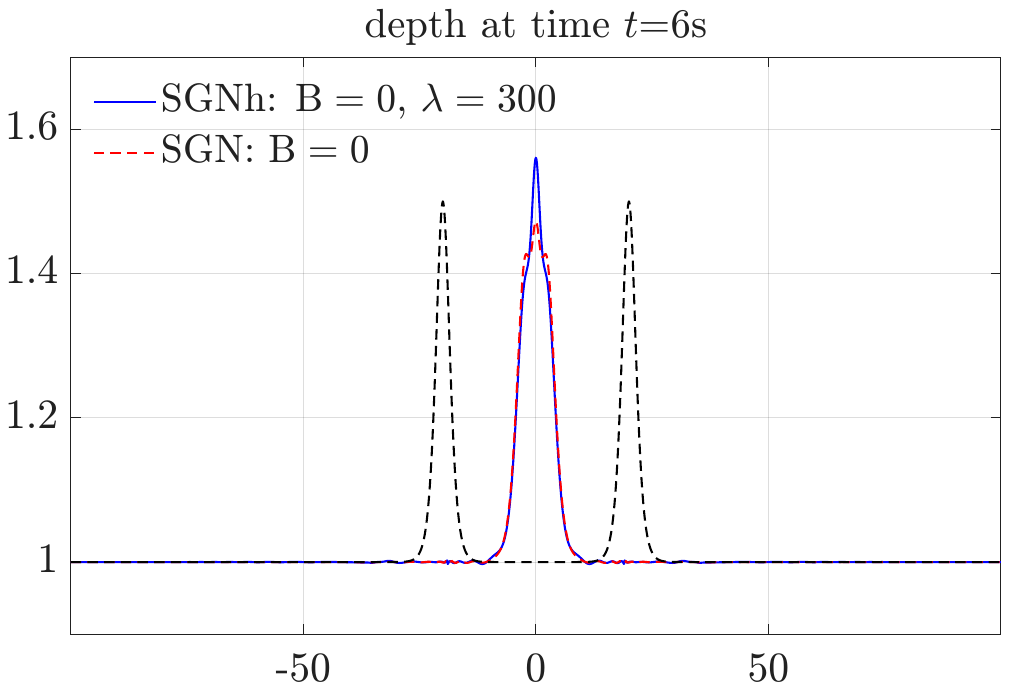}
\end{minipage}
&
\begin{minipage}{3.0in}
\hskip -1.0in
 \includegraphics[width= 2.5in]
   {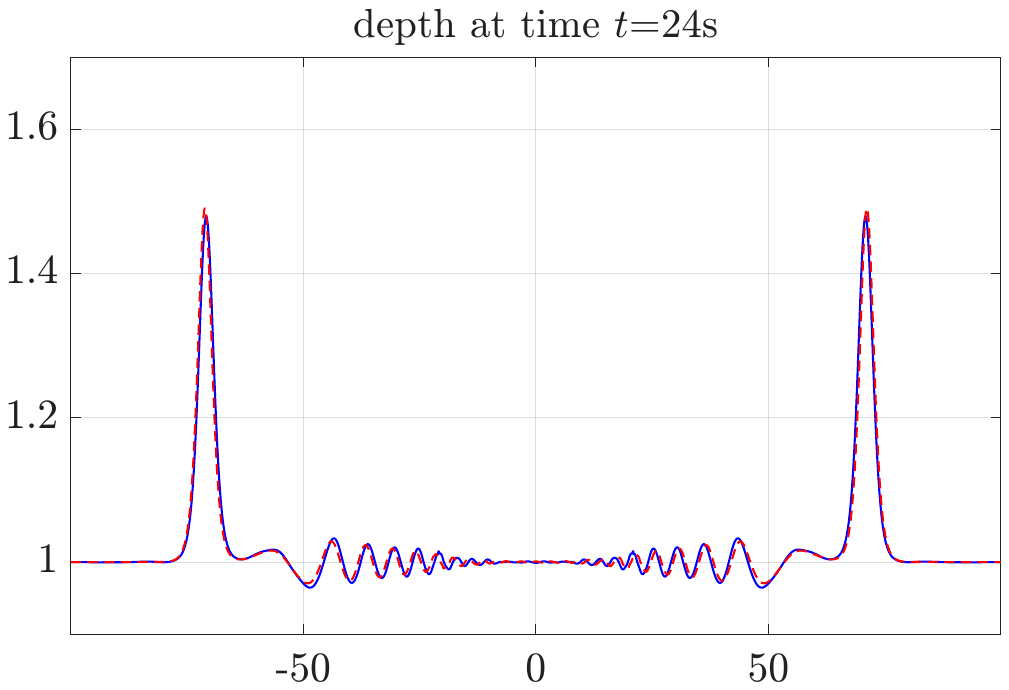}
\end{minipage} 
\end{tabular}
 \vskip -1.8in
\begin{tabular}{cc}
\begin{minipage}{3.0in}
 \hskip -0.1in
 \includegraphics[width= 2.5in]
   {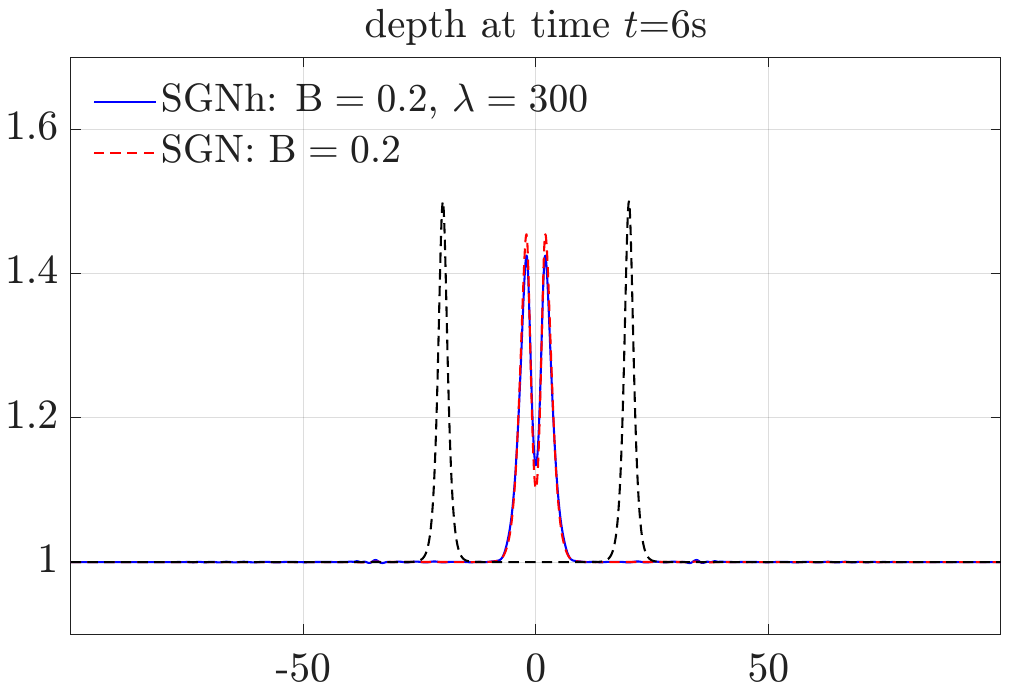}
\end{minipage}
&
\begin{minipage}{3.0in}
\hskip -1.0in  
 \includegraphics[width= 2.5in]
   {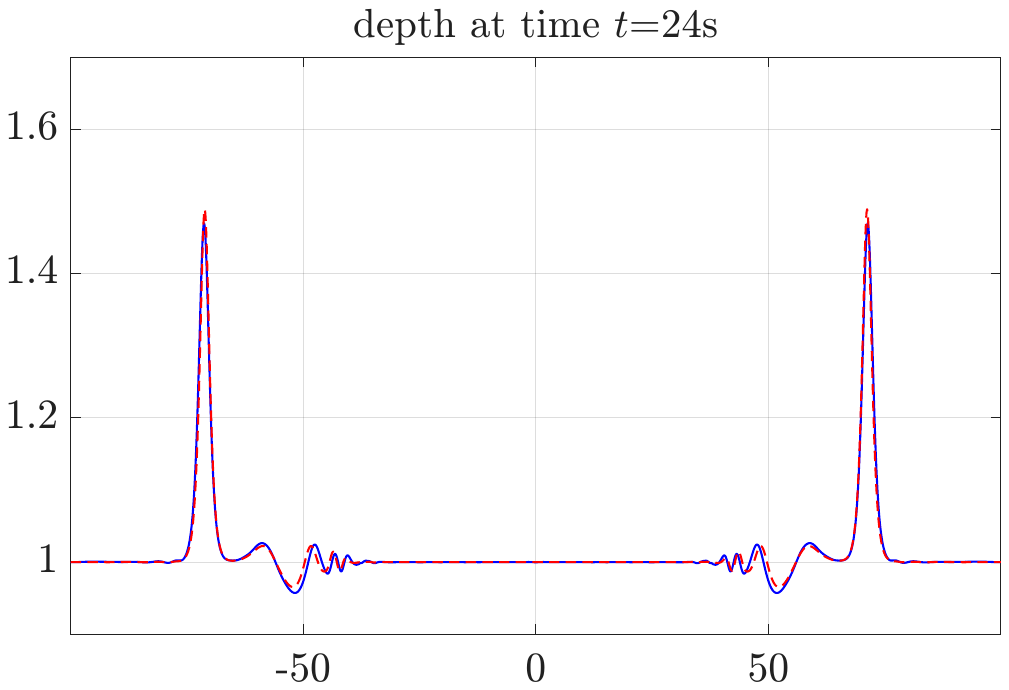}
\end{minipage}
\end{tabular}
\vskip -1.8in
\begin{tabular}{cc}
\begin{minipage}{3.0in}
\hskip -0.1in
 \includegraphics[width= 2.5in]
   {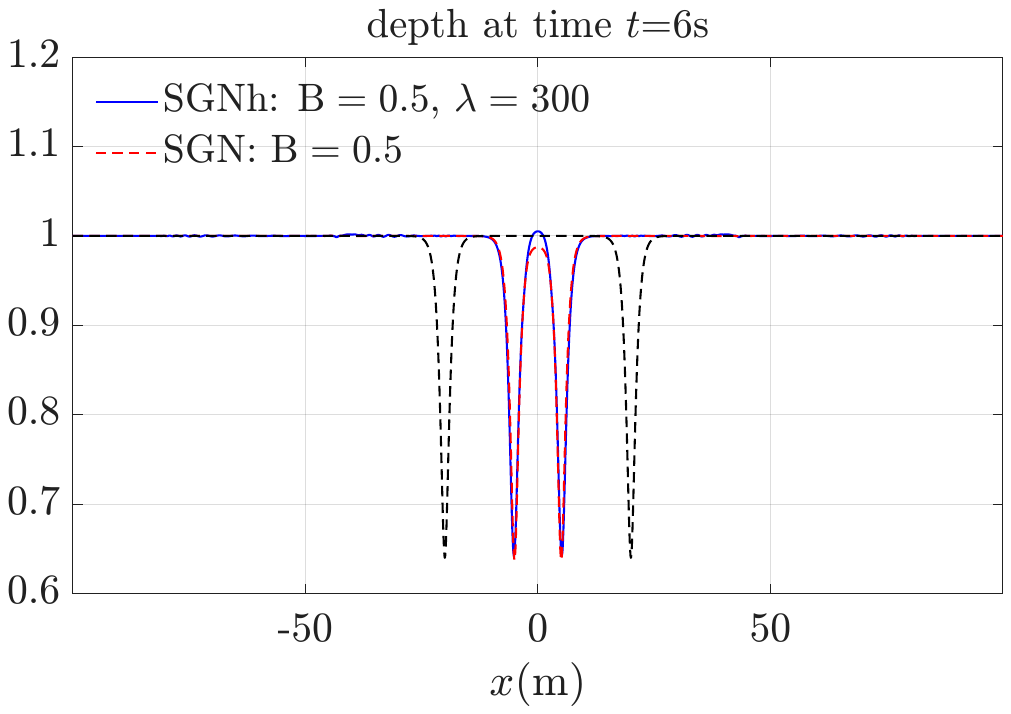}
\end{minipage}
&
\begin{minipage}{3.0in}
 \hskip -1.0in
 \includegraphics[width= 2.5in]
   {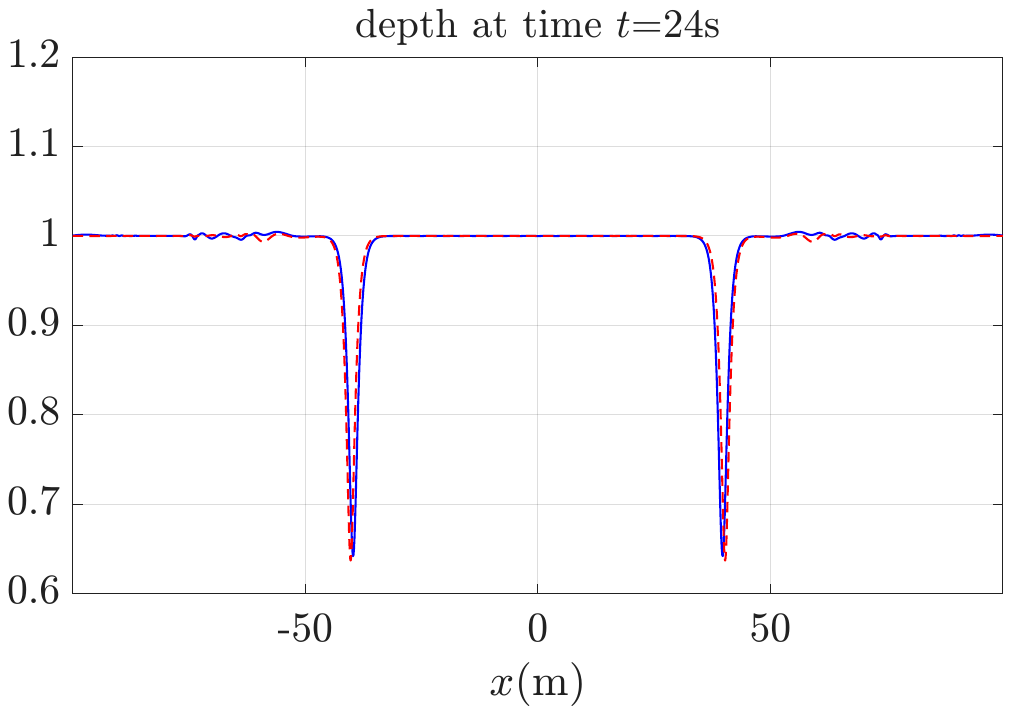}
\end{minipage}
\end{tabular}
\end{center}    
  \vskip -1.1in
   \caption{
      Numerical solutions for the head-on collisions
      of two solitary waves.
      The results from the top to the bottom rows
      are for the Bond numbers 
      $\mathrm{B} = 0$, $0.2$, and $0.5$, respectively.
      The depth 
      for the SGNh (the blue solid line) and 
      SGN (the red dashed line) solutions are shown at 
      two times
      $t=6$s and $24$s. 
      The black dashed line in the plot shows 
      the initial condition at time $t=0$.
            }
    \label{fig:solitary-solitary}
\end{figure}

Figure~\ref{fig:solitary-solitary} shows the numerical solutions
for the depth at times $t=6$s and $24$s, where 
in the first and second columns we have the 
results for the collisions of the 
elevation solitary waves with $\mathrm{B}=0$ and $0.2$, respectively, 
and on the right we have the
depression solitary waves ones with $\mathrm{B}=0.5$. 
In the former case, we observe clearly that after the interactions
dispersive tails are generated that travel
slower than the leading solitary waves, while in the
latter case, precursors are generated that travel faster than
the solitary waves; this is consistent with the results we have seen
for the Gaussian test.
From the plots, we again find good agreement of SGN solutions with
the hyperbolic SGN ones.

\subsection{Gaussian test over a hump
            \label{sec:gaussian-hump}}

We are next concerned with an extension of
the Gaussian test considered in Section~\ref{sec:gaussian}
over a variable bottom $b\ne 0$. 
Initially, we use
the same Gaussian profile~\eqref{ic:gaussian} 
as for the free surface
\[
   z(x,0) = h(x,0) + b(x) =  
    \overline{h} + \alpha e^{-\beta x^{2}}
\]
with the bottom topography $b$ defined by
\[
 b(x) = \left \{ \;
       \begin{matrix}
      a_{0} \sin^{4} \left (\pi (x-x_{0})/L \right ) & 
          \quad \text{if $-L/2 < x < L/2$}, \\
          0 & \quad \text{otherwise}
           \end{matrix}
            \right .
\]
for $x \in [-100, 100]$m. To complete the initialization
we also set $\overline{v}(x,0) = 0$, 
$\eta(x,0) = h(x,0)$, $w(x,0) = 0$, $\zeta(x,0)= b(x)$,
$\xi(x,0) = 0$, and $r(x,0) = z^{'}(x,0)$. 
The parameters we choose here
are $\overline{h} = 1$m, $\alpha=0.5$m, $\beta = 0.1$m$^{-2}$,
$a_{0} = 0.5$m, $x_{0} = 40$m, and $L=80$m.

\begin{figure}
\begin{center}
\begin{tabular}{cc}
\begin{minipage}{3.0in}
\hskip -0.1in
 \includegraphics[width= 2.5in]
   {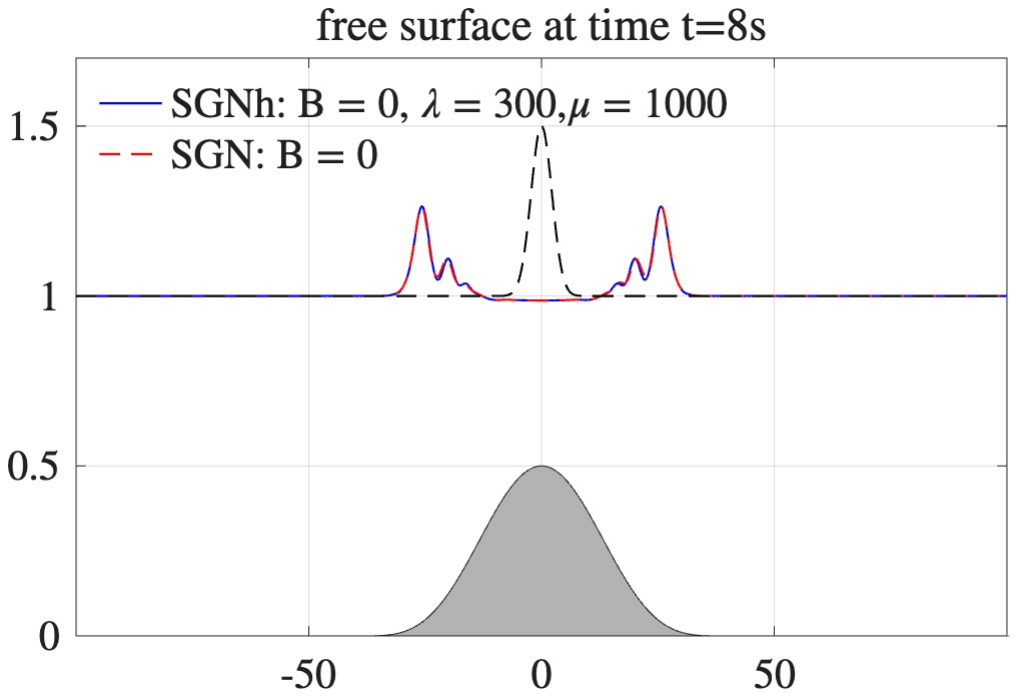}
\end{minipage}
&
\begin{minipage}{3.0in}
\hskip -1.0in
 \includegraphics[width= 2.5in]
   {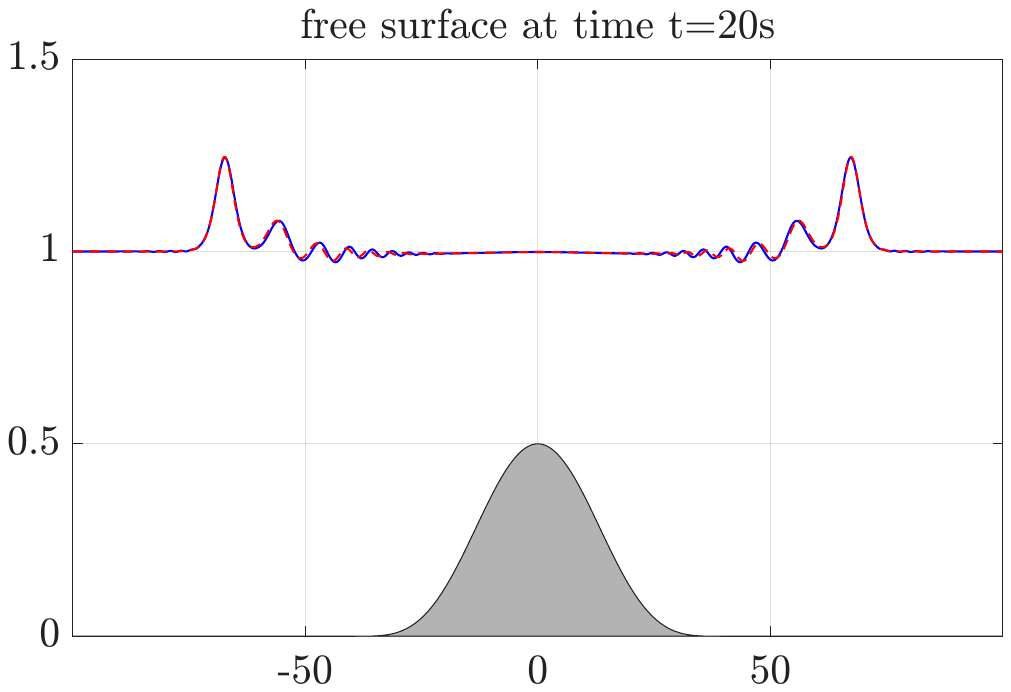}
\end{minipage} 
\end{tabular}
 \vskip -1.8in
\begin{tabular}{cc}
\begin{minipage}{3.0in}
 \hskip -0.1in
 \includegraphics[width= 2.5in]
   {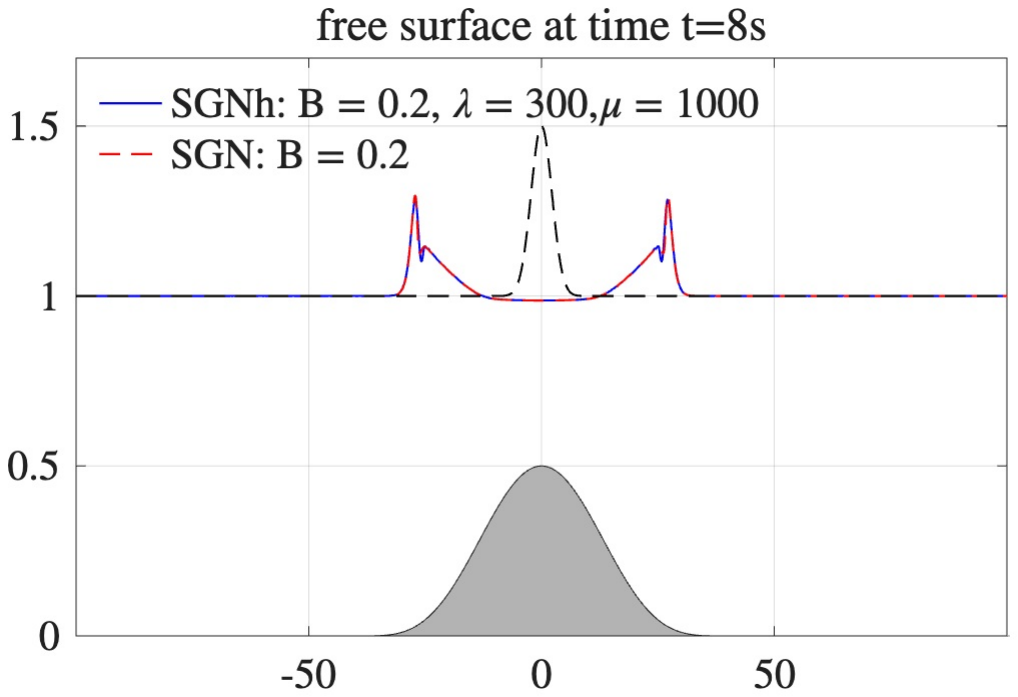}
\end{minipage}
&
\begin{minipage}{3.0in}
\hskip -1.0in  
 \includegraphics[width= 2.5in]
   {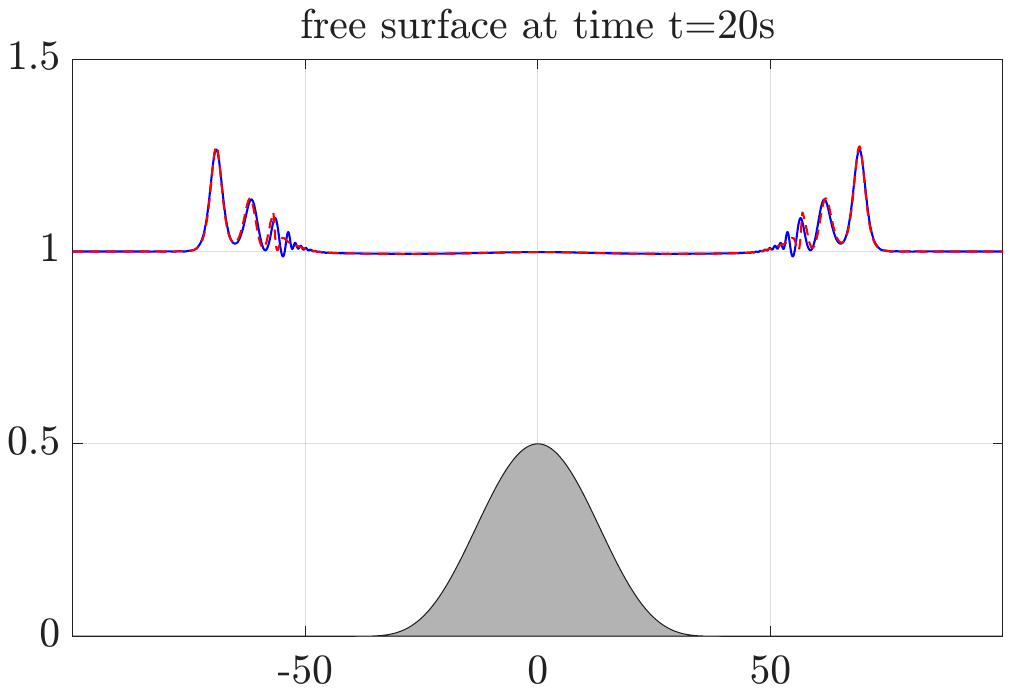}
\end{minipage}
\end{tabular}
\vskip -1.8in
\begin{tabular}{cc}
\begin{minipage}{3.0in}
\hskip -0.1in
 \includegraphics[width= 2.5in]
   {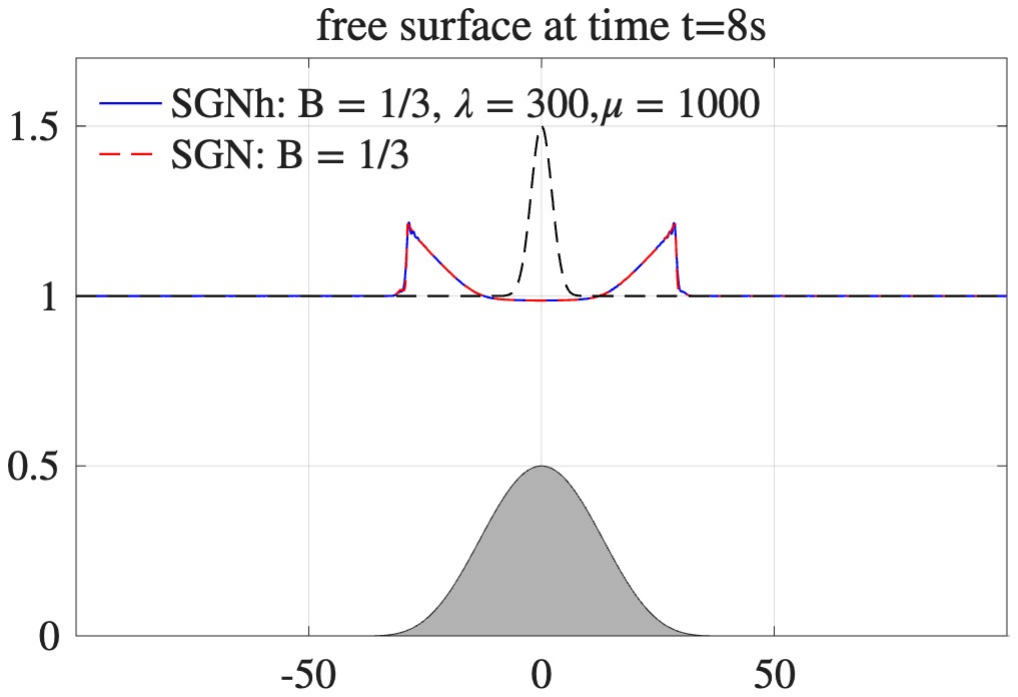}
\end{minipage}
&
\begin{minipage}{3.0in}
 \hskip -1.0in
 \includegraphics[width= 2.5in]
   {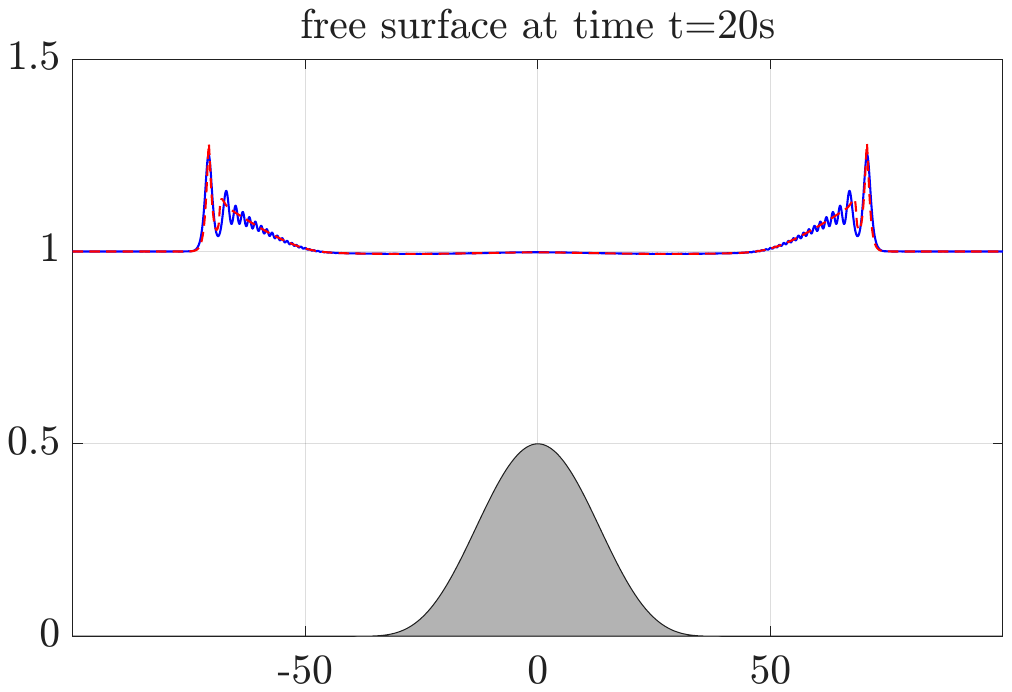}
\end{minipage}
\end{tabular}
\vskip -1.8in
\begin{tabular}{cc}
\begin{minipage}{3.0in}
\hskip -0.1in
 \includegraphics[width= 2.5in]
   {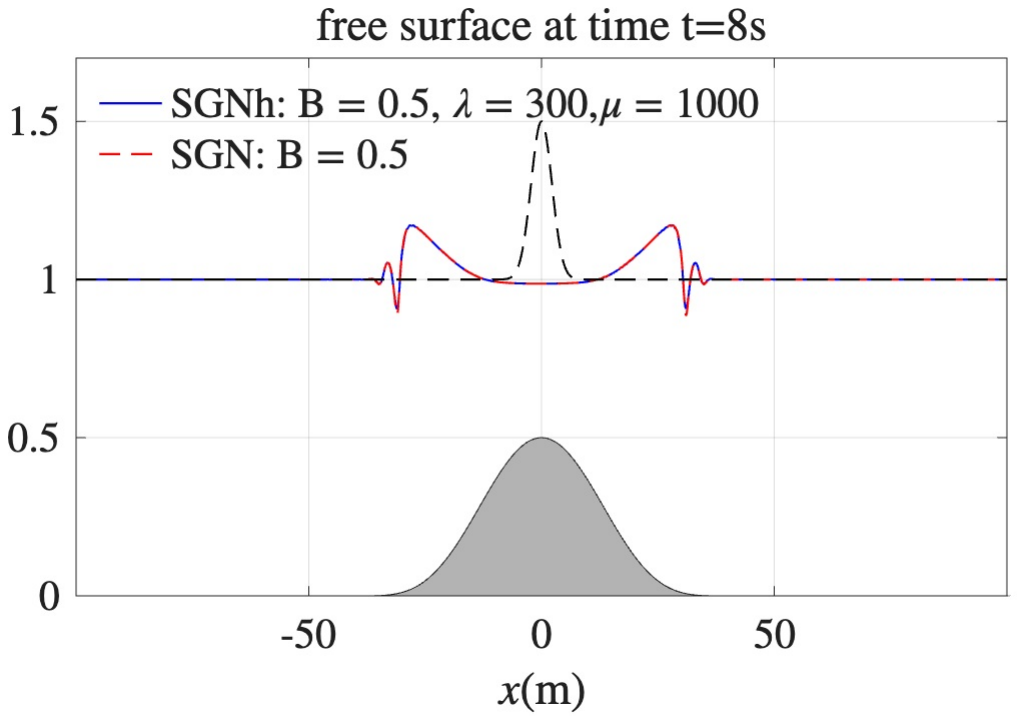}
\end{minipage}
&
\begin{minipage}{3.0in}
 \hskip -1.0in
 \includegraphics[width= 2.5in]
   {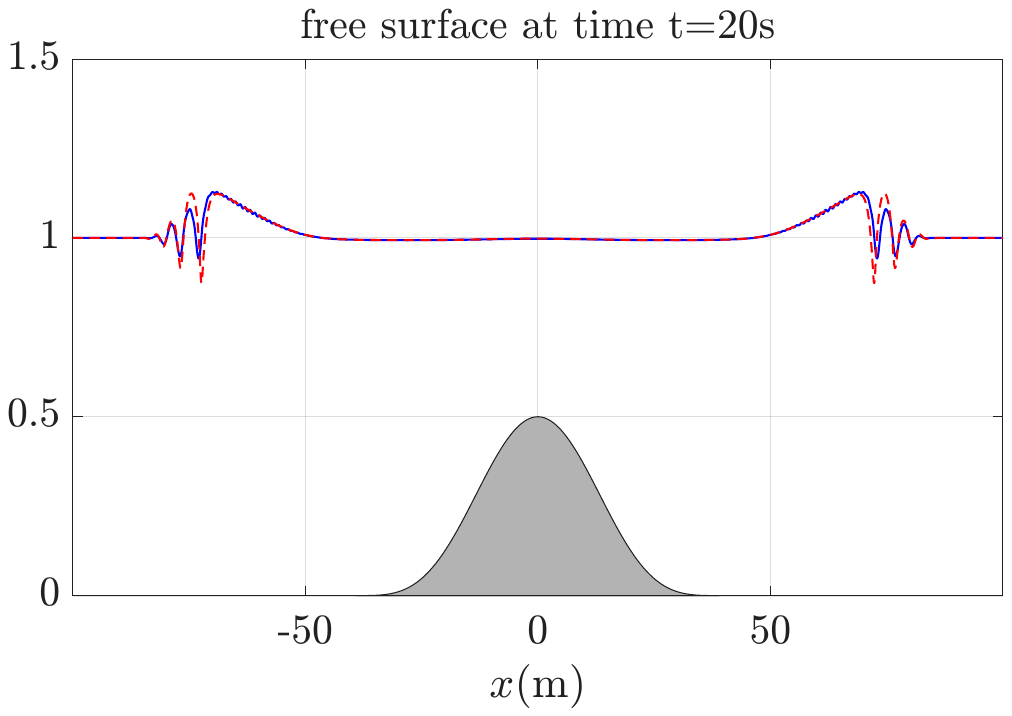}
\end{minipage}
\end{tabular}
\end{center}    
  \vskip -1.1in
   \caption{
      Numerical solutions for the Gaussian initial
      condition over a hump.
      The results from the top row to the bottom are
      for the Bond numbers $\mathrm{B} = 0$, $0.2$, $1/3$,
      and $0.5$, respectively.
      The free surface $z$ for the SGNh (the blue solid line) and 
      SGN (the red dashed line) solutions are shown at 
      times $t=8$s and $20$s. 
      The black dashed line in
      the plots (first column) is the initial condition
      at time $t=0$.
            }
    \label{fig:gaussian-hump}
\end{figure}

As in the previous examples, we perform the computations
using the SGN equations and their hyperbolic extension.
In Fig.~\ref{fig:gaussian-hump} we show the numerical results
for the depth with four different Bond numbers
$\mathrm{B} = 0, 0.2, 1/3$, and $0.5$ at times $t=8$s and $20$s;
the mesh size is $\Delta x = 10^{-2}$m in all the cases.
As in Fig.~\ref{fig:gaussian}, when time proceeds,
the initial Gaussian profile is evolved 
into two symmetric wave forms with the leading solitary wave followed
by dispersive tails for $\mathrm{B} \le 1/3$ 
and the precursors followed by a smooth wave transition 
for $\mathrm{B} = 0.5$. However, due to the presence of topography,
the global structure of the solutions differs from the previous case.
It is good to see that our algorithms with topography, 
the SGN and SGNh solvers, worked satisfactorily for this test.

\subsection{Solitary wave over a hole and humps
            \label{sec:solitary-hump}} 

Our final test is the propagation of a solitary 
wave over the following topography:
\begin{equation}
 \label{eq:hump-exp}
   b(x) = \sum_{k=1}^{N} 
          a_{k} {\rm exp}{\left (-b_{k} (x-x_{k})^{2}\right )},
\end{equation}
where $a_{k}$, $b_{k}$, and $x_{k}$ are constants 
for $k=1,2,\ldots, N$.
In this test, initially, 
we take a uniform background state with
($\overline{h}$, $\overline{v}$) = ($1$m, $0$).
We introduce a solitary wave at $x=-150$m propagating to 
the right that is about to overcome the nearby 
topography~\eqref{eq:hump-exp}. 
As before, with the given roots $h_{1}$, $h_{2}$, and $h_{3}$,
we use the solitary wave solutions~\eqref{eq:gsgn-solitary-ode}
to initialize the free surface $z(x,0)$, and with $\sigma = +1$
we use~\eqref{eq:gsgn-solitary-u} to initialize the
the velocity $\overline{v}(x,0)$. 
Besides that, for the hyperbolic SGN equations
we also set 
$\eta(x,0) = z(x,0)-b(x)$,
$w(x,0) = (-D+ \overline{v}(x,0)) z^{'}(x,0)$, $\zeta(x,0)=0$,
$\xi(x,0) = 0$, and $r(x,0) = z^{'}(x,0)$ for $ x \in [-200, 250]$m.
In the computations, the parameter values in~\eqref{eq:hump-exp}
are given by
\[
\begin{pmatrix}
 a_{1} &  a_{2} &  a_{3} \\
 b_{1} &  b_{2} &  b_{3} \\
 x_{1} &  x_{2} &  x_{3} 
\end{pmatrix} = 
 \begin{pmatrix}
 -0.1\text{m} & 0.2\text{m} & 0.3\text{m} \\
 10\text{m}^{-2}  & 20\text{m}^{-2} & 40\text{m}^{-2}  \\
 -80\text{m}  & -40\text{m} & 60\text{m} 
 \end{pmatrix}
\]
for $N=3$.

\begin{figure}
\begin{center}
\begin{tabular}{cc}
\begin{minipage}{3.0in}
\hskip -0.1in
 \includegraphics[width= 2.5in]
   {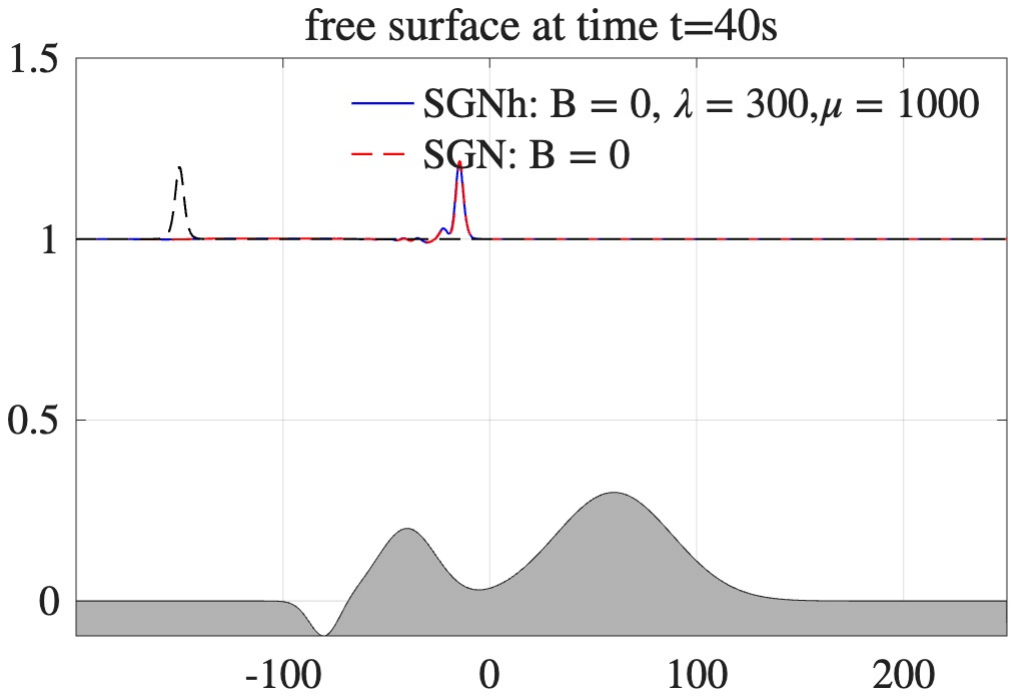}
\end{minipage}
&
\begin{minipage}{3.0in}
\hskip -1.0in
 \includegraphics[width= 2.5in]
   {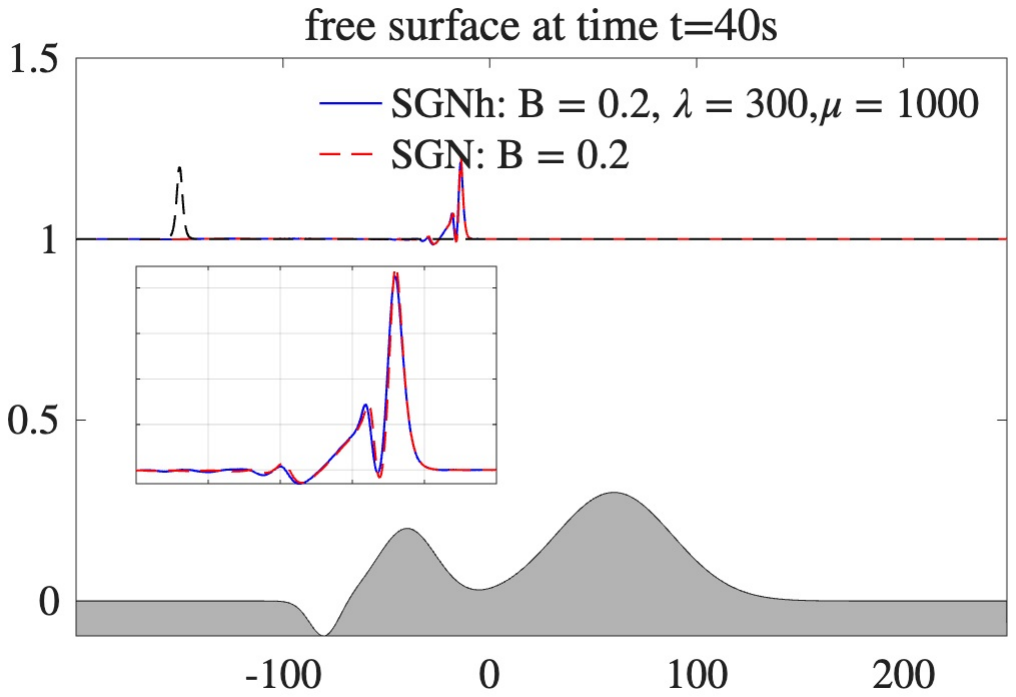}
\end{minipage} 
\end{tabular}
 \vskip -1.8in
\begin{tabular}{cc}
\begin{minipage}{3.0in}
 \hskip -0.1in
 \includegraphics[width= 2.5in]
   {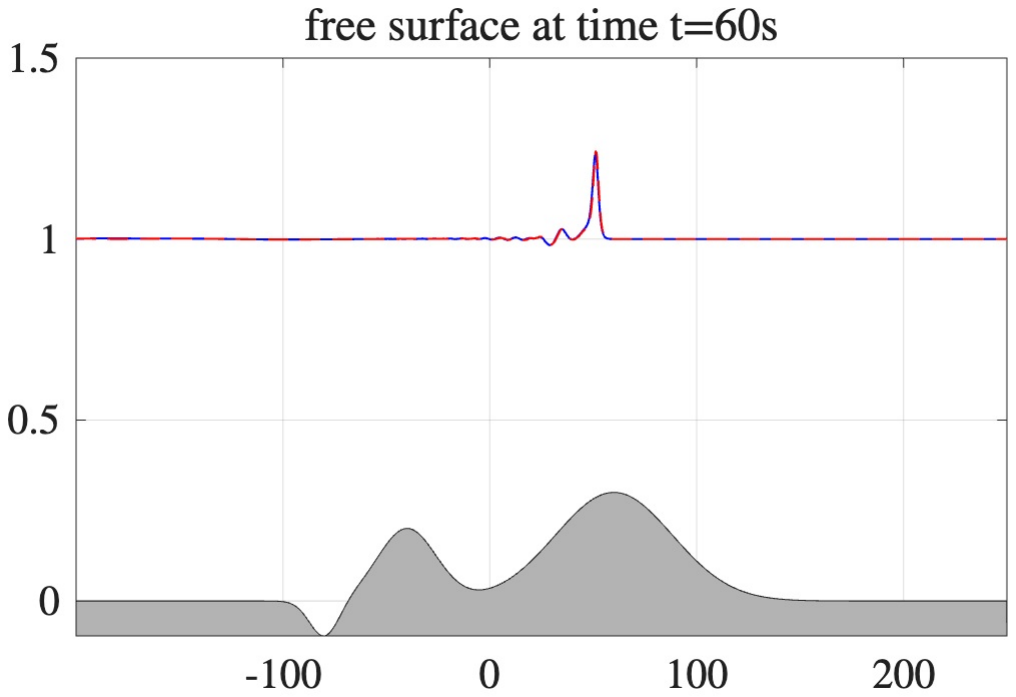}
\end{minipage}
&
\begin{minipage}{3.0in}
\hskip -1.0in  
 \includegraphics[width= 2.5in]
   {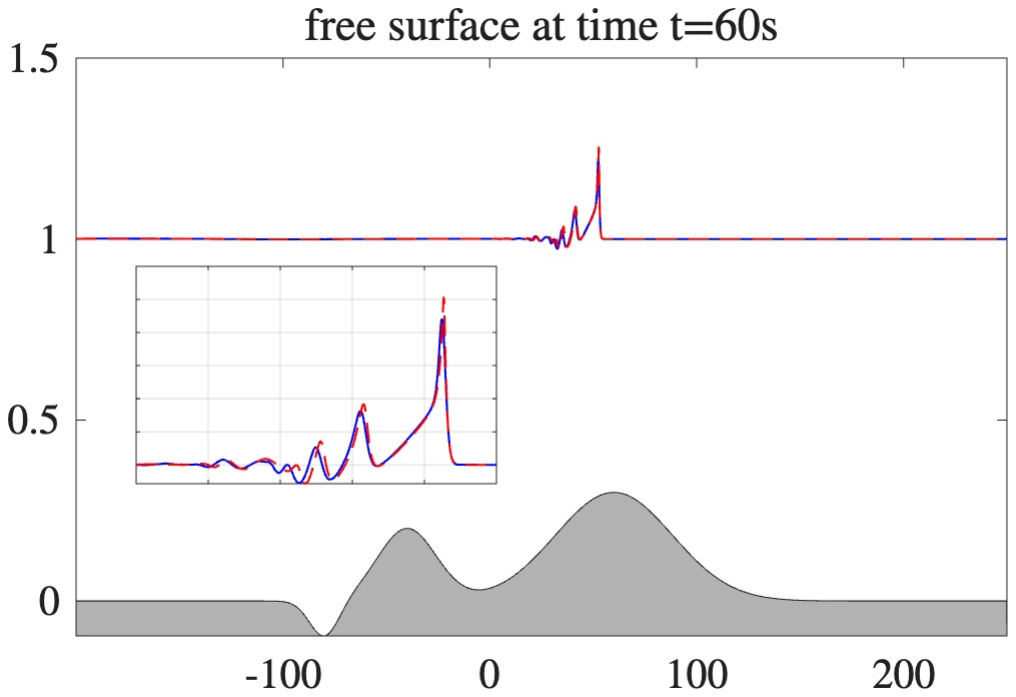}
\end{minipage}
\end{tabular}
\vskip -1.8in
\begin{tabular}{cc}
\begin{minipage}{3.0in}
\hskip -0.1in
 \includegraphics[width= 2.5in]
   {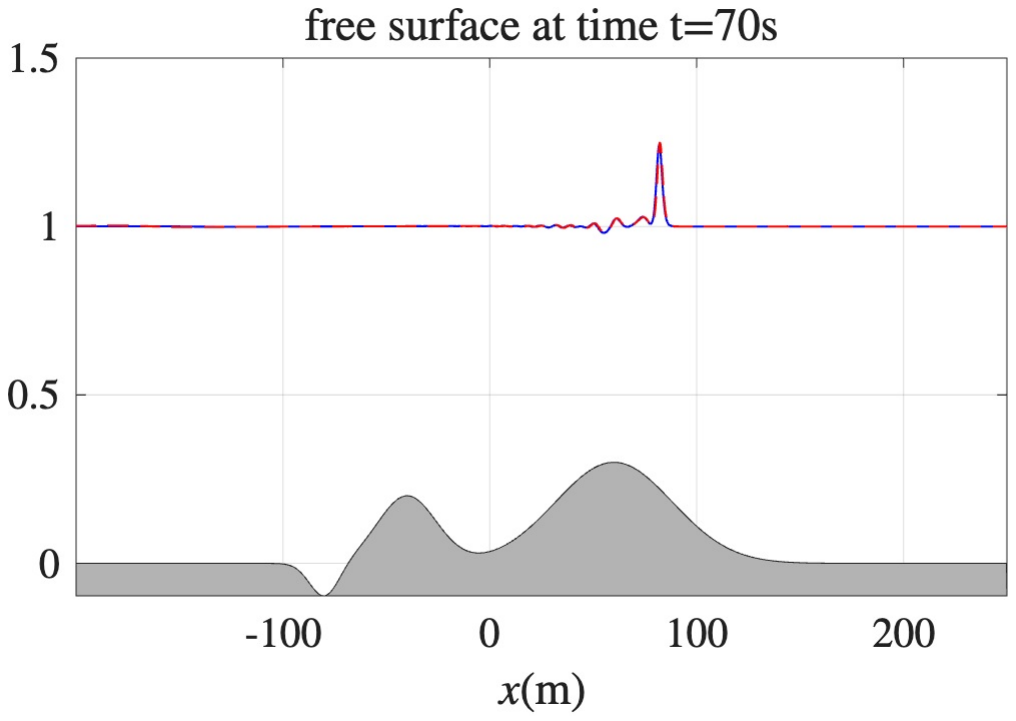}
\end{minipage}
&
\begin{minipage}{3.0in}
 \hskip -1.0in
 \includegraphics[width= 2.5in]
   {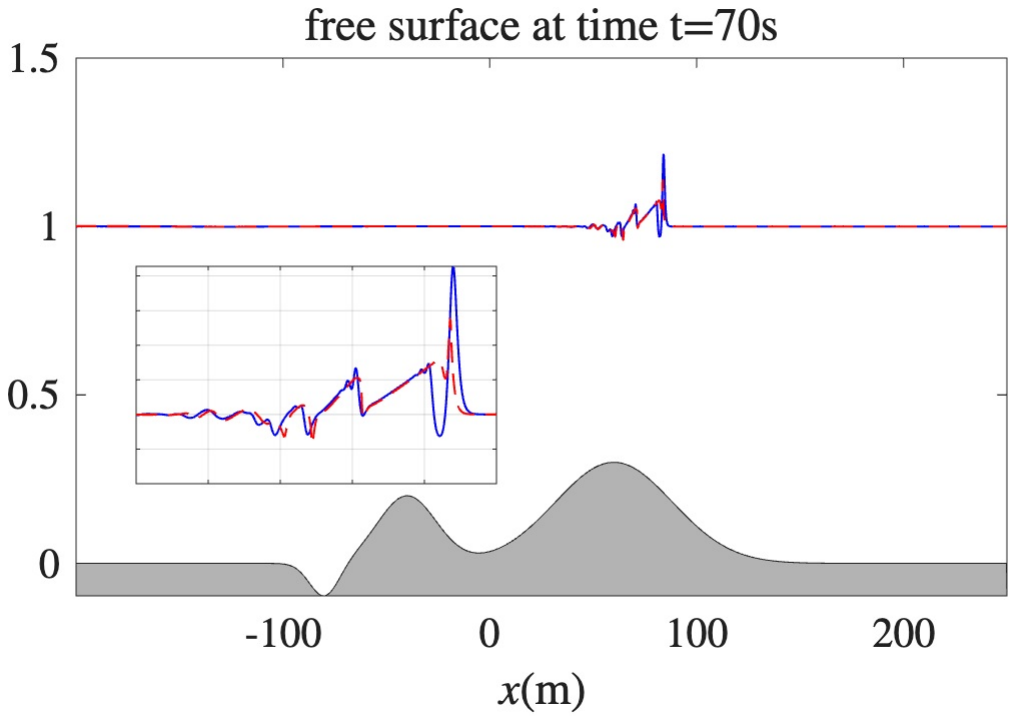}
\end{minipage}
\end{tabular}
\vskip -1.8in
\begin{tabular}{cc}
\begin{minipage}{3.0in}
\hskip -0.1in
 \includegraphics[width= 2.5in]
   {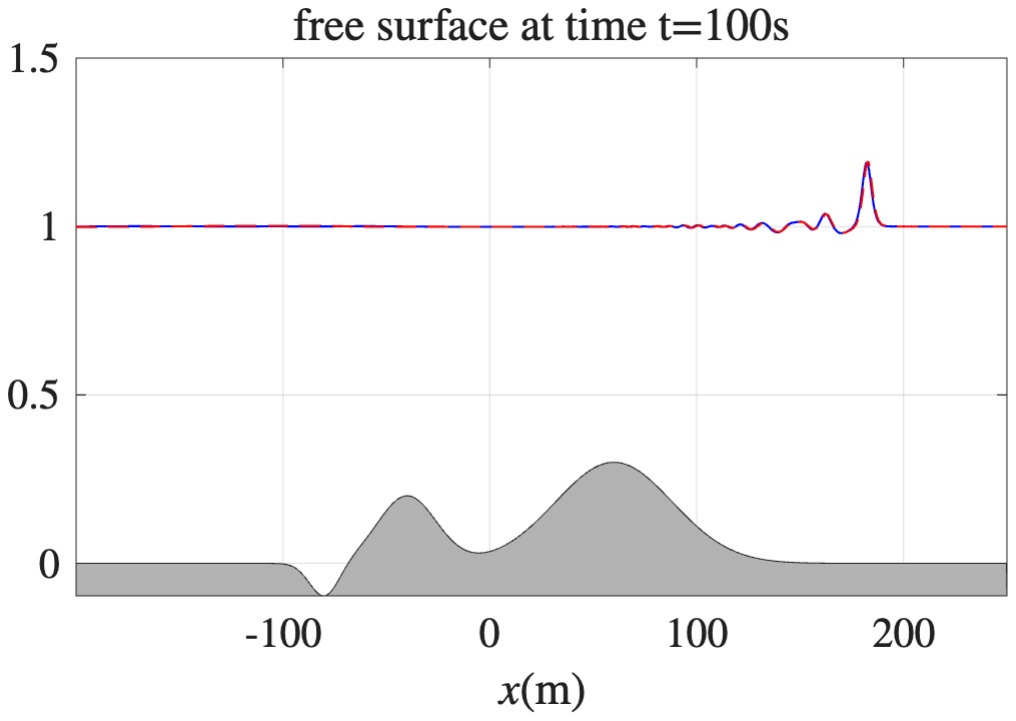}
\end{minipage}
&
\begin{minipage}{3.0in}
 \hskip -1.0in
 \includegraphics[width= 2.5in]
   {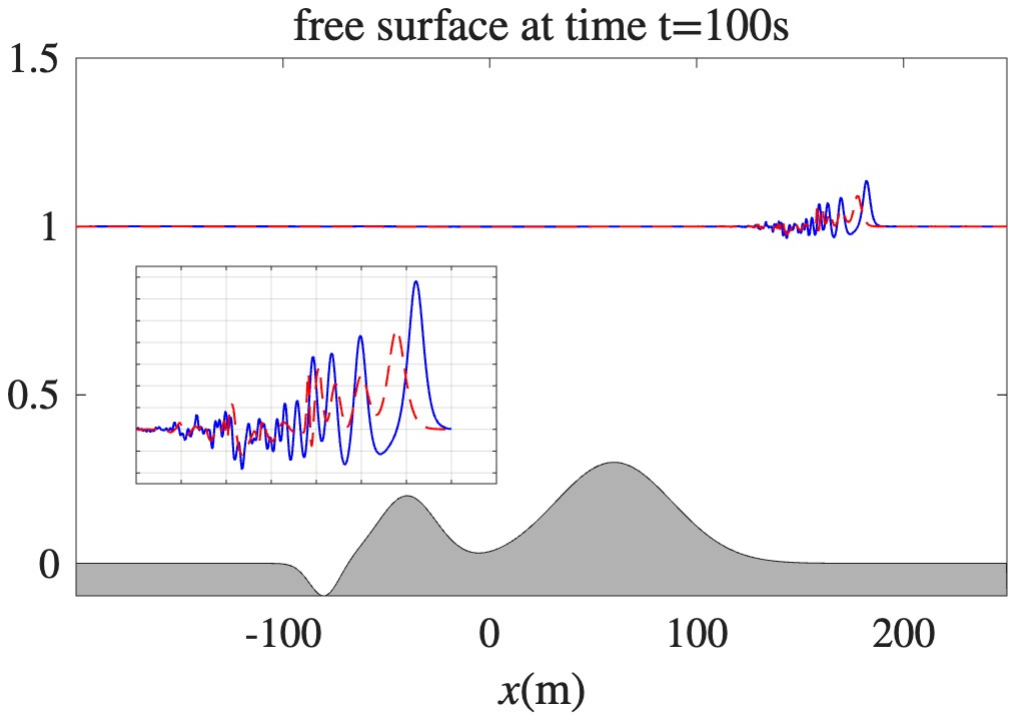}
\end{minipage}
\end{tabular}
\end{center}    
  \vskip -1.1in
   \caption{
    Numerical solutions for the elevation solitary wave 
    with a Froude number of $1.2$ over
    a hole and two humps.
    The results in the left column are for 
    the Bond number $\mathrm{B} = 0$, and in the right 
    column are for $\mathrm{B} = 0.2$.
    The free surface $z$ for the SGNh (the blue solid line) and 
    SGN (the red dashed line) solutions are shown at 
    four different times $t=40$s, $60$s, $70$s, and $100$s. 
    The black dashed line in
    the plots (first row) is the initial condition
    at time $t=0$. In each of the $\mathrm{B}=0.2$ plots,
    a zoom plot is inserted.
            }
    \label{fig:solitary-hole-humps-1}
\end{figure}

Figure~\ref{fig:solitary-hole-humps-1} shows 
the numerical solutions for the elevation solitary wave 
of a Froude number of $1.2$ computations
with the Bond numbers $\mathrm{B}= 0$ and $0.2$
at four different times $t=40$s, $60$s, $70$s, and $100$s, 
where the solitary wave was constructed with
the roots $h_{1} = h_{2} = \overline{h}$ and $h_{3} = 1.2$m
and the mesh size was $\Delta x = 2 \times 10^{-2}$m. 
From the plots, for $\mathrm{B} =0$ we observe good solution agreement
between the SGN and the SGNh solutions at all times.
However, for $\mathrm{B} =0.2$, we observe good solution agreement
until time $t=60$s, but
but notice some solution discrepancy as time goes on;
This is clearly seen in the zoomed-in plots.

\begin{figure}
\begin{center}
  \vskip -0.3in
 \includegraphics[width=0.8\linewidth]
   {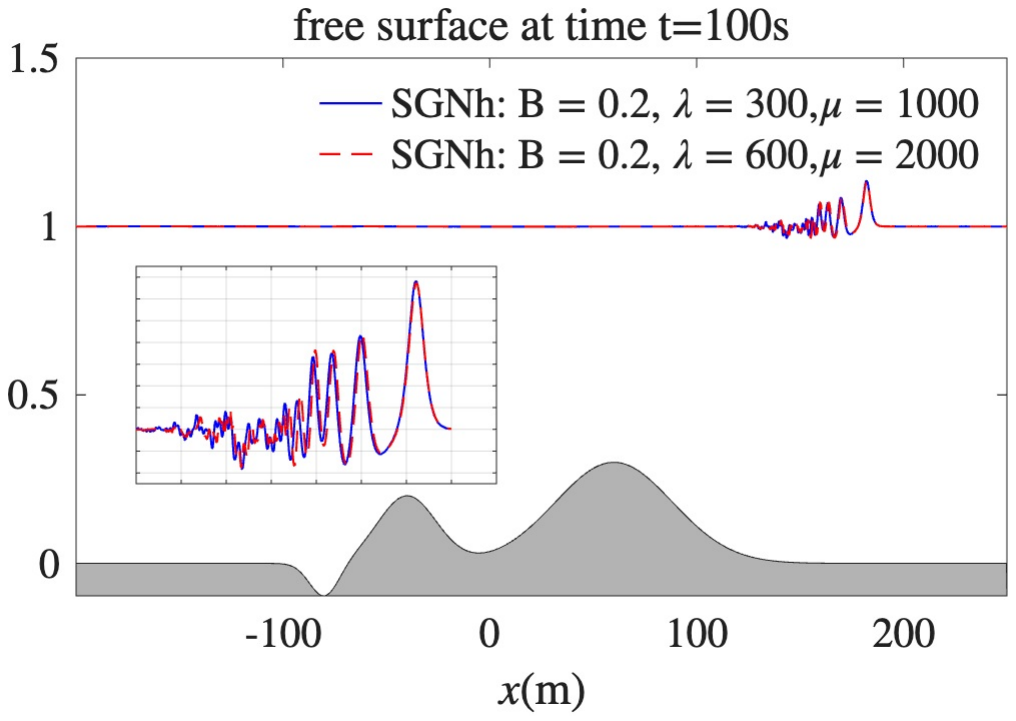}
  \vskip -1.5in
 \caption{A convergence study of the SGNh solutions on $\lambda$ and
   $\mu$ for a solitary wave over a hole and humps. The
   results of the free surface $z$ are shown at time $t=100$s
   for two different sets $(\lambda,\mu)= (300,1000)$ and
   $(\lambda,\mu) = (600,2000)$.
          }
   \label{fig:solitary-hole-hump-1-2mu}
\end{center}

\begin{center}
\vskip -0.9in
\begin{tabular}{cc}
\begin{minipage}{3.0in}
\hskip -0.1in
 \includegraphics[width= 2.5in]
   {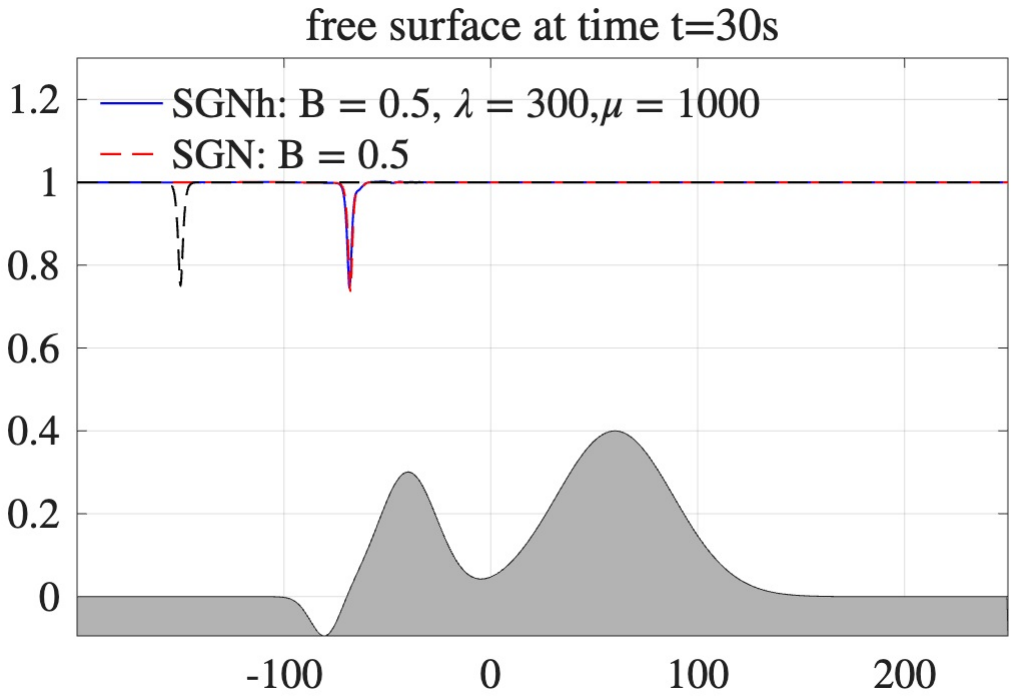}
\end{minipage}
&
\begin{minipage}{3.0in}
\hskip -1.0in
 \includegraphics[width= 2.5in]
   {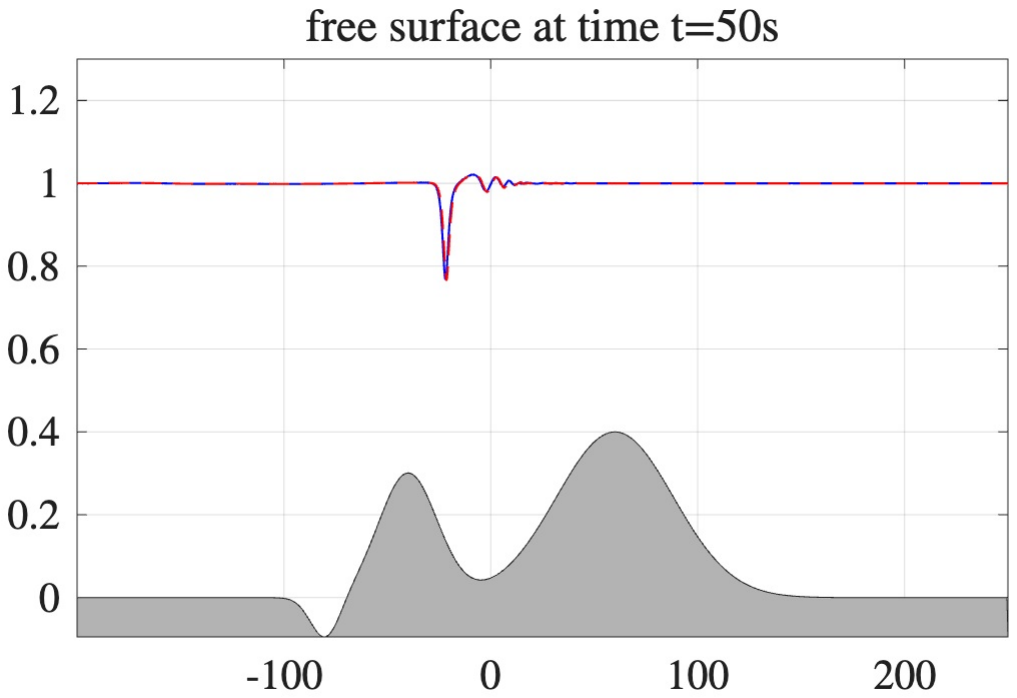}
\end{minipage} 
\end{tabular}
 \vskip -1.8in
\begin{tabular}{cc}
\begin{minipage}{3.0in}
 \hskip -0.1in
 \includegraphics[width= 2.5in]
   {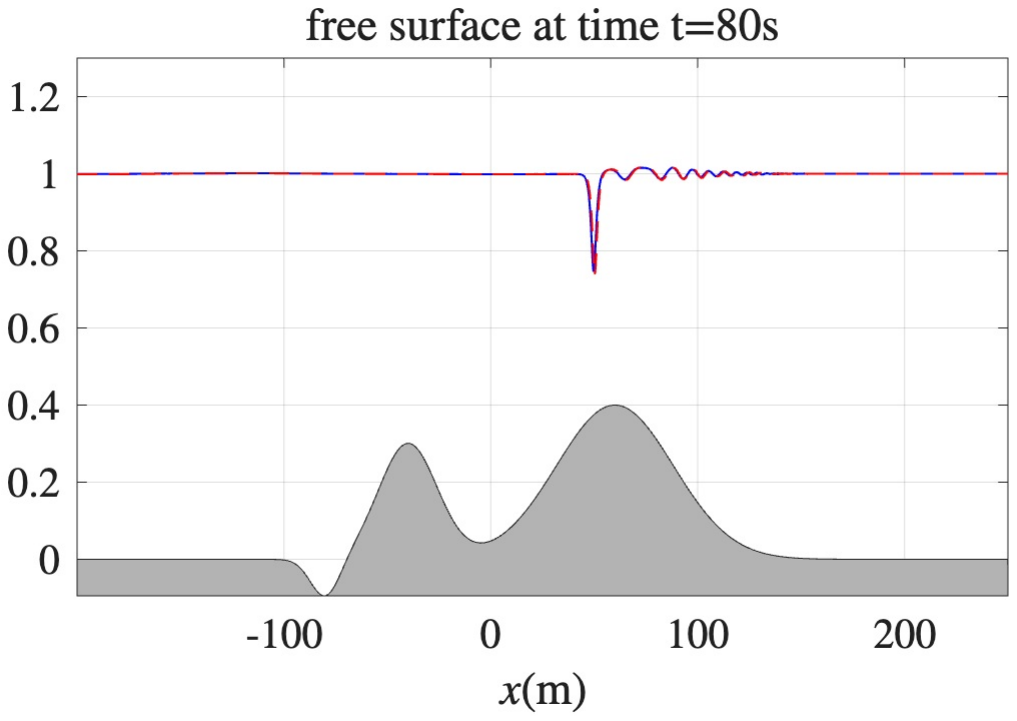}
\end{minipage}
&
\begin{minipage}{3.0in}
\hskip -1.0in  
 \includegraphics[width= 2.5in]
   {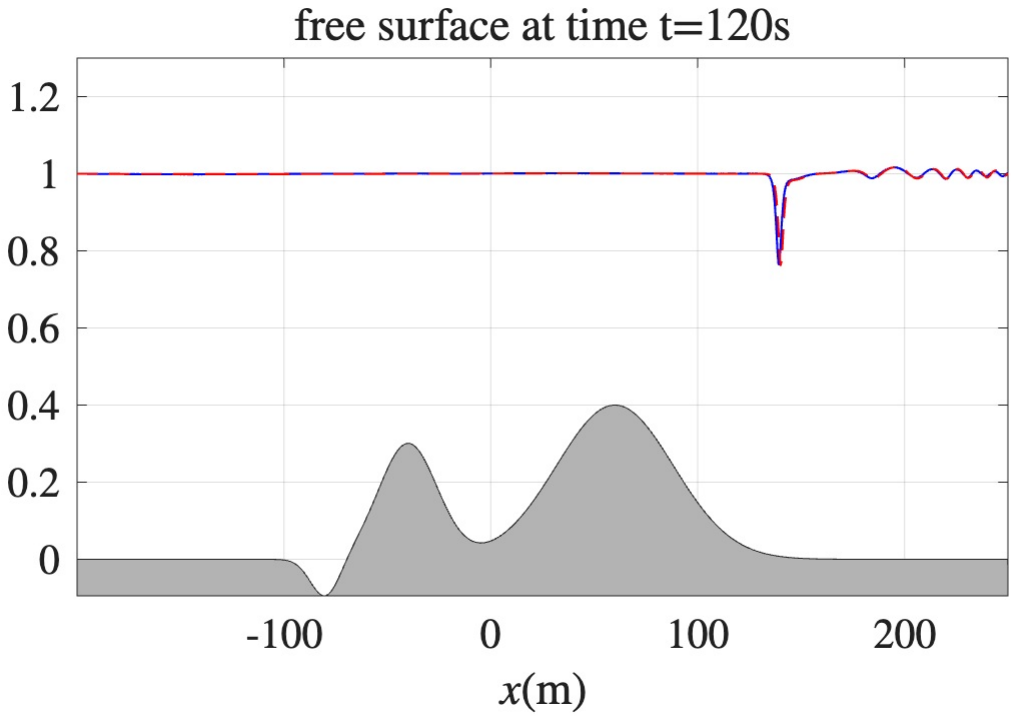}
\end{minipage}
\end{tabular}
\end{center}    
  \vskip -1.1in
   \caption{
    Numerical solutions for the depression solitary wave over
    a hole and two humps.
    The results for 
    the Bond number $\mathrm{B} = 0.5$.
    The free surface $z$ for the SGNh (the blue solid line) and 
    SGN (the red dashed line) solutions are shown at 
    four different times $t=30$s, $50$s, $80$s, and $120$s. 
    The black dashed line in
    the plots (first row) is the initial condition
    at time $t=0$.
            }
    \label{fig:solitary-hole-humps-2}
\end{figure}

It is important to mention that our SGN solutions 
were computed based on a mild-bottom approximation 
model~\eqref{eq:sgn-capi-topo-1d-numerics}, while our
SGNh solutions were computed based on a general-bottom
approximation. 
For $\mathrm{B} < 1/3$, the solitary wave passing over 
topography would certainly produce different dispersive tails, 
which affect the solutions.
Nevertheless, as far as the global structure is concerned,
these two solutions are qualitatively similar.
To show the convergence of our SGNh solutions,
we performed a parameter study on $\lambda$ and $\mu$.
Figure~\ref{fig:solitary-hole-hump-1-2mu} shows the 
result of the free surface $z$ at time $t=100$s 
for two different sets of
parameters $(\lambda, \mu )= (300, 1000)$ and 
$(\lambda, \mu) = (600, 2000)$. 
We observe good agreement on the location and
the amplitude of the leading solitary wave, and 
the qualitative agreement on the dispersive tails.

We continue showing
the numerical solutions for the depression solitary wave 
with a Froude number of $0.75$ over the 
topography~\eqref{eq:hump-exp}, where we use
the same set of
parameters $a_{k}$, $b_{k}$, and $x_{k}$ as before,
except $a_{2} = 0.3$m and $a_{3} = 0.4$m, yielding
a sharper topography.
The results with the Bond numbers $\mathrm{B}= 0.5$
are presented in Fig.~\ref{fig:solitary-hole-humps-2}
at four different times $t=30$s, $50$s, $80$s, and $120$s,
In this case,
we observe excellent solution agreement
between the SGN and the SGNh solutions; the precursors
resulting from the solitary wave propagation give less
prominent effect on the global structure of the solutions.

\section{Conclusion}
 We have developed a new hyperbolic model 
 of the SGN equations for arbitrary bottom topography 
 and in the presence of surface-tension effects.
 The model is derived based on an augmented Lagrangian approach
 (cf.~\cite{Favrie_2017,Dhaouadi_2018,Busto_2021,Dhaouadi_Gavrilyuk_Vila_2022}), 
 where the corresponding Euler–Lagrange equations are hyperbolic and
 approximate the original SGN equations with good accuracy.
 This approach allows us to use the state-of-the-art well-balanced
 scheme for the numerical resolution of the hyperbolic part
 of the equations, and an exact ODE solver for the
 relaxation source terms.
 Sample numerical results presented in the paper
 are compared with the mild-bottom approximation of the
 SGN equations, showing good agreement of the solutions
 for the flat and mild bottom cases, but some solution discrepancy
 for a complex topography case when the Bond number $\mathrm{B} < 1/3$.
 Ongoing work aims to extend this approach to two-dimensional problems,
 complex geometries, and more general boundary conditions. 
 The development of efficient numerical methods for
 the exact SGN equations without the
 mild-bottom approximation will also be considered.

\paragraph{Acknowledgments}
KMS was supported by the grants NSTC-114-2115-M-002-008
and NSTC-115-2115-M-002-009.

\appendix

\section{Variational derivation of the hyperbolic SGN systems
         with capillarity over topography
         \label{Appendix1}}

 The use of Hamilton’s principle to derive the governing equations of classical continuum mechanics is explained, for example, in \cite{Berdichevsky_2009,Gavrilyuk_2011}. We generalise this approach to a non-classical problem involving an augmented Lagrangian.  
 
 Let $\boldsymbol x=\boldsymbol\varphi_{t}(\mathbf{X})$ be the flow mapping from the reference configuration with  the Lagrangian coordinates $\boldsymbol X$ to the actual configuration  at time $t$ with the Eulerian coordinates $\boldsymbol x$.  
Consider  a one-parameter \textit{family of virtual motions} of the medium such
that 
\begin{equation*}
	\left. {\mbox{\boldmath$\Phi$}}_{t}(\mathbf{X,}\varepsilon )\right\vert
	_{\varepsilon =0}={\mbox{\boldmath$\varphi$}}_{t}(\mathbf{X}).
\end{equation*}%
Here $\varepsilon $ is a scalar defined in the vicinity of zero. We define
the \textit{virtual displacement} ${\delta }\boldsymbol{x}\left( t,\boldsymbol{X}
\right) $ associated with the virtual motion : 
\begin{equation}
	{\delta }\boldsymbol{x}\left(t,\boldsymbol{X}\right) =\left. \frac{\partial \boldsymbol{\Phi}_{t}(\boldsymbol{X},\varepsilon )}{\partial \varepsilon }
	\right\vert _{\varepsilon =0}.  \label{variation}
\end{equation}

\noindent Let us consider any quantity $f$ defined in the Eulerian
coordinates (or in the Lagrangian coordinates) 
\begin{equation*}
	(t,\boldsymbol{x})\ \longrightarrow f(t,\boldsymbol{x})
\end{equation*}%
or 
\begin{equation*}
	(t,\boldsymbol{X})\rightarrow f(t,\boldsymbol{X}).
\end{equation*}
We abuse the notation by using the same letter $f$ for completely different
functions, because the last one is obtained from the first one by replacing $\boldsymbol{x}=\boldsymbol{\varphi}_{t}(\boldsymbol{X})$. 
 The
corresponding virtual families of $f$ in the Eulerian coordinates will be
denoted by $\hat{f}(t,\boldsymbol{x},\varepsilon )$ and $\tilde{f}(t,\boldsymbol{X}
,\varepsilon)$. They are related by 
\begin{equation}
\tilde{f}(t,\boldsymbol{X}
,\varepsilon)=\hat{f}(t,\boldsymbol{\Phi}_t(\boldsymbol{X}, \varepsilon), \varepsilon). \label{relation_1}
\end{equation}
Let us define the Eulerian variations of $f$ 
\begin{equation*}
	\hat{\delta}f(t,\mathbf{x})=\left. \frac{\partial \hat{f}}{\partial
		\varepsilon }\right\vert_{\varepsilon =0}
\end{equation*}%
and the Lagrangian variation : 
\begin{equation*}
	\tilde{\delta}f(t,\mathbf{X})=\left. \frac{\partial \tilde{f}}{\partial
		\varepsilon }\right\vert _{\varepsilon =0}.
\end{equation*}%
Differentiating (\ref{relation_1}) with respect to $\varepsilon$ we obtain
the following relation between two types of variations : 
\begin{equation}
	\tilde{\delta}f=\hat{\delta}f+\frac{\partial f}{\partial \boldsymbol{x}}\delta 
\boldsymbol{x}=\hat{\delta}f+\nabla f\cdot \delta \boldsymbol{x}.
	\label{two_variations}
\end{equation}
The variation of the velocity is direct : 
\begin{equation*}
	\tilde{\delta}\overline{\boldsymbol{v}}=\frac{\partial \delta \boldsymbol{x}}{\partial t},\quad 
\hat\delta\overline{\boldsymbol{v}}=\frac{d\delta \boldsymbol{x}}{dt}-\frac{\partial \overline{\boldsymbol{v}}}{\partial \mathbf{x}}\delta \boldsymbol{x}.
\end{equation*}
Here, for simplicity, we abuse the notations by using the same notation $\delta\boldsymbol x$ as a function of $(t, \boldsymbol{X})$ (in the case of Lagrangian variations) and as a function of  $(t, \boldsymbol{x})$ in the case of the Eulerian variations. 
The variations of $h$ following from the mass conservation law  :
\begin{equation*}
	h_t+{\rm div}(h \overline{\boldsymbol{v}})=0, 
	\end{equation*}
	are 
\begin{equation*}
	\tilde \delta h = -h{\rm div}(\delta{\boldsymbol x}), \quad \hat\delta h=- {\rm div}(h \delta \boldsymbol{x}).
\end{equation*}
Since total time derivatives of $\eta$ and $\zeta$ depend on $\overline{\boldsymbol{v}}$, we get  
\begin{equation*}
	\hat\delta( \dot\eta) =\hat\delta\overline{\boldsymbol{v}}\cdot\nabla\eta, \quad 	\hat\delta( \dot\zeta) =\hat\delta\overline{\boldsymbol{v}}\cdot\nabla\zeta.
\end{equation*}
The momentum  equation comes from the Eulerian variation of Hamilton's action.  Below, we systematically omit  the full  divergence terms because they vanish after integrating over the space-time domain ($\delta \boldsymbol x  $ vanishes on the boundary). For Hamilton's action of the form 
\begin{equation}
{\mathcal A}=\int_{t_0}^{t_1} \hat{\mathcal L}dt =\int_{t_0}^{t_1}\int_{R^2} \left(\frac{ h\left| \overline{\boldsymbol{v}}\right|^2 }{ 2 } - W(h, \eta,\dot{\eta},\nabla \eta, \zeta, \dot\zeta, \nabla \zeta, b) \right)d \boldsymbol{x}\, d\, t, 
	\end{equation} 
between given time instants $t_0$ and $t_1$, its variation is 
\begin{equation}
\begin{aligned}
  \label{action}
\delta{\mathcal A} & =
 \int_{t_0}^{t_1}\int_{R^2} \hat\delta\left(\frac{ h\left| \overline{\boldsymbol{v}}\right|^2 }{2} - W(h, \eta,\dot{\eta},\nabla \eta, \zeta, \dot\zeta, \nabla \zeta, b) \right)d \boldsymbol{x}\, dt \\
 & =\int_{t_0}^{t_1}\int_{R^2}\left(\left(\frac{\vert\overline{\boldsymbol{v}}\vert^2}{2}-W_h\right)\hat\delta h+\left(h\overline{\boldsymbol{v}}-W_{\dot \eta}\nabla\eta -W_{\dot \zeta}\nabla \zeta\right)\cdot\hat\delta\overline{\boldsymbol v}\right) d\boldsymbol x \, dt \\
 &= \int_{t_0}^{t_1}\int_{R^2}\left(h\nabla\left(\frac{\vert\overline{\boldsymbol{v}}\vert^2}{2}-W_h\right)\cdot\delta\boldsymbol x+\left(h\overline{\boldsymbol{v}}-W_{\dot \eta}\nabla\eta -W_{\dot \zeta}\nabla \zeta\right)\cdot \left(\frac{\partial \delta\boldsymbol{x}}{\partial t}+\frac{\partial \delta\boldsymbol{x}}{\partial \boldsymbol{x}}\overline{\boldsymbol{v}}-\frac{\partial \overline{\boldsymbol{v}}}{\partial \boldsymbol{x}}\delta\boldsymbol x\right)\right) d\boldsymbol x \, dt \\
 & =\int_{t_0}^{t_1}\int_{R^2} \left(h\nabla\left(\frac{\vert\overline{\boldsymbol{v}}\vert^2}{2}-W_h\right)\cdot\delta\boldsymbol x-\frac{\partial}{\partial t}\left(h\overline{\boldsymbol{v}}-W_{\dot \eta}\nabla\eta -W_{\dot \zeta}\nabla \zeta\right)\cdot \delta\boldsymbol{x}\right)\, d\boldsymbol x \, dt \\
 &=\int_{t_0}^{t_1}\int_{R^2}\left(h\nabla\left(\frac{\vert\overline{\boldsymbol{v}}\vert^2}{2}-W_h\right)\cdot\delta\boldsymbol x-\frac{\partial}{\partial t}\left(h\overline{\boldsymbol{v}}-W_{\dot \eta}\nabla\eta -W_{\dot \zeta}\nabla \zeta\right)\cdot\delta\boldsymbol x\right)\, d\boldsymbol x\, d t \\
 & +\int_{t_0}^{t_1}\int_{R^2}\left(\left(h\overline{\boldsymbol{v}}-W_{\dot \eta}\nabla\eta -W_{\dot \zeta}\nabla \zeta\right)\left(\frac{\partial \delta\boldsymbol{x}}{\partial \boldsymbol{x}}\overline{\boldsymbol{v}}-\frac{\partial \overline{\boldsymbol{v}}}{\partial \boldsymbol{x}}\delta\boldsymbol x\right)\right)\, d\boldsymbol x \, dt .
\end{aligned}
\end{equation}
Presenting the action \eqref{action} as a linear functional of
$\delta\boldsymbol x$, we finally  get the momentum equation in the form (below, $\eta''$ and $\zeta''$ denote the corresponding Hessian matrices with respect to $\boldsymbol x$ ) :
\begin{equation*}
	\left(h\overline{\boldsymbol{v}}-W_{\dot \eta}\nabla\eta -W_{\dot \zeta}\nabla \zeta\right)_t+{\rm div}\left(\overline{\boldsymbol{v}}\otimes\left(h\overline{\boldsymbol{v}}-W_{\dot \eta}\nabla\eta -W_{\dot \zeta}\nabla \zeta\right)\right) -\left(\frac{\partial \overline{\boldsymbol v}}{\partial \boldsymbol x}\right)^T\left(W_{\dot \eta}\nabla\eta +W_{\dot \zeta}\nabla \zeta\right)+ h\nabla\left(W_h\right)=0.
\end{equation*}
Or, 
\begin{equation*}
	\left(h\overline{\boldsymbol{v}}\right)_t+{\rm div}\left(h\overline{\boldsymbol{v}}\otimes \overline{\boldsymbol{v}}+\left(hW_h-W\right)\boldsymbol{I}\right)
\end{equation*}
\begin{equation*}
	+W_\eta\nabla \eta+W_{\dot\eta}\nabla( \dot \eta)+\eta''W_{\nabla\eta}+W_\zeta\nabla \zeta+\zeta''W_{\nabla\zeta}+W_{\dot\zeta}\nabla( \dot \zeta)+W_b\nabla b
\end{equation*}
\begin{equation*}
	-\left(W_{\dot \eta}\nabla\eta +W_{\dot \zeta}\nabla \zeta\right)_t-{\rm div}\left(\overline{\boldsymbol{v}}\otimes\left(W_{\dot \eta}\nabla\eta+W_{\dot \zeta}\nabla \zeta\right)\right) -\left(\frac{\partial \overline{\boldsymbol v}}{\partial \boldsymbol x}\right)^T\left(W_{\dot \eta}\nabla\eta +W_{\dot \zeta}\nabla \zeta\right)=0.
\end{equation*}
It implies \begin{equation*}
	\left(h\overline{\boldsymbol{v}}\right)_t+{\rm div}\left(h\overline{\boldsymbol{v}}\otimes \overline{\boldsymbol{v}}+\left(hW_h-W\right)\boldsymbol{I}+\frac{\partial W}{\partial \nabla \eta}\otimes \nabla\eta+\frac{\partial W}{\partial \nabla\zeta}\otimes \nabla\zeta\right)
\end{equation*}
\begin{equation*}
	-{\rm div}\left(\frac{\partial W}{\partial \nabla \eta}\right)\nabla\eta-{\rm div}\left(\frac{\partial W}{\partial \nabla \zeta}\right)\nabla\zeta
\end{equation*}
\begin{equation*}	+W_\eta\nabla \eta+W_{\dot\eta}\nabla( \dot \eta)+W_\zeta\nabla \zeta+W_{\dot\zeta}\nabla( \dot \zeta)+W_b\nabla b
\end{equation*}
\begin{equation*}
	-\left(W_{\dot \eta}\nabla\eta +W_{\dot \zeta}\nabla \zeta\right)_t-{\rm div}\left(\overline{\boldsymbol{v}}\otimes\left(W_{\dot \eta}\nabla\eta+W_{\dot \zeta}\nabla \zeta\right)\right) -\left(\frac{\partial \overline{\boldsymbol v}}{\partial \boldsymbol x}\right)^T\left(W_{\dot \eta}\nabla\eta +W_{\dot \zeta}\nabla \zeta\right)=0.
\end{equation*}
Here, the divergence of a second order tensor $\boldsymbol A$ is a vector denoted ${\rm div} \boldsymbol A$ and  defined as 
\begin{equation*}
	{\rm div}(\boldsymbol A  \boldsymbol h)={\rm div}(\boldsymbol A)\boldsymbol h
\end{equation*} 
for any constant vector $\boldsymbol h$ (the divergence of a second order tensor is the divergence of each column). In particular, it implies the following formula for the tensor product of vector fields  $\boldsymbol a$ and  $\boldsymbol b$ : 
\begin{equation*}
{\rm div}(\boldsymbol a \otimes \boldsymbol b)={\rm div}(\boldsymbol a) \boldsymbol b+\frac{\partial \boldsymbol b}{\partial \boldsymbol x}\boldsymbol a.
	\end{equation*} 
Using the identities
\begin{equation*}
	\nabla\left(\dot\eta\right)=\frac{d}{dt}\left(\nabla \eta\right)+\left(\frac{\partial \overline{\boldsymbol{v}}}{\partial \boldsymbol x}\right)^T\nabla\eta, \quad \nabla\left(\dot\zeta\right)=\frac{d}{dt}\left(\nabla \zeta\right)+\left(\frac{\partial \overline{\boldsymbol{v}}}{\partial \boldsymbol x}\right)^T\nabla\zeta
\end{equation*}
and the Euler-Lagrange equations  \eqref{variation_eta} and \eqref{variation_zeta}, we get the  momentum equation in the  form 
\begin{equation*}
	\left(h\overline{\boldsymbol{v}}\right)_t+{\rm div}\left(h\overline{\boldsymbol{v}}\otimes \overline{\boldsymbol{v}}+\left(hW_h-W\right)\boldsymbol{I}+\frac{\partial W}{\partial \nabla \eta}\otimes \nabla\eta+\frac{\partial W}{\partial \nabla\zeta}\otimes \nabla\zeta\right)+W_b\nabla b =0.
\end{equation*}
For time independent bottom, $b=b(\boldsymbol{x})$, the corresponding  energy equation is fully conservative and can be written as (the proof is direct) :
\[
\begin{aligned}   
  & \left(\frac{h\vert{\overline{\boldsymbol{v}}}\vert^2}{2}+W-\dot\eta W_{\dot\eta} -\dot\zeta W_{\dot\zeta}\right)_t+{\rm div}\left(\overline{\boldsymbol{v}}\left(\frac{h\vert{\overline{\boldsymbol{v}}}\vert^2}{2}+W-\dot\eta W_{\dot\eta} -\dot\zeta W_{\dot\zeta}\right) +
	\right. \\
& \hskip 0.6in
	\left.	\left(hW_h-W\right)\overline{\boldsymbol{v}}+\frac{\partial W}{\partial \nabla \eta} \nabla\eta\cdot \overline{\boldsymbol{v}}+\frac{\partial W}{\partial \nabla\zeta}\nabla\zeta\cdot \overline{\boldsymbol{v}}-\dot\eta W_{\nabla\eta} -\dot\zeta W_{\nabla\zeta}\right) =0.
\end{aligned}
\]
In our case; $W$ depends only on $ \boldsymbol R=\nabla(\eta+\zeta)$, and not separately on $\nabla \eta$ and $\nabla \zeta$. Hence, the final form of the momentum and energy  equations is 
\[
\begin{aligned}   
 & \left(h\overline{\boldsymbol{v}}\right)_t+{\rm div}\left(h\overline{\boldsymbol{v}}\otimes \overline{\boldsymbol{v}}+\left(hW_h-W\right)\boldsymbol{I}+\frac{\partial W}{\partial \boldsymbol R}\otimes \boldsymbol R\right)+W_b\nabla b =0, \\
 & \left(\frac{h\vert{\overline{\boldsymbol{v}}}\vert^2}{2}+W-\dot\eta W_{\dot\eta} -\dot\zeta W_{\dot\zeta}\right)_t +
 {\rm div}\left(\overline{\boldsymbol{v}}\left(\frac{h\vert{\overline{\boldsymbol{v}}}\vert^2}{2}+W-\dot\eta W_{\dot\eta} -\dot\zeta W_{\dot\zeta}\right)+ \right. \\
&  \hskip 0.6in
 \left.	\left(hW_h-W\right)\overline{\boldsymbol{v}}+\frac{\partial W}{\partial \boldsymbol R} \left(\boldsymbol R\cdot \overline{\boldsymbol{v}}\right)-\left(\dot\eta+\dot\zeta \right)\frac{\partial W}{\partial \boldsymbol R} \right) =0.
\end{aligned}
\]
 
\section{Travelling wave solutions of the SGN equations with
   capillarity \label{sec:sgn-periodic}}

Here we want to find the travelling wave solutions of
the SGN equations with capillarity over a flat bottom topography.
We consider the equations written in the form
\begin{subequations}
 \label{eq:sgn-capi-1d}
  \begin{align}
  & h_{t}+ \left (h \overline{v} \right)_{x} = 0,   
    \label{eq:sgn-capi-1d-mass} \\
  & \left (h \overline{v} \right )_t + 
    \left( h \overline{v}^2 + \frac{1}{2} gh^2
    +\frac{1}{3}h^{2}\ddot{h} -
   \frac{\sigma}{\rho}
   \left ( \frac{hh_{xx}}{(1+h_{x})^{3/2}}+
           \frac{1}{\sqrt{1+h_{x}^2}}
     \right )
    \right )_{x} = 0, 
    \label{eq:sgn-capi-1d-mom} 
 \end{align}
\end{subequations}
as our model system (cf.~\cite{cdg:gsgn-rspa-2016}).
Assuming the travelling wave solutions take the form 
$(h(\xi), \overline{v}(\xi))$,
where $\xi = x-Dt$; $D$ is a non-zero constant.
From~\eqref{eq:sgn-capi-1d-mass} and~\eqref{eq:sgn-capi-1d-mom}, 
we have
\[
 \begin{aligned}
  & -D h^{'} + (h \overline{v})^{'} = 0, \\
  & -D (h \overline{v})^{'} +
    \left (h \overline{v}^{2} + \frac{1}{2} gh^{2} +
      \frac{1}{3} h^{2} \, 
      \dot{\overbrace{(-D+ \overline{v}) h^{'}}}- 
   \frac{\sigma}{\rho}
   \left ( \frac{hh^{''}}{\sqrt{(1+h^{'2})^{3}}}+
           \frac{1}{\sqrt{1+h^{'^2}}}
     \right )
      \right )^{'} = 0. 
 \end{aligned}
\]
Here ``prime'' denotes the derivative with respect to $\xi$.
Integrating the above equations once, one obtains
\begin{subequations}
 \begin{align}
  & -D h + h \overline{v} = c_{1}, 
    \label{eq:gsgn-pw-1} \\
  & -D h \overline{v} + h \overline{v}^{2} + \frac{1}{2} gh^{2} -
    \frac{1}{3} h^{2} \, 
   \dot{\overbrace{(-D+ \overline{v}) h^{'}}}- 
   \frac{\sigma}{\rho}
   \left ( \frac{hh^{''}}{\sqrt{(1+h^{'2})^{3}}}+
           \frac{1}{\sqrt{1+h^{'^2}}}
     \right )
     = c_{2}, \label{eq:gsgn-pw-2}
 \end{align}
where $c_{1}$ and $c_{2}$ are constants. Using~\eqref{eq:gsgn-pw-1},
we can write~\eqref{eq:gsgn-pw-2} into the form
\[
 \frac{c_{1}^{2}}{h} + \frac{1}{2} gh^{2} +
      \frac{1}{3} c_{1}^{2} h \left (
          \frac{h^{'}}{h}
          \right )^{'} +
          \frac{\sigma}{\rho}
    \frac{h^{2}}{h^{'}} 
     \left ( \frac{1}{h \sqrt{1+h^{'2}}}
     \right )^{'}
     = c_{2} - D c_{1} \equiv \tilde{c_{2}}.
\]
Multiplying both sides by $h^{'}/(c_{1}^{2} h^{2})$, 
one obtains
\[
 \begin{aligned}
 \frac{h^{'}}{c_{1}^{2} h^{2}} \tilde{c_{2}} & =
    \frac{h^{'}}{c_{1}^{2} h^{2}} 
     \left ( \frac{c_{1}^{2}}{h} + \frac{1}{2} gh^{2} +
      \frac{1}{3} c_{1}^{2}  h \left (
          \frac{h^{'}}{h}
          \right )^{'}  +
       \frac{\sigma}{\rho}
    \frac{h^{2}}{h^{'}} 
     \left ( \frac{1}{h \sqrt{1+h^{'2}}}
     \right )^{'}
   \right ) \\
    & = \frac{h^{'}}{h^{3}}+ 
      \frac{1}{2} \frac{g}{c_{1}^{2}} h^{'}  +
      \frac{h^{'}}{h} \frac{1}{3} \left (
          \frac{h^{'}}{h}
          \right )^{'} + 
    \frac{\sigma}{\rho}
    \frac{1}{c_{1}^{2}} 
     \left ( \frac{1}{h \sqrt{1+h^{'2}}}
     \right )^{'} \\
    & = \frac{h^{'}}{h^{3}}+ 
      \frac{1}{2} \frac{g}{c_{1}^{2}} h^{'}  +
       \frac{1}{6} 
       \left ( \left (
          \frac{h^{'}}{h} \right )^{2}
          \right )^{'} + \frac{\sigma}{\rho}
    \frac{1}{c_{1}^{2}} 
     \left ( \frac{1}{h \sqrt{1+h^{'2}}}
     \right )^{'} \\  
 \end{aligned}
\]
Integrating once again, we obtain a first-order ODE for $h$,
\begin{align}
  \frac{\tilde{c_{2}}}{c_{1}^{2}}\frac{1}{h} 
  -\frac{1}{2h^{2}}+ 
    \frac{1}{2} \frac{g}{c_{1}^{2}} h  +
      \frac{1}{6 h^{2}} 
          h^{'2} +
    \frac{\sigma}{\rho} \frac{1}{c_{1}^{2}} 
      \frac{1}{h \sqrt{1+h^{'2}}}
       = c_{3},
    \quad c_{3} = \text{const.}
  \label{eq:gsgn-per-wave}
\end{align}
\end{subequations}

If we assume the slope is small, \ie,   $|h^{'}| \ll 1$,
it is reasonable to use the first-order approximation
\[
     \frac{1}{\sqrt{1+h^{'2}}} \approx 1 - \frac{1}{2} h^{'2},
\] 
and~\eqref{eq:gsgn-per-wave} becomes         
\begin{subequations}
\begin{align}
 \label{eq:gsgn-per-wave-mild-0}
  \frac{c_{4}}{c_{1}^{2}} \frac{1}{h} 
  -\frac{1}{2h^{2}}+ 
    \frac{1}{2} \frac{g}{c_{1}^{2}} h  +
      \frac{1}{6 h^{2}} \left ( \frac{c_{1}^{2}- 
      3 \sigma h/\rho}{c_{1}^{2}}
             \right ) h^{'2} 
       = c_{3}, 
\end{align}
where $c_{4} = \tilde{c_{2}}+\sigma/\rho$ is a constant.
Assume that $c_{1}^{2} - 3 \sigma h/ \rho \ne 0$,
after performing a simple algebraic manipulation,
we have
 \begin{align}
 \label{eq:gsgn-per-wave-mild}
  \left ( h^{'} \right )^{2} = 
    \frac{3g}{c_{1}^{2}-3 \sigma h/\rho}
     \left ( \frac{c_{1}^{2}}{g} - \frac{2 c_{4}}{g} h +
    \frac{2 c_{1}^{2} c_{3}}{g} h^{2}-
      h^{3}
    \right ) =  \frac{3g}{c_{1}^{2}-3 \sigma h/\rho}
            \mathrm{P}(h).
\end{align}
Here $\mathrm{P}(h)$
is a cubic polynomial.  Supposing that its roots are real and ordering them as $h_1<h_2<h_3$, we get $P(h)=(h-h_1)(h-h_2)(h_3-h)$.
In terms of the roots of $\mathrm{P}(h)$,
the integration constants $c_{1}$, $c_{3}$, and $c_{4}$
satisfy the relations
\begin{align}
 \label{eq:gsgn-per-wavei-mild-cs}
  c_{1}^{2} = g h_{1} h_{2} h_{3}, \quad
  c_{3} = \frac{h_{1} + h_{2} + h_{3}}{2 h_{1} h_{2} h_{3}}, \quad
  c_{4} = \frac{g}{2} \left ( h_{1} h_{2} + h_{1} h_{3} +
            h_{2} h_{3} \right ). 
\end{align}

\end{subequations}
 
Let $\overline{h}$ be the background flow depth, 
and let $\mathrm{B}$ 
be the Bond number defined by
$\mathrm{B} = \sigma/g \rho \overline{h}^{2}$
(reciprocal of the classical Bond number).
Replacing the parameter $\sigma/\rho$ by the Bond number 
$\mathrm{B}$ and the coefficient $c_{1}^{2}$ 
by~\eqref{eq:gsgn-per-wavei-mild-cs},
the ODE for the depth under the small slope
approximation~\eqref{eq:gsgn-per-wave-mild} becomes
\begin{equation}
 \label{eq:gsgn-pw-ode}
  \left ( h^{'} \right )^{2} = 
     \frac{3}{h_{1} h_{2} h_{3}- 3 \mathrm{B} \overline{h}^{2} h}
           \mathrm{P}(h), \quad
    h_{1} h_{2} h_{3}- 3 \mathrm{B} \overline{h}^{2} h \ne 0.
\end{equation}
For a nonzero Bond number ($\mathrm{B} \ne 0$), 
the ODE~\eqref{eq:gsgn-pw-ode} can not
be integrated analytically; we need to employ a numerical ODE
solver for the solution; recall that for the capillarity-free
$\mathrm{B} = 0$ case,~\eqref{eq:gsgn-pw-ode} admits an analytical 
solution (cf.~\cite{gnst:sgn2020,tgs:sgn_mod_ww2020}). 
It follows from~\eqref{eq:gsgn-pw-1} that
the velocity can be determined:
\begin{equation}
 \label{eq:gsgn-solitary-u}
   \overline{v} = D - \sigma \frac{\sqrt{g h_{1} h_{2} h_{3}}}{h},
    \quad \sigma = \pm 1,
\end{equation}
where $\sigma = + 1$ for the right-going wave ($D > 0$)
and $\sigma = -1$ for the left-going wave ($D < 0$).

\begin{figure}[t]
\begin{center}
\begin{tabular}{cc}
\begin{minipage}{3.0in} 
\hskip -0.3in
 \includegraphics[width=2.6in]
   {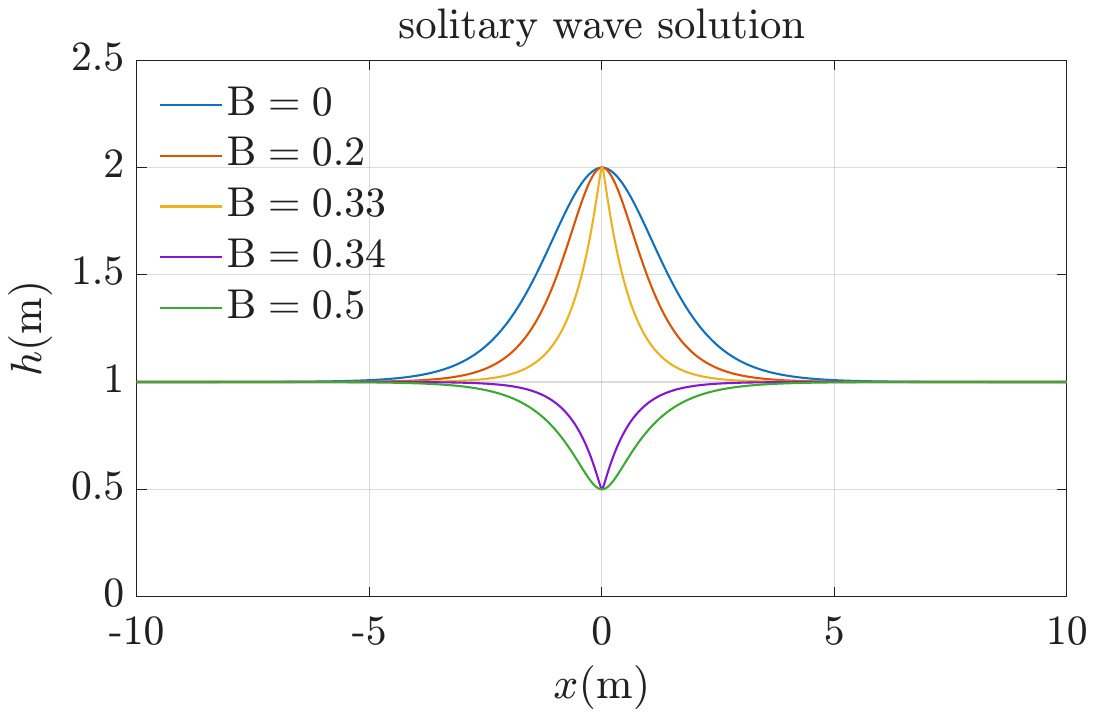}
\end{minipage} 
&       
\begin{minipage}{3.0in}
 \hskip -1.0in
 \includegraphics[width=2.6in]
   {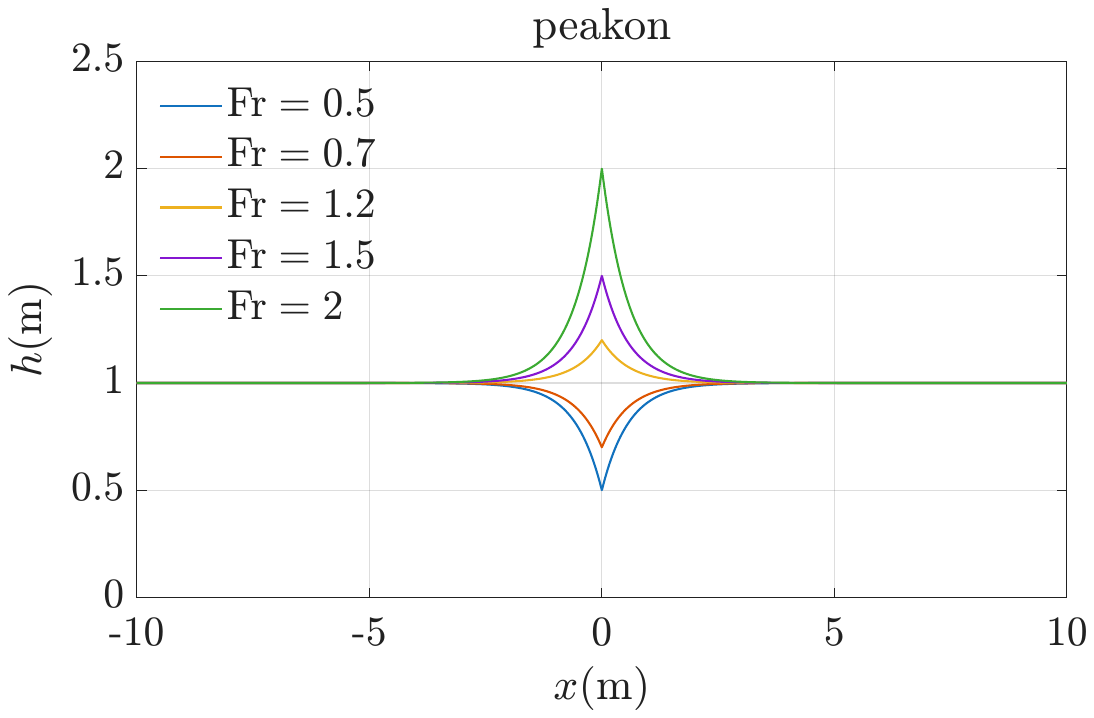}
\end{minipage}
\end{tabular}  
\end{center}
\vskip -1.2in
\caption{An illustration of the SGN travelling wave solutions
 for the depth.
 The solitary wave solutions are shown
 on the left with various Bond numbers $\mathrm{B} \ne 1/3$.
 The peakon solutions ($\mathrm{B} = 1/3$) are shown on 
 the right with various Froude numbers.
  \label{fig:sgn-demo-travelling-waves}
        }
\end{figure}

Note that, in the solitary limit, 
where $h_{1} \rightarrow h_{2} = \overline{h}$,
 $\overline{h} > 0$,~\eqref{eq:gsgn-pw-ode} becomes
\begin{equation}
 \label{eq:gsgn-solitary-ode}
  \left ( h^{'} \right )^{2} =
    3  \frac{\left (h- \overline{h} \right )^{2} 
            \left ( h_{3} - h \right )}
     {\overline{h}^{2} \left (h_{3}-3 \mathrm{B} h \right )},
      \quad
         h_{3} - 3 \mathrm{B} h \ne 0.
\end{equation}
It is known that the solution of~\eqref{eq:gsgn-solitary-ode}
admits the solitary wave
of elevation if $\mathrm{B} < 1/3$, and the solitary wave of
depression if $\mathrm{B} > 1/3$ (cf.~\cite{dhm:gsgn-solitary-mean}). 
In addition, if $\mathrm{B} = 1/3$ 
(the critical Bond number),
we arrived at a reduced equation
\[
  h^{'} =
    \pm \frac{\sqrt{3}}{\overline{h}} 
    \left ( h- \overline{h} \right ), 
\]
and one can find the analytical (peakon) solution:
\begin{equation}
 \label{eq:gsgn-peakon}
   h = \overline{h} + A \exp\left (-
           \frac{\sqrt{3}}{ \overline{h}} |\xi|
           \right ), 
\end{equation}
where $A$ is a 
constant that is related to the
amplitude-velocity relation 
$D = \sqrt{g(\overline{h}+A)}$~\cite{camassa-holm:peakon,mdaz:gsgn-phy-letter-2017}. 
Figure~\ref{fig:sgn-demo-travelling-waves} gives a numerical 
illustration
of the solitary wave solutions (on the left) 
with various Bond numbers
$\mathrm{B} \ne 1/3$, and the peakon solutions 
(on the right) with various
Froude numbers $\mathrm{Fr} = c^{2}/g \overline{h}$;
$c$ is the reference velocity.

\begin{figure}
\begin{center}
  \includegraphics[width=0.7\linewidth]{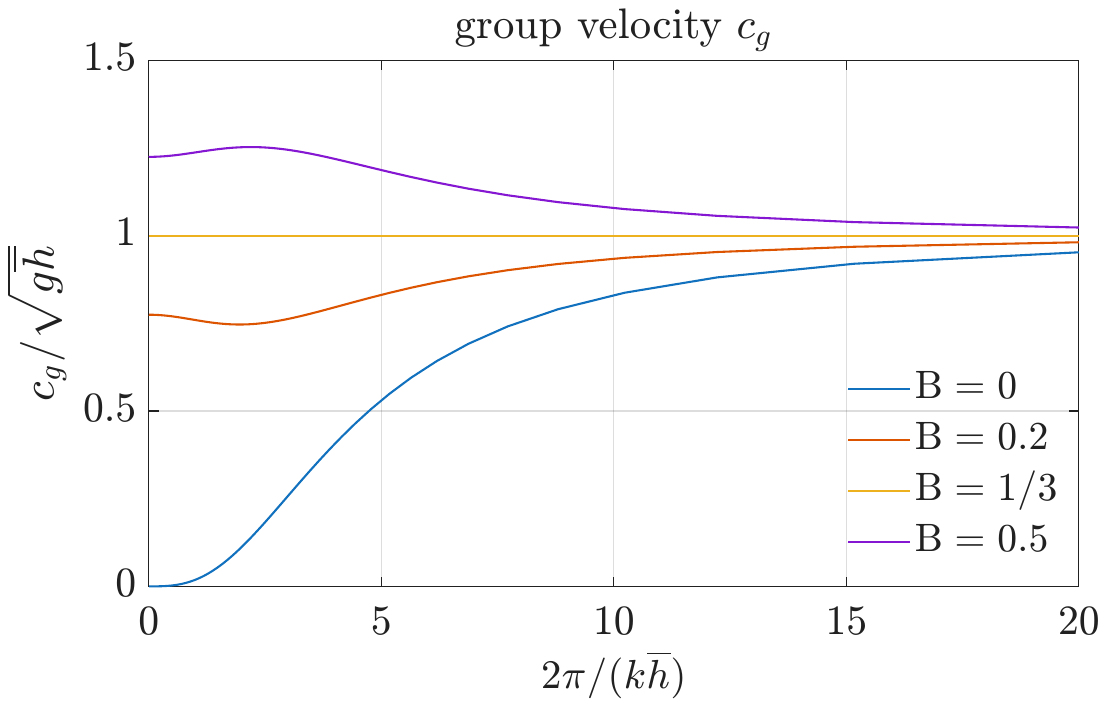}
 \vskip -1.3in
  \caption{An illustration of the group velocity $c_g=\displaystyle\frac{d\omega}{dk}$
   (scaled by $\sqrt{g \overline{h}}$) for the
   SGN equations with the Bond numbers
$\mathrm{B} = 0$, $0.2$, $1/3$, and $0.5$.
  \label{fig:sgn-group}
          }
\end{center}
\end{figure}

It should be mentioned that, 
linearizing the SGN equations~\eqref{eq:sgn-capi-1d} about  
the background state $(h, \overline{v}) = (\overline{h}, 0)$, 
one can obtain the dispersion relation written in terms of
the Bond number $\mathrm{B}$: 
\begin{equation} 
 \label{eq:gsgn-dispersion-Bo}
  c^{2}_{p} = \left ( \frac{\omega}{k} \right )^{2}
     = g\overline{h}   
       \left (
       \frac{1 + \overline{h}^{2} k^{2} \mathrm{B}}
       {1+ \overline{h}^{2} k^{2}/3} 
       \right ).
\end{equation}
Here $c_{p}$ is the phase velocity, and
$\omega$ and $k$ denote the frequency and the wave number,
respectively~\cite{dm:phy-letter2010}. 
Then, in this case, it is clear that
the SGN equations~\eqref{eq:sgn-capi-1d} are linearly 
dispersive if and only if $\mathrm{B} \ne 1/3$, and
are dispersionless if $\mathrm{B}=1/3$,
see Fig.~\ref{fig:sgn-group} for an illustration of
the group velocity  $c_g=\displaystyle\frac{d\omega}{dk}$
(scaled by $\sqrt{g \overline{h}}$) with the Bond numbers
$\mathrm{B} = 0$, $0.2$, $1/3$, and $0.5$.

\section{Numerical methods for the
        SGN equations with capillarity over topography
         \label{sec:sgn-capi-topo}}

To find approximate solutions to
the SGN equations with
capillarity over topography, 
we use a variant of the hyperbolic-elliptic splitting
approach developed previously
in~\cite{Metayer2010,gnst:sgn2020,Gavrilyuk_Shyue_2022,sg-kms:sgn2d-jhe}.
For the governing equations, in one dimension, we begin with
the mass and momentum equations in the form
\begin{subequations}
 \label{eq:sgn-capi-topo-1d}
  \begin{align}
  & h_{t}+ \left (h \overline{v} \right)_{x} = 0,   
    \label{eq:sgn-capi-topo-1d-mass} \\
  & \left (h \overline{v} \right )_t + 
    \left( h \overline{v}^2 + \frac{1}{2} gh^2
    +\frac{1}{3}h^{2}\ddot{h} +
      \frac{1}{2} h^{2} \ddot{b} 
    \right )_{x} = \nonumber \\ 
   & \hskip 0.6in
   -\left ( gh + h \ddot{b}+ 
   \frac{1}{2}h \ddot{h} \right )  b_{x} +
    \frac{\sigma}{\rho} h \left ( \frac{ z_{xx}}{
             \left ( 1 + z_{x}^{2} \right )^{3/2}}
          \right )_{x}, 
    \label{eq:sgn-capi-topo-1d-mom} 
 \end{align}
\end{subequations}
respectively. Recall that $z = h + b$ denotes the free surface.
We then take an approach by splitting the capillarity term 
into a conservative part
and a remaining part, 
\[
    h \left ( \frac{ z_{xx}}{
             \left ( 1 + z_{x}^{2} \right )^{3/2}} 
      \right ) =
       \left (
          \frac{ h z_{xx}}{
             \left ( 1 + z_{x}^{2} \right )^{3/2}} +
         \frac{1}{\left ( 1 + z_{x}^{2} \right )^{1/2}} 
        \right )_{x}+
   \frac{b_{x} z_{xx}}
      {\left ( 1 + z_{x}^{2} \right )^{3/2}},
\]
and rewrite the momentum 
equation~\eqref{eq:sgn-capi-topo-1d-mom} as
\[
 \begin{aligned}
 & \left (h \overline{v} \right )_t + 
    \left( h \overline{v}^2 + \frac{1}{2} gh^2
    +\frac{1}{3}h^{2}\ddot{h} +
      \frac{1}{2} h^{2} \ddot{b}-
            \frac{\sigma}{\rho} \left (
          \frac{ h z_{xx}}{
             \left ( 1 + z_{x}^{2} \right )^{3/2}} +
         \frac{1}{\left ( 1 + z_{x}^{2} \right )^{1/2}} 
        \right )
    \right )_{x} = \nonumber  \\ 
   & \hskip 0.6in
   -\left ( gh + h \ddot{b}+ 
   \frac{1}{2}h \ddot{h} \right )  b_{x} +
  \frac{\sigma}{\rho} \frac{b_{x} z_{xx}}
      {\left ( 1 + z_{x}^{2} \right )^{3/2}}, 
    \label{eq:sgn-capi-topo-1d-mom-ver2} 
 \end{aligned}
\]
which reduces directly to~\eqref{eq:sgn-capi-1d-mom} when
the bottom is flat $b=0$.

As in~\cite{sg-kms:sgn2d-jhe}, we continue by
introducing a new variable
$\varpi$ (the auxiliary pressure) by
\begin{equation}
 \label{eq:sgn-varpi}
 \varpi = \frac{1}{3} h^{2} \ddot{h} +
         \frac{1}{2} h^{2} \ddot{b}- \frac{\sigma}{\rho} 
           \mathrm{R}_{1},
\end{equation}
and have the momentun 
equation written 
into the form
\begin{equation}
 \begin{aligned}
 & \left (h \overline{v} \right )_t + 
    \left( h \overline{v}^2 + \frac{1}{2} gh^2
    +\varpi
    \right )_{x} =  
         \\ 
   & \hskip 0.6in
   -\left [ gh + \frac{h}{4} \ddot{b}+ 
   \frac{3}{2h} \varpi+
         \frac{\sigma}{\rho}
          \left ( \frac{3}{2h} R_{1}-\mathrm{R}_{2}
          \right )
      \right ] b_{x}.
 \end{aligned}
 \label{eq:sgn-capi-topo-1d-mom-ver3}
\end{equation}
Here, to simplify the expression in the descriptions,
we have used the notations $\mathrm{R}_{1}$
and $\mathrm{R}_{2}$ defined by
\[
 \mathrm{R}_{1} = \frac{h z_{xx}}{
             \left ( 1 + z_{x}^{2} \right )^{3/2}} +
         \frac{1}{\left ( 1 + z_{x}^{2} \right )^{1/2}}, \quad
\mathrm{R}_{2}  = \frac{z_{xx}}
      {\left ( 1 + z_{x}^{2} \right )^{3/2}}.
\]
To find the equation for $\varpi$,
we follow the procedures described in~\cite{sg-kms:sgn2d-jhe},
and obtain the elliptic operator:
\[
 \begin{aligned}
  & - \frac{h^{3}}{3}
    \left ( \frac{\varpi_{x}}{h} \right)_{x}
    - \frac{h^{3}}{2}
    \left ( \frac{b_{x}}{h^{2}} \varpi \right )_{x}+
       \varpi = \frac{2h^{3}}{3} (\overline{v}_{x})^{2}+ 
           \frac{h^{2}}{2} \ddot{b} + \\
  & \hskip 0.6in
   \frac{h^{3}}{3}
  \left [ \left ( g z_{x}+ \frac{1}{4} \ddot{b} b_{x}
          \right )_{x} \right ] - 
   \frac{\sigma}{\rho}
   \left [  \mathrm{R}_{1} -
            \frac{h^{3}}{3}
     \left ( \frac{3 b_{x}}{2h^{2}} \mathrm{R}_{1}-
                \frac{b_{x}}{h} \mathrm{R}_{2}
                     \right )_{x}
   \right ],  
 \end{aligned}
\]
see~\cite{sg-kms:sgn2d-jhe} for the details.

Since for stationary bottom $b(x)$ one has  
$\dot{b} = \overline{v} b_{x}$, and $\ddot{b} =b_x\overline{v}_t+ \overline{v} (\overline{v} b_{x})_{x}$, 
we approximate $\ddot b$ as $\ddot b\approx \overline{v} (\overline{v} b_{x})_{x}$.
This approximation allows us to compute the velocity $\overline{v}$ explicitly from \eqref{eq:sgn-capi-topo-1d-mom-ver3}. Such an approximation can be considered a mild-bottom approximation.
Thus, in terms of $\varpi$, the equations 
we solved in our hyperbolic-elliptic splitting
method are
\begin{subequations}
 \label{eq:sgn-capi-topo-1d-numerics}
  \begin{align}
  & h_{t}+ \left (h \overline{v} \right)_{x} = 0,   
    \label{eq:sgn-capi-topo-1d-mass-numerics} \\
  & \left (h \overline{v} \right )_t + 
    \left( h \overline{v}^2 + \frac{1}{2} gh^2
    +\varpi
    \right )_{x} = \nonumber  \\ 
   & \hskip 0.6in
   -\left [ gh + 
    \frac{h}{4} \overline{v} \left (\overline{v} b_{x} \right )_{x}+
   \frac{3}{2h} \varpi +
         \frac{\sigma}{\rho}
          \left ( \frac{3}{2h} R_{1}-\mathrm{R}_{2}
          \right )
      \right ] b_{x},
    \label{eq:sgn-capi-topo-1d-mom-numerics} \\ 
 & - \frac{h^{3}}{3}
    \left ( \frac{\varpi_{x}}{h} \right)_{x}
    - \frac{h^{3}}{2}
    \left ( \frac{b_{x}}{h^{2}} \varpi \right )_{x}+
       \varpi = \frac{2h^{3}}{3} (\overline{v}_{x})^{2}+ 
\frac{h^{2}}{2} \overline{v} \left ( \overline{v} b_{x} \right)_{x}+
    \nonumber \\
  & \hskip 0.1in
   \frac{h^{3}}{3}
  \left [ \left ( g z_{x}+ 
   \frac{1}{8} 
   \left ( \left (\overline{v} b_{x} \right )^{2}\right)_{x}
          \right )_{x} \right ] - 
   \frac{\sigma}{\rho}
   \left [  \mathrm{R}_{1} -
            \frac{h^{3}}{3}
     \left ( \frac{3b_{x}}{2h^{2}} \mathrm{R}_{1}-
             \frac{b_{x}}{h} \mathrm{R}_{2}
                     \right )_{x}
   \right ].  
    \label{eq:sgn-capi-topo-1d-varpi}  
 \end{align}
\end{subequations}

In each time step, the method consists of two steps.
In the first step,
the hyperbolic step,
we employ the state-of-the-art method for hyperbolic
conservation laws for the numerical resolution of
the equation
\begin{subequations}
\begin{align}
  \pmb{q}_{t} + \pmb{f}(\pmb{q})_{x} + 
    \pmb{\Sigma}(\pmb{q}) = 
    \pmb{\psi}\left (\pmb{q}, \varpi \right )
\end{align}
with
\begin{align}
\displaystyle{
  \pmb{q} = \begin{bmatrix}
    h \\
    h \overline{v} \\
    b 
  \end{bmatrix}, \quad
  \pmb{f} = \begin{bmatrix}
    h \overline{v} \\
    h \overline{v}^{2} + \frac{1}{2} gh^{2} \\
    0 
  \end{bmatrix}, \quad
  \pmb{\Sigma} = \begin{bmatrix}
    0 \\
    gh b_{x} \\
    0 
  \end{bmatrix},
}
\end{align}
and
\begin{align}
\displaystyle{
  \pmb{\psi} = \begin{bmatrix}
          0 \\
         -\varpi_{x} -  
    \frac{h}{8} 
    \left ( \left (\overline{v} b_{x} \right )^{2} \right )_{x}-
   \frac{3}{2h} \varpi b_{x} -
         \frac{\sigma}{\rho}
          \left ( \frac{3}{2h} R_{1}-\mathrm{R}_{2}
          \right ) b_{x} \\
         0
         \end{bmatrix}.
}
\end{align}
\end{subequations}

In the second step, the elliptic step,
using the approximate solution 
$\pmb{q}$ computed during the hyperbolic step,
we invert the elliptic operator~\eqref{eq:sgn-capi-topo-1d-varpi}
for $\varpi$ numerically with the prescribed boundary conditions.
Since the basic idea of the method has been described before,
we refer to~\cite{sg-kms:sgn2d-jhe} for the details.
Numerical results presented in Section~\ref{sec:results} give 
validation of the method for a class of sample problems.

\subsection{The lake-at-rest conditions}

Assume that the lake is at rest, where $\overline{v}=0$ at all times.
From~\eqref{eq:sgn-capi-topo-1d-numerics}, 
we find a simplified steady-state system:

\begin{subequations}
  \begin{align}
   \label{eq:gsgn-lake-1}
  &  \left( \frac{1}{2} gh^2
    +\varpi
    \right )_{x} = 
   -\left [ gh + 
   \frac{3}{2h} \varpi +
         \frac{\sigma}{\rho}
          \left ( \frac{3}{2h} R_{1}-\mathrm{R}_{2}
          \right )
      \right ] b_{x}, \\
 & - \frac{h^{3}}{3}
    \left ( \frac{\varpi_{x}}{h} \right)_{x}
    - \frac{h^{3}}{2}
    \left ( \frac{b_{x}}{h^{2}} \varpi \right )_{x}+
       \varpi = 
   \frac{h^{3}}{3} gz_{xx}- \nonumber \\
  & \hskip 1.2in
   \frac{\sigma}{\rho}
   \left [  \mathrm{R}_{1} -
            \frac{h^{3}}{3}
     \left ( \frac{3b_{x}}{2h^{2}} \mathrm{R}_{1}-
             \frac{b_{x}}{h} \mathrm{R}_{2}
                     \right )_{x}
   \right ].  
   \label{eq:gsgn-lake-2}
 \end{align}
Now we write the equation~\eqref{eq:gsgn-lake-1} in the form:
\begin{align}
 \label{eq:gsgn-lake3}
    gh z_{x} =
    -\left [
   \frac{3}{2h} \varpi +
         \frac{\sigma}{\rho}
          \left ( \frac{3}{2h} R_{1}-\mathrm{R}_{2}
          \right )
      \right ] b_{x}-\varpi_{x}.
\end{align}
It follows from~\eqref{eq:gsgn-lake3} that, 
to maintain the equilibrium flat free surface 
$z = z_{0} = \text{constant}$ at all times, 
one needs to have 
\[
 -\left [
   \frac{3}{2h} \varpi +
         \frac{\sigma}{\rho}
          \left ( \frac{3}{2h} R_{1}-\mathrm{R}_{2}
          \right )
      \right ] b_{x}-\varpi_{x}.
\]
Since $\mathrm{R}_{1} = 1$ and         
$\mathrm{R}_{2} = 0$ as $z=z_{0}$, we obtain
the relation
 \begin{align}
    \label{eq:gsgn-lake4}
   - \frac{3}{2h} \left (
          \varpi +
         \frac{\sigma}{\rho}
      \right ) b_{x} - \varpi_{x} = 0.
\end{align}
In addition, from~\eqref{eq:gsgn-lake-2}, we also need to have
\[
 - \frac{h^{3}}{3}
    \left ( \frac{\varpi_{x}}{h} \right)_{x}
    - \frac{h^{3}}{2}
    \left ( \frac{b_{x}}{h^{2}} \varpi \right )_{x}+
       \varpi = 
   -\frac{\sigma}{\rho}
   \left [  1 -
            \frac{h^{3}}{2}
     \left ( \frac{b_{x}}{h^{2}} 
                     \right )_{x}.
   \right ]  
\]
Substituting~\eqref{eq:gsgn-lake3} into the above, after
some simple algebraic manipulations, we get    
\begin{align}
 \label{eq:gsgn-lake5}
       \varpi + \frac{\sigma}{\rho} = 0. 
\end{align}
Combining~\eqref{eq:gsgn-lake4} and~\eqref{eq:gsgn-lake5}, 
we conclude
\begin{align}
  \label{sgn-lake6}
  \varpi = - \frac{\sigma}{\rho}
\end{align}
\end{subequations}
is the equilibrium auxiliary pressure
of the lake at rest. Note that,
in the capillarity-free limit, where 
$\sigma \rightarrow 0$, we have $\varpi \rightarrow 0$,   
and so the SGN model reduces
to the Saint-Venant 
equations~\cite{sg-kms:sgn2d-jhe,mbcf:sv-well-balanced}.

\begin{figure}[t]
\begin{center}
\begin{tabular}{cc}
\begin{minipage}{3.0in}
\hskip -0.3in
 \includegraphics[width=2.8in]
   {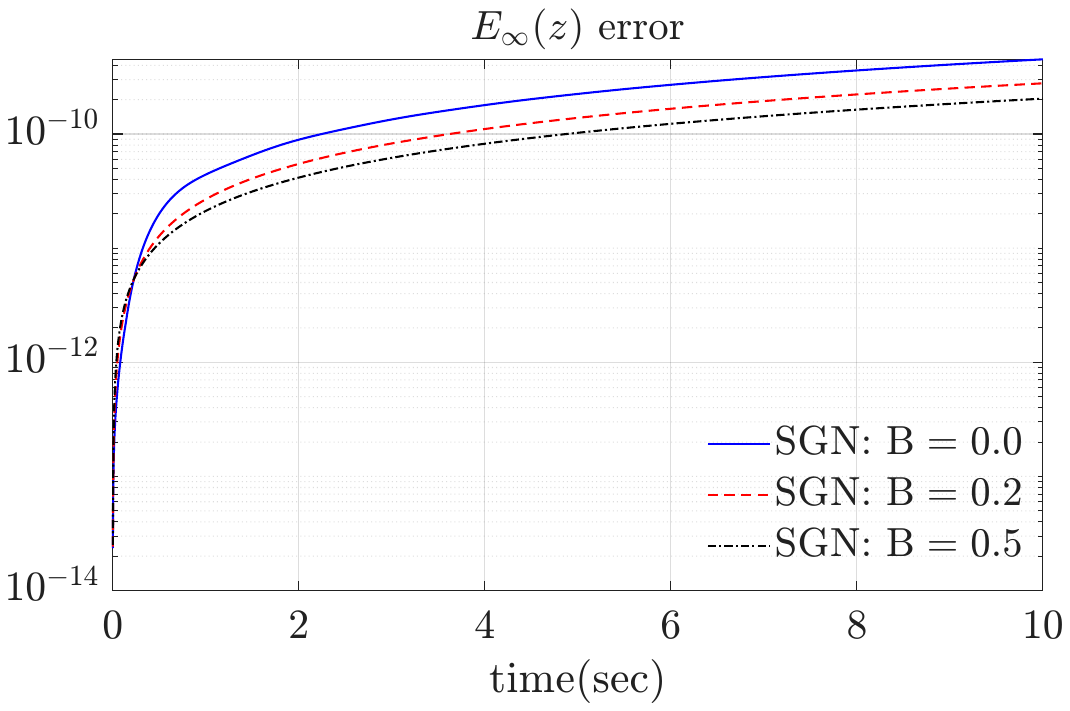}
\end{minipage}
&
\begin{minipage}{3.0in}
 \hskip -1.0in
 \includegraphics[width=2.8in]
   {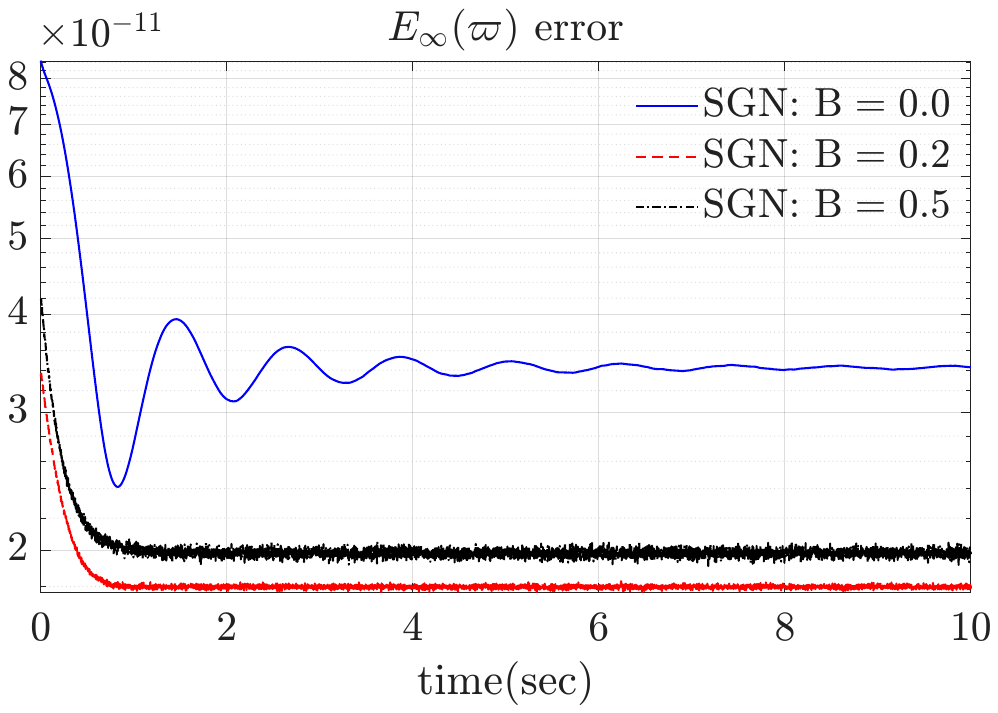}
\end{minipage}
\end{tabular}
\end{center}
\vskip -1.2in
\caption{Numerical results for the lake-at-rest test of
   the SGN equations
   with the Bond numbers $\mathrm{B}=0$, $0.2$, and $0.5$.
   The sup-norm errors for the free surface 
   $E_{\infty}(z)$ (on the left) and the auxiliary pressure
   $E_{\infty}(\varpi)$ (on the right) are shown at time
   $t=10$s.
  \label{fig:sgn-well-balanced}
         }
\end{figure}

\begin{figure}[t]
\begin{center}
\begin{tabular}{cc}
\begin{minipage}{3.0in}
\hskip -0.3in
 \includegraphics[width=2.8in]
   {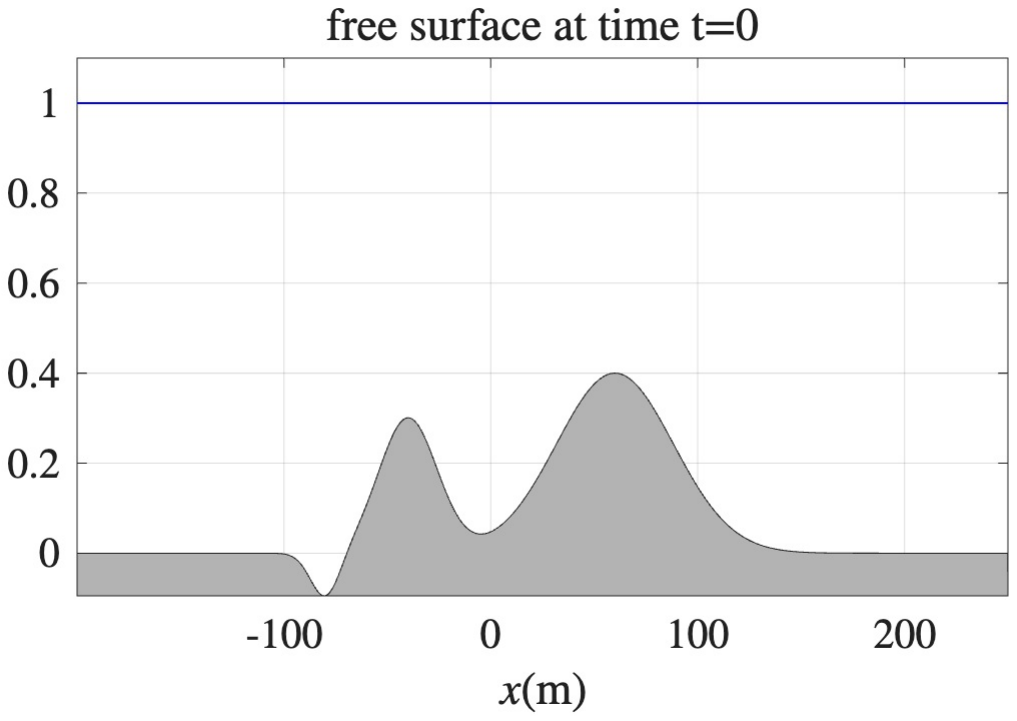}
\end{minipage}
&
\begin{minipage}{3.0in}
 \hskip -1.0in
 \includegraphics[width=2.8in]
   {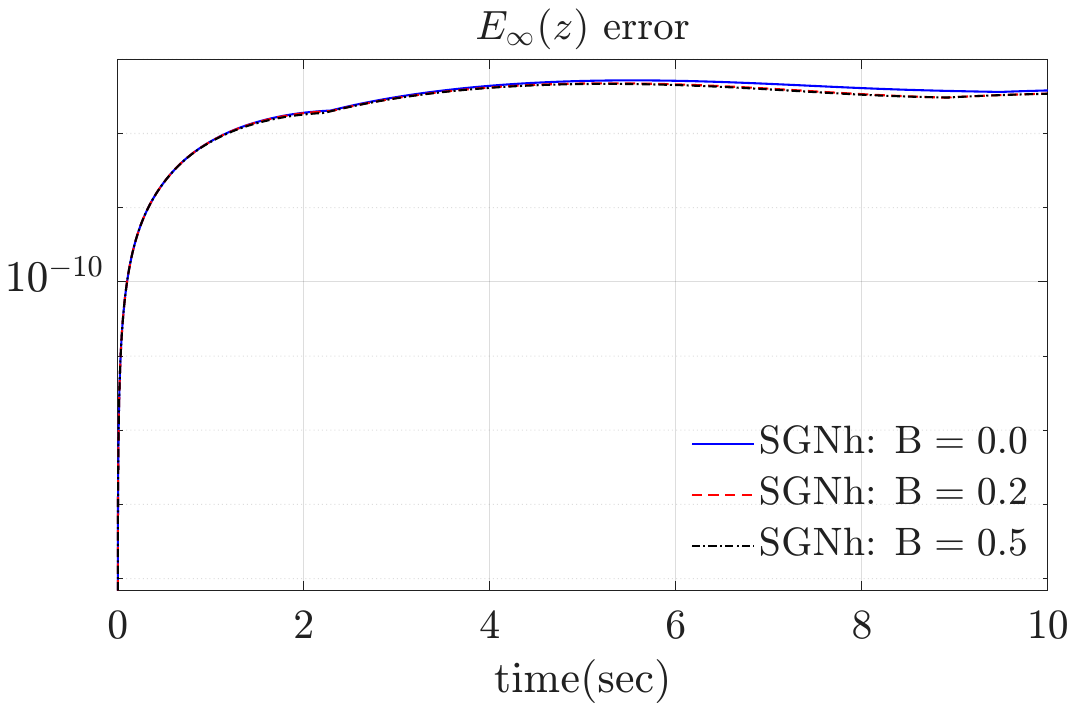}
\end{minipage}
\end{tabular}
\end{center}
\vskip -1.2in
\caption{Numerical results for the lake-at-rest test of
   the hyperbolic SGN equations. 
   The initial condition for the free surface is
   shown on the left. 
   The sup-norm errors for the free surface
   $E_{\infty}(z)$ are shown on the right 
   with the Bond numbers $\mathrm{B}=0$, $0.2$, and $0.5$.
   at time $t=10$s.
  \label{fig:sgnh-well-balanced}
         }
\end{figure}

To see how our method works for the lake-at-rest problem,
we consider a test by taking~\eqref{eq:hump-exp} as for
the bottom topography, and 
$z = 1$m and $\overline{v} = 0$ as for the initial condition;
the computational domain is $x \in [-200, 250]$m,
see Fig.~\ref{fig:sgnh-well-balanced} for an illustration. 
Figure~\ref{fig:sgn-well-balanced} shows the numerical solutions
with three different Bond numbers $\mathrm{B}=0$,
$0.2$, and $0.5$ at time $t=10$s,
where errors for the
free surface $E_{\infty}(z)$ (on the left) 
and the auxiliary pressure
$E_{\infty}(\varpi)$ (on the right) are present,
observing good well-balanced property of the method.
Here $E_{\infty}(z) = 
    \max \left |z - z_{0} \right |$ and
   $E_{\infty}(\varpi) = 
    \max \left |\varpi - \varpi_{0} \right |$
denote the sup-norm error of $z$ and $\varpi$, 
respectively, where $z_{0}$ and $\varpi_{0}$ are the
values at the lake-at-rest states.

To end this section, we remark the lake-at-rest conditions
for the hyperbolic SGN equations. Here assume that 
$\overline{v}=0$, $\eta = h$, $w = 0$,
$\zeta = b$, and $\xi= 0$. 
Then, from~\eqref{eq:sgnh-topo-1d-mom}
one obtains
\[
     gh z_{x} = -\left (
   \frac{\sigma}{\rho} \frac{r}{\sqrt{1+r^{2}}} 
           \right )_{x}.  
\]
Now with
$z = z_{0}$ and $r = z_{x}=0$, we have   
\[
   \frac{\sigma}{\rho} \frac{r}{\sqrt{1+r^{2}}} 
           = 0,
\]
which holds independently to the quantity $\sigma/\rho$,
see Fig.~\ref{fig:sgnh-well-balanced} for an numerical
illustration of the well-balanced property of the 
SGNh numerical method.

\bibliographystyle{plain}
\bibliography{surface_references}

@article{Antuono_2009,
  title={Dispersive Nonlinear Shallow-Water Equations},
  author={Antuono, M and Liapidevskii, V and Brocchini, M},
  journal={Studies in Applied Mathematics},
  volume={122},
  number={1},
  pages={1--28},
  year={2009},
  publisher={Wiley Online Library}
}

@article{Biswas2025,
  author  = {Biswas, A and Busaleh, L and Ketcheson, D and Mu{\~n}oz-Moncayo, Cand Rajvanshi, M},
  title   = {A Hyperbolic Approximation of the Nonlinear {S}chr{\"o}dinger Equation},
  journal = {Studies in Applied Mathematics},
  volume  = {155},
  number  = {4},
  pages   = {e70129},
  year    = {2025},
  doi     = {10.1111/sapm.70129},
  eprint  = {2505.21424},
  archivePrefix = {arXiv},
  url     = {https://doi.org/10.1111/sapm.70129}
}

@article{Chesnokov_2019,
  title={Hyperbolic model for free surface shallow water flows with effects of dispersion, vorticity and topography},
  author={Chesnokov, A and Nguyen, T H},
  journal={Computers \& Fluids},
  volume={189},
  pages={13--23},
  year={2019},
  publisher={Elsevier}
}

@article{Gavrilyuk_2025,
  title={A geometrical {Green--Naghdi}-type system for dispersive-like waves in prismatic channels},
  author={Gavrilyuk, S and Ricchiuto, M},
  journal={Journal of Fluid Mechanics},
  volume={1014},
  pages={A5},
  year={2025},
  publisher={Cambridge University Press}
}

@article{Dhaouadi_2025,
  title={A first-order hyperbolic reformulation of the {Cahn--Hilliard} equation},
  author={Dhaouadi, F and Dumbser, M and Gavrilyuk, S},
  journal={Proceedings of the Royal Society A: Mathematical, Physical and Engineering Sciences},
  volume={481},
  number={2310},
  pages={20240606},
  year={2025},
  publisher={The Royal Society},
  doi={10.1098/rspa.2024.0606}
}

@article{El_Hoefer_2016,
  author  = {El, G  A and Hoefer, M  A},
  title   = {Dispersive Shock Waves and Modulation Theory},
  journal = {Physica D: Nonlinear Phenomena},
  volume  = {333},
  pages   = {11--65},
  year    = {2016},
  month   = oct,
  doi     = {10.1016/j.physd.2016.04.006},
  url     = {https://doi.org/10.1016/j.physd.2016.04.006}
}

@article{Zakharov_Kuznetsov_1997,
  author  = {Zakharov, V  E and Kuznetsov, E  A},
  title   = {Hamiltonian formalism for nonlinear waves},
  journal = {Physics-Uspekhi},
  year    = {1997},
  volume  = {40},
  number  = {11},
  pages   = {1087--1116},
  doi     = {10.1070/PU1997v040n11ABEH000304},
  url     = {https://doi.org/10.1070/PU1997v040n11ABEH000304}
}

@misc{Guines_2026,
  title={An asymptotic- and curl-preserving finite volume scheme for a novel hyperbolic barotropic {Navier--Stokes} model},
  author={Guines, A and Boscheri, W and Gavrilyuk, S and Re, B},
  year={2026},
  eprinttype={hal},
  eprint={hal-05745343},
  url={https://hal.science/hal-05745343/},
  note={Preprint}
}

@article{Giesselmann_2026,
  title   = {Convergence of hyperbolic approximations to higher-order PDEs for smooth solutions},
  author  = {Giesselmann, J and Ranocha, H},
  journal = {The SMAI Journal of Computational Mathematics},
  volume  = {12},
  pages   = {75--102},
  year    = {2026},
  doi     = {10.5802/jcm.144},
  eprint  = {2508.04112},
  archivePrefix = {arXiv},
  primaryClass  = {math.NA}
}

@article{Besse_2022,
  author  = {Besse, C and Gavrilyuk, S and Kazakova, M and Noble, P},
  title   = {Perfectly Matched Layers Methods for Mixed Hyperbolic--Dispersive Equations},
  journal = {Water Waves},
  volume  = {4},
  number  = {3},
  pages   = {313--343},
  year    = {2022},
  doi     = {10.1007/s42286-022-00069-1},
  url     = {https://doi.org/10.1007/s42286-022-00069-1}
}

@misc{Nishikawa_2022,
  title={On Dissipation Terms of Upwind Fluxes for Hyperbolic {Navier--Stokes} Systems: {HNS17} and {HNS17G}},
  author={Nishikawa, H},
  year={2022},
  note={Preprint available on ResearchGate, doi:10.13140/RG.2.2.30185.16480}
}

@article{Barros_2007,
  title={Dispersive nonlinear waves in two-layer flows with free surface. {I}. {M}odel derivation and general properties},
  author={Barros, R and Gavrilyuk, S L and Teshukov, VM},
  journal={Studies in Applied Mathematics},
  volume={119},
  number={3},
  pages={191--211},
  year={2007},
  publisher={Wiley Online Library}
}

@incollection{Berdichevsky_2009,
author="Berdichevsky, {V } {L}",
title="Variational Principles",
bookTitle="Variational Principles of Continuum Mechanics: I. Fundamentals",
year="2009",
publisher="Springer Berlin Heidelberg",
address="Berlin, Heidelberg"
}

@article{Busto_2021,
  title={On high order ADER discontinuous Galerkin schemes for first order hyperbolic reformulations of nonlinear dispersive systems},
  author={Busto, S  and Dumbser, M and Escalante, C and Favrie, N and Gavrilyuk, S},
  journal={Journal of Scientific Computing},
  volume={87},
  number={2},
  pages={48},
  year={2021},
  publisher={Springer}
}

@article{Gavrilyuk_Shyue_2022,
  title={Hyperbolic approximation of the {BBM} equation},
  author={Gavrilyuk, S and Shyue, K-M},
  journal={Nonlinearity},
  volume={35},
  number={3},
  pages={1447--1467},
  year={2022},
  publisher={IOP Publishing}
}

@article{Gavrilyuk_Nkonga_Shyue_2024,
  title={The conduit equation: hyperbolic approximation and 
    generalized {R}iemann problem},
  author={Gavrilyuk, S  and Nkonga, B  and Shyue, K-M},
  journal={Journal of Computational Physics},
  volume={514},
  pages={113232},
  year={2024},
  publisher={Elsevier}
}

@article{Lin_1952,
  author = {Lin, C C },
  title = {A new variational principle for isoenergetic flows},
  journal = {Quarterly of Applied Mathematics},
  year = {1952},
  volume = {9},
  pages = {421--423}
}

@article{Dhaouadi_2018,
author = {Dhaouadi, F and Favrie, N  and Gavrilyuk, S },
title = {Extended Lagrangian approach for the defocusing nonlinear Schr{\"{o}}dinger equation},
journal = {Studies in Applied Mathematics},
pages = {1--20},
year = {2018}
}

@Article{Favrie_2017,
author  = {Favrie, N and S. Gavrilyuk, S},
title   = {{A rapid numerical method for solving Serre-Green-Naghdi equations describing long free surface gravity waves.}},
journal = {Nonlinearity}, 
year    = {2017}, 
volume  = {30}, 
pages   = {2718--2736}
}

@Article{Ricchiuto_2014,
  author = {Ricchiuto, M and  Filippini, A G},
  title = {Upwind residual discretization of enhanced Boussinesq equations for wave propagation over complex bathymetries},
  year  = {2014},
  volume = {271},
  pages = {306--341},
  journal = {Journal of Computational Physics}
}

@Article{cattaneo:1958,
author  = {Cattaneo, C},
title   = {{Sur une forme de l'\'equation de la chaleur \'eliminant le paradoxe d'une propagation instantan\'ee.}},
journal = {Comptes Rendues de l'Acad\'emie des Sciences }, 
year    = {1958},
volume  = {247}, 
pages   = {431-433}
}

@Article{GN_1976,
author  = {Green, A E and Naghd, P M},
title   = {{A derivation of equations for wave propagation in water of variable depth.}},
journal = {Journal of Fluid Mechanics}, 
year    = {1976},
volume  = {78}, 
pages   = {237-246}
}

@Article{Serre_1953,
  author  = {Serre, F},
  title   = {Contribution à l'{\'e}tude des écoulements permanents et variables dans les canaux.},
  journal = {Houille Blanche},
  year    = {1953},
  volume  = {8},
  pages   = {374-388},
}

@Article{Chesnokov_2020,
  author  = {Chesnokov, A and Liapidevskii, V},
  title   = {{H}yperbolic model of internal solitary waves in a three-layer stratified fluid},
  journal = {European Phys. {J}. {P}lus},
  year    = {2020},
  volume  = {135},
  pages   = {590},
}

@article{Liapidevskii_Gavrilova_2008,
  title={Dispersion and blockage effects in the flow over a sill},
  author={Liapidevskii, V Yu and Gavrilova, KN},
  journal={Journal of applied mechanics and technical physics},
  volume={49},
  number={1},
  pages={34--45},
  year={2008},
  publisher={Springer}
}

@article{Pogutse_1987,
  title={Dispersive effects in two-dimensional hydrodynamicsl},
  author={Pogutse, O P and Bazdenkov, S V and Morozov, N N},
  journal={Dokl. Akad. Nauk SSSR},
  volume={293},
  number={},
  pages={818--822},
  year={1987},
  publisher={}
}

@article{Li_2014,
  title={High order well-balanced CDG--FE methods for shallow water waves by a Green--Naghdi model},
  author={Li, Maojun and Guyenne, Philippe and Li, Fengyan and Xu, Liwei},
  journal={Journal of Computational Physics},
  volume={257},
  pages={169--192},
  year={2014},
  publisher={Elsevier}
}

@Article{Duchene_2019,
  author  = {Duchene, V},
  title   = {{R}igorous justification of the {F}avrie--{G}avrilyuk approximation to the {S}erre--{G}reen--{N}aghdi model},
  journal = {Nonlinearity},
  year    = {2019},
  volume  = {32},
  pages   = {3772--3797}
}

@Book{Gavrilyuk_2011,
 author = {F. Dell'Isola and S. Gavrilyuk},
 title  = {Variational Models and Methods in Solid and Fluid Mechanics},
 publisher = {Springer Verlag},
 year      = {2011}
}

@article{cdg:gsgn-rspa-2016,
author = "D. Clamond and D. Dutykh and A. Galligo",
title  = "Algebraic method for
          constructing singular steady
          solitary waves: a case study",
journal = "Proc. R. Soc. Lond. A",
volume =  "472",
pages = "2191", 
year = "2016"
}

@article{gnst:sgn2020,
 author = "S. Gavriyuk and B. Nkonga and K.-M. Shyue
          and L. Truskinovsky",
 title = "Stationary shock-like transition fronts in dispersive
         systems",
 journal = "Nonlinearity",
 volume = "33", 
 pages = "5477-5509",
 year = "2020"
}

@article{tkachenko2022extended,
  title={Extended Lagrangian approach for the numerical study of multidimensional dispersive waves: Applications to the {S}erre-{G}reen-{N}aghdi equations},
  author={Tkachenko, S and Gavrilyuk, S and Massoni, J },
  journal={Journal of Computational Physics},
  volume={464},
  pages={111322},
  year={2022},
  publisher={Elsevier},
  doi={10.1016/j.jcp.2022.111322}
}

@article{tgs:sgn_mod_ww2020,
 author = "S. Tkachenko and S. Gavriyuk and K.-M. Shyue",
 title = "Hyperbolicity of the modulation equations for the
         {S}erre-{G}reen-{N}aghdi model",
 journal = "Water Waves",
 volume = "2",
 pages = "299-326",
 year = "2020"
}

@article{dhm:gsgn-solitary-mean,
author = "D. Dutykh and  M. Hoefer and D. Mitsotakis",
title  = "Solitary wave solutions and their interactions
    for fully nonlinear water waves with surface tension
         in the generalized {S}erre equations",
journal = "Theo. Comput. Fluid Dynamics",
volume = "32(3)",
pages = "371–397",
year = "2018"
}

@article{mdaz:gsgn-phy-letter-2017,
author = "D. Mitsotakis and D. Dutykh and A. Assylbekuly and
          D. Zhakebayev",
title  = "On weakly singular
          and fully nonlinear travelling shallow capillary-gravity
          waves in the critical regime",
journal = "Phys. Lett. A",
volume =  "381(20)",
pages = "1719–1726",
year = "2017"
}

@article{camassa-holm:peakon,
 author = "R. Camassa and D. Holm",
 title  = "An integrable shallow water equation with peaked
           solitons",
 journal = "Phys. Rev. Lett.",
 volume  = "71", 
 number  = "11",
 pages   = "1661-1664",
 year    = "1993"
}

@article{sg-kms:sgn2d-jhe,
 author = "S. Gavrilyuk and K.-M. Shyue",
 title = "2{D} {S}erre-{G}reen-{N}aghdi equations over topography:
          elliptic operator inversion method",
 journal = "J. Hydraul. Eng.",
 volume = "150",
 number = "1",
 pages = "04023054",
 year = "2024"
}

@article{Metayer2010,
  title={A numerical scheme for the {G}reen-{N}aghdi model},
  author={Le~M\'etayer, O. and Gavrilyuk, S.  and Hank, S.},
  journal={J. Comp. Phys.},
  volume={229},
  number={},
  pages={2034--2045},
  year={2010}
}

@article{Dhaouadi_Gavrilyuk_Vila_2022,
 author = "F. Dhaouadi and S. Gavrilyuk and J.-P. Vila",
 title =  "Hyperbolic relaxation models for thin films down 
           an inclined plane",
 journal = "Appl. Math. and Comput.",
 volume = "433",
 pages = "127378",
 year = "2022"
}

@article{bresch-etal:jcp2020,
 author = "D. Bresch and N. Cellier and F. Couderc and M. Gisclon
         and P. Noble and G.-L. Richard and C. Ruyer-Quil
         and J.-P. Vila", 
 title = "Augmented skew-symmetric
          system for shallow-water system with surface 
          tension allowing large gradient of density",
 journal = "J. Comput. Phys.",
 volume = "419",
 year = "2020",
 pages = "109670"
}

@article{gottlieb:ssp-siamreview,
 author = "Gottlieb, S.  and
           Shu, C. W. and
           Tadmor, E.", 
 title = "Strong stability preserving high-order 
            time discretization methods",
 journal = "SIAM Review", 
 volume = "43",
 pages = "89-112", 
 year = "2001"
         }

@inproceedings{ketcheson:hyp06,
 author =  "Ketcheson, D. I. and
         LeVeque, R. J.", 
 title = "{WENOCLAW}: A higher order wave propagation method",
 pages = "609-616",
 booktitle = "Hyperbolic Problems: Theory, Numerics, Applications",
 publisher = "Springer-Verlag",  
 year = "2008"
           }

@article{ketcheson:tswave,
 author = "Ketcheson, D. I. and
           Parsani, M. and
           LeVeque, R. J.", 
 title = "High-order wave propagation algorithm for hyperbolic
          systems",
 journal = "SIAM~J. Sci. Comput.",
 volume = "35",
 pages =  "A351--A377",
 year = "2013"
         }

@article{shu:weno-siamrev09,
 author = "Shu, C. W.",
 title = "High order weighted essentially nonoscillatory schemes
          for convection dominated problems",
 journal = "SIAM Review",
 volume  = "5",
 pages = "82-126",
 year = "2009"
       }

@book{leveque:hypbook,
 author = "LeVeque, R. J.",
 title = "Finite Volume Methods for
              Hyperbolic Problems",
 publisher = "Cambridge University Press",
 year = "2002"
     }

@article{shyue-xiao:thinc-jcp2014,
author = "K.-M. Shyue and F. Xiao",
title = "An {E}ulerian
interface sharpening algorithm for compressible
two-phase flow: The algebraic {THINC} approach",
journal = "J. Comput. Phys.",
vol = "268",
pages = "326--354",
year = "2014"
}

@book{bouchut:hypbook,
  author = "Bouchut, F.",
  title = "Nonlinear Stability of Finite Volume Methods for
 Hyperbolic Conservation Laws and Well-Balanced Schemes for
     Sources", 
 publisher = "Birkhauser Verlag",
 year = "2000"
     }

@book{toro:rp-book,
 author = "Toro, E. F.",
 title = "Riemann Solvers and Numerical Methods for Fluid Dynamics",
 publisher = "Springer-Verlag,
              Berlin, Heidelberg",
 year = "1997"
      }

@article{mbcf:sv-well-balanced,
 author = "Michel-Dansac, V. and
             Berthon, C. and
             Clain, S.  and
             Foucher, F.",
 title = "A well-balanced scheme for the shallow-water equations
          with topography",
 journal = "Comput. Math. Appl.",
 volume = "72",
 pages = "568-593",
 year  = "2016" 
        }

@article{deng-etal:bvd-jcp2018,
  title={High fidelity discontinuity-resolving reconstruction for
                        compressible multiphase flows with moving interfaces},   
  author={Deng, X. and  Inaba, S. and  Xie, B. and Shyue, K. M. and Xiao, F.}, 
  journal={J. Comput. Phys.},
  volume={371},
  number={},
  pages={ 945--966},
  year={2017},
  publisher={Elsevier}
}

@article{dm:phy-letter2010,
author = "F. Dias and P. Milewski",
title = "On the fully-nonlinear shallow-water generalized
        {S}erre equations",
journal = "Phy.Lett. A",
volume = "374(8)",
pages = "1049–1053",
year = "2010"
}

@article{hll:sirev,
 author = "A. Harten and P. D. Lax and B. van Leer",
 title  = "On upstream differencing and {G}odunov-type schemes for hyperbolic
           conservation laws",
 journal= "SIAM Review",
 volume = "25",
 pages  = "35-61",
 year   = "1983"
        }

\end{document}